\documentclass[11pt]{article}
\usepackage[a4paper,margin=27mm]{geometry}
\usepackage{amsmath,amssymb,amsthm,mathtools}
\usepackage{newtxtext,newtxmath}
\usepackage{xcolor,booktabs,enumitem,microtype,array}
\usepackage[hidelinks]{hyperref}\hypersetup{pdftitle={Stellar Rank of Generalized Bosons: Inverse Classification and Rigidity},pdfauthor={En-Jui Kuo}}
\newtheorem{theorem}{Theorem}[section]
\newtheorem{proposition}[theorem]{Proposition}
\newtheorem{lemma}[theorem]{Lemma}
\newtheorem{corollary}[theorem]{Corollary}
\theoremstyle{definition}
\newtheorem{definition}[theorem]{Definition}
\newtheorem{remark}[theorem]{Remark}
\newtheorem{example}[theorem]{Example}

\newcommand{\ket}[1]{\lvert #1\rangle}
\newcommand{\bra}[1]{\langle #1\rvert}
\newcommand{\HH}{\mathcal H_{\Phi}}
\newcommand{\FF}{\mathcal F}
\newcommand{\DD}{\mathcal D_{\mathrm{fin}}}
\newcommand{\NN}{\mathbb N_0}
\newcommand{\CC}{\mathbb C}
\newcommand{\KK}{\mathcal K_{\Phi}}
\newcommand{\rank}{r_{\Phi}}
\newcommand{\norm}[1]{\lVert #1\rVert}
\newcommand{\ff}[2]{#1^{\underline{#2}}}
\DeclareMathOperator{\Dom}{Dom}
\DeclareMathOperator{\Span}{span}
\DeclareMathOperator{\Tr}{Tr}
\numberwithin{equation}{section}
\title{Stellar Rank of Generalized Bosons:\protect\\
Inverse Classification and Rigidity}
\author{En-Jui Kuo\thanks{Department of Electrophysics, National Yang Ming Chiao Tung University, Hsinchu, Taiwan, R.O.C.}}
\date{}

\begin{document}
\maketitle

\begin{abstract}
We study the stellar rank of generalized bosons with occupation-dependent local commutation relations. For standard bosons, all coherent states have zero stellar rank, whereas for photon pairs the annihilation eigenstates have infinite stellar rank at any nonzero amplitude. We consider positive single-mode Fock ladders for which the normalization series is entire. Among ladders of finite growth order, we determine which ones give rise to coherent states of a prescribed finite rank. For any nonzero amplitude, the coherent rank is given by the number of zeros of the normalization function. For these ladders, the rank is finite if and only if this function takes the form $P e^Q$, where $P$ and $Q$ are polynomials and the degree of $P$ gives the rank. Starting from the two polynomials, we derive a recurrence relation for the Taylor coefficients and reconstruct the unique positive ladder whenever the constant term is one and all the coefficients are strictly positive. At growth order two, this condition reduces to the positivity of a polynomial on the nonnegative integers.

For entire normalization functions of arbitrary growth order, the great Picard theorem implies that at most one ladder with a prescribed tail can have finite coherent rank. In particular, an arbitrarily small change in a single weight can increase the rank from zero to infinity. We calculate the trace distance between the two states in a common number basis, with each rank evaluated in its own representation. We also derive conditions for division by stellar zeros and for the closure of rank strata, and apply our results to power-law, parabose and $q$-deformed oscillators.
\end{abstract}
{\small\noindent\textbf{Keywords}\quad generalized bosons, stellar rank, coherent states, weighted Fock spaces, deformed oscillators.\par}

\section{Introduction}

\subsection{Stellar rank and photon addition}

The average photon number of a single optical mode provides limited information about the preparation of a quantum state. For example, a single photon and a coherent pulse with an average photon number of one have the same average energy, although their photon statistics and preparation procedures are quite different. One way to characterize this difference is through the Bargmann function of a pure state $\ket\psi=\sum_{n\ge0}\psi_n\ket n$, given by
\begin{equation}\label{eq:intro-bargmann}
 F_\psi(z)=\sum_{n\ge0}\psi_n\frac{z^n}{\sqrt{n!}}.
\end{equation}
For a single photon the Bargmann function is $z$, whereas the coherent state $\ket\alpha$ has Bargmann function $e^{-|\alpha|^2/2}e^{\alpha z}$, which has no zeros even for $|\alpha|^2=1$. A zero has a direct optical interpretation. The overlap with a coherent probe vanishes when its amplitude is the complex conjugate of the zero, and the Husimi function vanishes at the same amplitude.

By counting the zeros of the Bargmann function with their multiplicities, Chabaud, Markham and Grosshans~\cite{chabaud2020stellar} introduced a hierarchy of single-mode pure states characterized by the \emph{stellar rank}. An important feature of this characterization is its direct relation to the preparation of non-Gaussian states. In particular, a pure Gaussian state has zero stellar rank, and the addition of a photon amounts to multiplying the Bargmann function by $z$. A displacement then changes the position of the zero. In general, a state with $m$ zeros can be prepared by applying $m$ photon additions interspersed with Gaussian operations to a Gaussian state. Since Gaussian unitaries preserve the stellar rank, this gives the minimum number of photon additions required to prepare the state. We review these results in Section~\ref{sec:canonical}.

For example, adding two photons to a coherent state gives a Bargmann function proportional to $z^2e^{\alpha z}$. The stellar rank is two, although the state has infinitely many nonzero Fock coefficients for $\alpha\ne0$. This example illustrates the difference between the stellar rank, the average photon number and the number of occupied Fock levels. Experimentally, conditional addition of up to three photons to coherent states has been demonstrated in Ref.~\cite{fadrny}. For the two-photon example, the experimental problem is to certify from imperfect data that at least two additions were necessary.

\subsection{Certification and classical simulation}

For standard bosons, the set of states with stellar rank at most $m$ is closed with respect to the trace distance~\cite{chabaud2020stellar}. Consequently, any state outside this set has a strictly positive distance from it. This property is particularly useful for the certification of stellar rank. Chabaud et al.~\cite{chabaud2021certification} developed a certification scheme based on optical measurements. Subsequent works constructed witnesses using a small number of probabilities or fidelities~\cite{witnesses} and studied the certification of stellar rank using two click detectors~\cite{clicks}. A similar problem arises in the conversion of quantum states when the output approximates the desired target state. In this case, Hahn et al.~\cite{hahn2024assessing} used the approximate stellar rank to derive constraints on state conversion under Gaussian operations. In Section~\ref{sec:topology}, we consider a fixed generalized boson and derive a lower bound on the distance to the set of bounded-rank states by evaluating the stellar function on a circle.

Another application of the stellar hierarchy is the classical simulation of optical quantum circuits. Chabaud et al.~\cite{chabaud2021classical} considered Gaussian circuits with non-Gaussian input states. Using a holomorphic representation of multimode quantum computations, Chabaud and Mehraban~\cite{chabaud2022holomorphic} studied the evolution of the polynomial and Gaussian parts of the state separately. Chabaud and Walschaers~\cite{stellarresources} further showed how the stellar ranks of the input states and measurements enter the cost of strong simulation. For a more general discussion of the complexity of bosonic quantum computation, see Ref.~\cite{complexity}. These applications rely on the action of the photon creation and annihilation operators. For generalized bosons, the local commutation relation changes, and the physical interpretation of the zero count depends on the choice of the elementary excitation.

\subsection{Generalized bosons in boson sampling}\label{sec:pairintro}

In the original boson sampling problem proposed by Aaronson and Arkhipov~\cite{aaronson2011computational}, indistinguishable photons propagate through a linear optical network. In our previous work with Xu, Hangleiter, Grankin and Hafezi~\cite{kuo2022generalized}, we introduced the notion of generalized bosons in the context of boson sampling. The operators acting on different modes satisfy the usual bosonic commutation relations, whereas the commutator of the creation and annihilation operators within the same mode can depend on the occupation number. Under the mode transformation considered in that work, the output probabilities are still related to permanents. In Appendix~C of that work, we pointed out that the usual relation between Gaussianity and stellar rank need not carry over to generalized bosons. Here we study how the transition amplitudes of a single mode determine the stellar rank of its coherent states.

More specifically, we consider a vacuum state satisfying $b\ket0=0$ and a positive ladder defined by $b\ket n=\sqrt{\varphi(n)}\,\ket{n-1}$ for $n\ge1$, where $\varphi(0)=0$. The commutator acts on the finite span of the number states as
\begin{equation}\label{eq:intro-commutator}
 [b,b^\dagger]\ket n=\bigl(\varphi(n+1)-\varphi(n)\bigr)\ket n .
\end{equation}
Therefore, the diagonal elements of the commutator introduced in Ref.~\cite{kuo2022generalized} are the first differences of the structure function, and conversely, we can recover the structure function by summing these diagonal elements. For standard bosons, $\varphi(n)=n$, and the commutator reduces to the identity. Throughout this paper, we mainly consider infinite positive ladders. For systems such as spins, the ladder terminates at a finite occupation number, and we discuss the corresponding polynomial representation separately in Section~\ref{sec:recover}.

A particularly simple example of a generalized boson is a pair of photons~\cite{kuo2022generalized}. In this case, the annihilation operator is given by $b=a^2$ acting on the even photon number subspace. With the identification $\ket n_{\rm pair}=\ket{2n}_{\rm ph}$, two successive applications of $a$ give
\begin{equation}\label{eq:pair-weights}
 \varphi(n)=2n(2n-1),\qquad
 \Phi_n^2=\prod_{j=1}^n\varphi(j)=(2n)! .
\end{equation}
To see how this modification affects the coherent states, we consider the eigenvalue equation $bv=\alpha v$ for a general ladder. The expansion coefficients in the number basis are given by $v_n=v_0\alpha^n/\Phi_n$, where $\Phi_0=1$. Normalization requires $1=|v_0|^2\KK(|\alpha|^2)$, where
\begin{equation}\label{eq:intro-kernels}
 \KK(t)=\sum_{n\ge0}\frac{t^n}{\Phi_n^2},\qquad
 \mathcal K_{\rm photon}(t)=e^t,\qquad
 \mathcal K_{\rm pair}(t)=\sum_{n\ge0}\frac{t^n}{(2n)!}=\cosh\sqrt t .
\end{equation}
It follows from the series expansion that $\cosh\sqrt t$ is single-valued. Interestingly, the function that determines the normalization also determines the stellar zeros of the coherent state. This can be seen by expanding the state in the analytic basis $z^n/\Phi_n$. Each basis function contributes an additional factor of $1/\Phi_n$, giving rise to the stellar function $v_0\KK(\alpha z)$. For a pair of photons, $\mathcal K_{\rm pair}$ has zeros at $-\pi^2(j+1/2)^2$ for $j=0,1,\ldots$. Thus, for any nonzero coherent amplitude, the ordinary coherent state has zero stellar rank, whereas the coherent state of photon pairs has infinite rank in the pair representation. The two cases correspond to different choices of the elementary excitation in the same optical system.

Generalized bosons also arise in the study of parastatistics~\cite{green1953generalized}. Examples include para-Bose states~\cite{huerta2017nonclassical} and the simulation of para-particle oscillators with trapped ions~\cite{ions}. Related algebraic structures appear in reflection algebras and oscillator representations of anyons~\cite{reflection,engquist2009anyons}. In the case of $q$-deformed bosons, the Arik--Coon construction~\cite{arik1976hilbert} and the oscillator realizations of quantum groups~\cite{jimbo1985q,biedenharn1989,macfarlane1989} lead to different occupation-dependent transition amplitudes. In Section~\ref{sec:models}, we determine the parameter regimes in which the corresponding stellar functions are entire. This allows us to study these systems using the same analytic formalism, independently of their physical implementations.

\subsection{Inverse problem and main results}

The above two examples illustrate the inverse problem we solve in this paper. Given a nonnegative integer $m$, we characterize the positive single-mode ladders of finite growth order with entire normalization function $\KK$ for which every nonvacuum coherent state has stellar rank $m$. The zeros of $\KK$ determine the rank, whereas the ratios of its successive Taylor coefficients determine the individual weights. We show that every finite rank occurs and that changing even one weight while keeping all the others fixed destroys finiteness of the coherent rank.

Analytic representations of deformed oscillators have been studied in the Arik--Coon model~\cite{arik1976hilbert} and in the more general setting of deformed Bargmann representations~\cite{irac1997bargmann}. Weighted spaces of analytic functions and generalized differentiation operators have also been studied systematically in Ref.~\cite{alpay2023commutators}. The problem of division by zeros is closely related to the study of nearly invariant subspaces of Fock-type spaces~\cite{aleman2022backward}. In deriving our results, we use the established theory of weighted Bargmann spaces, factorization of entire functions and backward shifts. For completeness, we include the proofs of the results we need under the specific assumptions on the ladder.

Vourdas et al.~\cite[Eqs.~(5), (6), (11) and (13)]{vourdas} introduced the generalized Bargmann functions used here, with $\rho(n)=\Phi_n^2$ in their notation. They expressed the overlap of two generalized coherent states in terms of the reproducing kernel and observed that it can vanish. Klimov et al.~\cite{klimov2026stellar} studied the zeros of the Husimi function on the $SU(1,1)$ disk. Kam~\cite[Secs.~2 and~8]{kam2026contraction} studied the behavior of stellar zeros under group contraction and observed that nonvacuum Barut--Girardello coherent states have infinite stellar rank in the Barut--Girardello representation. In our notation, the corresponding structure function is $\varphi(n)=n(n+2k-1)$, $k>0$, which gives the kernel $ {}_0F_1({};2k;t)$ and reduces to $\varphi(n)=n^2$ for $k=1/2$. For the power-law and parabose models, we relate the coherent rank to known results on the zeros of the Le Roy and Kummer functions~\cite{rosas2025zeros,kabluchko2026leroy,dlmf1309}.

Throughout this paper, a \emph{coherent state} is an eigenstate of the annihilation operator. For standard bosons, this definition is equivalent to applying $e^{\alpha a^\dagger}$ to the vacuum and normalizing the resulting state. For generalized bosons, the two constructions can give different states. In particular, the formal creation-operator expansion considered in Appendix~C of Ref.~\cite{kuo2022generalized} has coefficients proportional to $\alpha^n\Phi_n/n!$, whereas the eigenvalue equation used here gives coefficients proportional to $\alpha^n/\Phi_n$. Under condition (E) of Section~\ref{sec:setup}, the stellar function of every state is entire, and the normalization function $\KK$ gives rise to the reproducing kernel $K_w(z)=\KK(z\overline w)$. We always evaluate the stellar rank with respect to the analytic representation of the specified ladder.

We allow the entire sequence of positive transition weights to vary. To the best of our knowledge, this is the first systematic formulation of stellar rank for generalized bosons with arbitrary positive single-mode Fock ladders satisfying the entire-function condition, together with an inverse classification of finite-order ladders according to the prescribed stellar rank of their nonvacuum coherent states.

\emph{Main results.}
\begin{enumerate}[label=(\roman*),leftmargin=2em]
\item \emph{Inverse classification of generalized bosons} (Section~\ref{sec:coherent}). Lemma~\ref{lem:coherentrank} relates the rank of a nonvacuum coherent state to the number of zeros of $\KK$. Under conditions (E) and (B), we characterize all ladders with finite coherent rank by the factorization $\KK=Pe^Q$. Conversely, starting from the two polynomials, we derive a finite-order recurrence relation for the inverse weights and show that the normalized kernel determines a unique positive ladder if and only if all its Taylor coefficients are strictly positive (Theorems~\ref{thm:coherentstructure}, \ref{thm:recurrence} and \ref{thm:ordertwo}).
\item \emph{Rigidity under a finite change of the ladder} (Theorem~\ref{thm:finitechange}). Assuming only (E), we show that at most one ladder with a prescribed tail has finite coherent rank. In particular, changing a single weight can increase the rank from zero to infinity. In Proposition~\ref{prop:distance}, we bound the trace distance between the corresponding states uniformly in the coherent amplitude.
\item \emph{Factorization of finite-rank states} (Section~\ref{sec:factor}). Under the growth assumptions specified below, we show that every finite-rank state has a stellar function of the form $CP(z)e^{Q(z)}$. We prove that the zero-free factor itself represents a normalizable state and verify the domain conditions for the action of the corresponding polynomial in the creation operator (Theorems~\ref{thm:division}, \ref{thm:factor} and Corollary~\ref{cor:creation}).
\item \emph{Geometry of the stellar hierarchy} (Sections~\ref{sec:topology}--\ref{sec:collapse}). We prove that the sets of states of bounded rank are closed and determine the closure of the sets of states of a given rank under a subexponential growth condition. For growth order less than one, a state has finite rank if and only if its Fock expansion has finite support (Theorems~\ref{thm:closed}, \ref{thm:stratum} and \ref{thm:collapse}).
\item \emph{Examples of generalized bosons} (Section~\ref{sec:models}). We apply our results to power-law and parabose oscillators, as well as to one- and multi-parameter real $q$-deformations. We also study examples of ranks one and two and a family of quadratic-exponential kernels.
\end{enumerate}
An immediate consequence of the classification is that, for growth order two, the only ladders with zero coherent rank are the standard bosonic ladders up to an overall scaling (Corollary~\ref{cor:rigidity}). Growth order four allows a two-parameter family of ladders with the same property (Proposition~\ref{prop:quadfamily}). These examples illustrate the distinction between zero-free, coherent and Gaussian states for generalized bosons.

Unless stated otherwise, we consider nonzero single-mode pure states. Section~\ref{sec:ops} discusses transformations and a conditional result for mixtures. Section~\ref{sec:multi} treats product states and one-variable restrictions of multimode stellar functions. We specify operator identities on a core or a maximal domain.

\section{Stellar rank of standard bosons}\label{sec:canonical}
In this section, we review the stellar representation of a single bosonic mode. For concreteness, we use the example of photons, where $\ket n$ denotes the state with $n$ photons and the creation operator $a^\dagger$ adds a photon with amplitude $\sqrt{n+1}$. The same formalism applies to any boson satisfying the canonical commutation relation. We refer to this choice of the ladder as the \emph{canonical} case. Following Chabaud, Markham and Grosshans~\cite{chabaud2020stellar}, we present the derivations of the single-mode results in a form that allows us to identify the assumptions needed for generalized bosons. The comparison is summarized in Section~\ref{sec:map}.

\subsection{Fock space, ladder operators and domains}
We consider the Fock space $\FF=\ell^2(\NN)$ with an orthonormal basis $\{\ket n\}$ and denote the finite linear span of the basis states by $\DD$. The action of the ladder operators on $\DD$ is given by
\begin{equation}\label{eq:can-ladder}
a\ket n=\sqrt n\,\ket{n-1},\qquad a^\dagger\ket n=\sqrt{n+1}\,\ket{n+1},\qquad N=a^\dagger a,\qquad N\ket n=n\ket n .
\end{equation}
On $\DD$, we have the canonical commutation relation $[a,a^\dagger]=1$, together with $[N,a]=-a$ and $[N,a^\dagger]=a^\dagger$. Both $a$ and $a^\dagger$ are unbounded. Their closures are adjoints of each other and have the same domain
\begin{equation}\label{eq:can-domain}
\Dom(a)=\Dom(a^\dagger)=\Bigl\{\psi\in\FF:\sum_{n\geq0}n|\psi_n|^2<\infty\Bigr\}=\Dom(N^{1/2}).
\end{equation}
In the notation introduced in Section~\ref{sec:setup}, the corresponding structure function and weights are given by $\varphi(n)=n$, $\Phi_n=\sqrt{n!}$ and $w_n=n!$. In particular, all four conditions (E), (A), (B) and (C) are satisfied, with $\rho_\Phi=2$.

\subsection{The Bargmann space}
For a state $\psi=\sum_n\psi_n\ket n\in\FF$, we define its \emph{stellar function} as
\begin{equation}\label{eq:can-stellar}
F_\psi(z)=\sum_{n\geq0}\psi_n\frac{z^n}{\sqrt{n!}},\qquad z\in\CC .
\end{equation}
We denote by $\mathcal B$ the space of entire functions $f(z)=\sum c_nz^n$ satisfying $\norm f^2:=\sum|c_n|^2n!<\infty$. In our notation, this is precisely $\HH$ with $\varphi(n)=n$, and $\psi\mapsto F_\psi$ defines a unitary transformation $\FF\to\mathcal B$. For standard bosons the norm also admits an integral over the complex plane.

\begin{lemma}[Integral norm]\label{lem:can-integral}
An entire function $f$ belongs to $\mathcal B$ if and only if $\int_\CC|f(z)|^2e^{-|z|^2}\,d^2z<\infty$. In this case,
\begin{equation}\label{eq:can-integral}
\norm f^2=\frac1\pi\int_\CC|f(z)|^2e^{-|z|^2}\,d^2z .
\end{equation}
\end{lemma}
\begin{proof}
Uniform convergence of the Taylor series on $|z|\le R$ allows us to integrate term by term. The angular integral vanishes for distinct powers since $\int_0^{2\pi}e^{i(n-m)\theta}d\theta=0$ for $n\neq m$, leaving
$\int_{|z|<R}|f|^2e^{-|z|^2}d^2z=\pi\sum_n|c_n|^2\int_0^{R^2}s^ne^{-s}\,ds$. Since each term increases to $\pi|c_n|^2n!$ as $R\to\infty$, both assertions follow from the monotone convergence theorem.
\end{proof}

In the Bargmann representation, the action of $a^\dagger$ corresponds to multiplication by $z$ on $\{f\in\mathcal B:zf\in\mathcal B\}$, whereas $a$ corresponds to differentiation on $\{f\in\mathcal B:f'\in\mathcal B\}$. This follows directly from the identities $z\cdot z^n/\sqrt{n!}=\sqrt{n+1}\,z^{n+1}/\sqrt{(n+1)!}$ and $\partial_z z^n/\sqrt{n!}=\sqrt n\,z^{n-1}/\sqrt{(n-1)!}$. Furthermore, the reproducing kernel is determined by $\KK(t)=e^t$, and Eq.~\eqref{eq:eval} reduces to
\begin{equation}\label{eq:can-eval}
|F_\psi(z)|\leq\norm\psi\,e^{|z|^2/2}.
\end{equation}
This inequality implies that the growth order of the stellar function is at most two for any state in the Fock space.

\subsection{Coherent states, displacement operators and the Husimi function}
For standard bosons, the coherent state and the displacement operator are given by
\begin{equation}\label{eq:can-coherent}
\ket\alpha=e^{-|\alpha|^2/2}\sum_{n\geq0}\frac{\alpha^n}{\sqrt{n!}}\ket n,\qquad
D(\beta)=\exp(\beta a^\dagger-\overline\beta a),
\end{equation}
where $a\ket\alpha=\alpha\ket\alpha$ and $F_{\ket\alpha}(z)=e^{-|\alpha|^2/2}e^{\alpha z}$. Comparing the Fock coefficients gives
\begin{equation}\label{eq:can-overlap}
F_\psi(z)=e^{|z|^2/2}\langle\overline z|\psi\rangle,\qquad
Q_\psi(\alpha):=\frac1\pi|\langle\alpha|\psi\rangle|^2=\frac1\pi e^{-|\alpha|^2}\bigl|F_\psi(\overline\alpha)\bigr|^2
\end{equation}
for a normalized state $\psi$. In particular, the zeros of the Husimi function $Q_\psi$ are the \emph{complex conjugates} of the zeros of $F_\psi$. Since the Husimi function involves the modulus squared of the overlap, a zero of multiplicity $m$ of the stellar function corresponds to a zero of order $2m$ of the Husimi function.

To specify our convention for the displacement operator, we use the Hermite representation $a=(x+\partial_x)/\sqrt2$ and $a^\dagger=(x-\partial_x)/\sqrt2$ acting on Schwartz functions. Setting $q=\sqrt2\Re\beta$ and $p=\sqrt2\Im\beta$, we can write the displacement operator as
\begin{equation}\label{eq:weyl-action}
 (D(\beta)h)(x)=e^{ip(x-q/2)}h(x-q).
\end{equation}
To verify this expression, we multiply $(q,p)$ by a real parameter and differentiate the resulting one-parameter unitary group at zero. The generator is $ipx-q\partial_x$, which is equal to $\beta a^\dagger-\overline\beta a$. The displaced vacuum is $\ket\beta$ since the annihilation eigenvalue is $\beta$ and the overlap of the displaced Gaussian with the vacuum is $e^{-|\beta|^2/2}$. By composing two displacements, we further obtain $D(\beta)\ket\alpha=e^{i\Im(\beta\overline\alpha)}\ket{\alpha+\beta}$. Applying these relations to a coherent state, we find that
\begin{equation}\label{eq:can-displace}
F_{D(\beta)\psi}(z)=e^{\beta z-|\beta|^2/2}\,F_\psi(z-\overline\beta)
\end{equation}
holds for any coherent state $\psi=\ket\alpha$. Both sides are bounded linear functionals of $\psi$ for any fixed $z$, as follows from Eq.~\eqref{eq:can-eval} and the unitarity of $D(\beta)$. Since the coherent states span a dense subspace, Eq.~\eqref{eq:can-displace} holds for all $\psi\in\FF$. Consequently, a displacement translates the zeros of $F_\psi$ by $\overline\beta$ and preserves the stellar rank. Equivalently, $D(\beta)a^\dagger D(\beta)^\dagger=a^\dagger-\overline\beta$ on $\Dom(a^\dagger)$.

\subsection{Gaussian states and rank zero}
For $\xi=re^{i\theta}$, we define the squeezing operator $S(\xi)=\exp\bigl(\tfrac12(\overline\xi a^2-\xi a^{\dagger2})\bigr)$. For $\theta=0$, $S(r)h(x)=e^{r/2}h(e^r x)$, since the generator of the dilation on Schwartz functions is $x\partial_x+1/2=(a^2-a^{\dagger 2})/2$. Conjugating $x$ and $\partial_x$ by this dilation gives the factors $e^r$ and $e^{-r}$, respectively. Conjugating this dilation by $e^{i\theta N/2}$ introduces the phase of $\xi$. Using the Bogoliubov transformation $S(\xi)aS(\xi)^\dagger=a\cosh r+e^{i\theta}a^\dagger\sinh r$, we find that the squeezed vacuum $S(\xi)\ket0$ is annihilated by $a\cosh r+e^{i\theta}a^\dagger\sinh r$. In $\mathcal B$, the corresponding first-order differential equation is $\cosh r\,f'+e^{i\theta}\sinh r\,zf=0$. Its solutions are proportional to a single exponential. The normalization in Lemma~\ref{lem:can-integral} gives
\begin{equation}\label{eq:can-squeezed}
F_{S(\xi)\ket0}(z)=(\cosh r)^{-1/2}\exp\Bigl(-\tfrac12e^{i\theta}\tanh r\;z^2\Bigr)
\end{equation}
up to an overall phase. A general single-mode pure Gaussian state can be written as $D(\beta)S(\xi)\ket0$ up to a phase. To understand the restriction on the quadratic coefficient in Eq.~\eqref{eq:can-squeezed}, we first prove the following lemma.

\begin{lemma}[Admissible Gaussian exponents]\label{lem:can-gaussadm}
Let $a,b\in\CC$ and let $P$ be a nonzero polynomial. Then $P(z)e^{az^2+bz}\in\mathcal B$ if and only if $|a|<1/2$.
\end{lemma}
\begin{proof}
For $|a|<1/2$, the upper bound $|P(z)e^{az^2+bz}|^2e^{-|z|^2}\leq|P(z)|^2e^{(2|a|-1)|z|^2+2|b||z|}$ implies integrability. Conversely, suppose that $|a|\geq1/2$ and choose $\theta_0$ such that $ae^{2i\theta_0}=|a|$. Along the directions $\theta_0$ and $\theta_0+\pi$, the quadratic term satisfies $\Re(az^2)=|a||z|^2$. At least one of these directions satisfies $\Re(be^{i\theta_0'})\geq0$. Denote this direction by $\theta_0'$. For $z=\rho e^{i(\theta_0'+\phi)}$ with $\rho\geq2$ and $|\phi|\leq1/\rho$, it follows that
$2\Re(az^2)-|z|^2=\rho^2(2|a|\cos2\phi-1)\geq-2$ and $2\Re(bz)\geq-2|b|$, by $|e^{i\phi}-1|\leq|\phi|$. Since $P$ is a nonzero polynomial, $|P(z)|\geq c_P>0$ for sufficiently large $|z|$. Thus the integrand in Lemma~\ref{lem:can-integral} is bounded from below by $c_P^2e^{-2-2|b|}$ on a sector of angular width $2/\rho$. The integral diverges since $\int^\infty(2/\rho)\,\rho\,d\rho=\infty$.
\end{proof}

\begin{theorem}[Rank zero \cite{chabaud2020stellar}]\label{thm:can-rank0}
For a normalized state $\psi\in\FF$, the following three conditions are equivalent.
(a) $F_\psi$ has no zeros.
(b) $F_\psi=Ce^{az^2+bz}$ with $C\neq0$ and $|a|<1/2$.
(c) $\psi=e^{i\chi}D(\beta)S(\xi)\ket0$ for some $\beta,\xi\in\CC$ and $\chi\in\mathbb R$.
\end{theorem}
\begin{proof}
(a)$\Rightarrow$(b). By (a), $F_\psi$ is zero-free. Equation~\eqref{eq:can-eval} bounds its order by two. Applying the factorization theorem, we can write $F_\psi=e^h$, where $h$ is a polynomial of degree at most two (Theorem~\ref{thm:factor} with $m=0$, or Ref.~\cite{stein2003complex}). Lemma~\ref{lem:can-gaussadm} then implies $|a|<1/2$.
(b)$\Rightarrow$(c). We choose $r=\operatorname{artanh}(2|a|)$ and $\theta$ such that $-\tfrac12e^{i\theta}\tanh r=a$. Using Eqs.~\eqref{eq:can-displace} and \eqref{eq:can-squeezed}, we find that $F_{D(\beta)S(\xi)\ket0}$ is proportional to $e^{a(z-\overline\beta)^2+\beta z}=e^{a\overline\beta^2}e^{az^2+(\beta-2a\overline\beta)z}$. The real-linear map $\beta\mapsto\beta-2a\overline\beta$ satisfies $|\beta-2a\overline\beta|\geq(1-2|a|)|\beta|$ and is therefore invertible. In particular, we can choose $\beta$ such that $\beta-2a\overline\beta=b$. Since both states are normalized, they agree up to an overall phase.
(c)$\Rightarrow$(a). The stellar function of a displaced squeezed vacuum is an exponential and hence has no zeros.
\end{proof}

\subsection{Finite rank}
\begin{theorem}[Finite-rank decomposition \cite{chabaud2020stellar}]\label{thm:can-finite}
A normalized state $\psi$ has finite stellar rank $m$ if and only if
\begin{equation}\label{eq:can-finite}
F_\psi(z)=P(z)\,G(z),\qquad P(z)=\prod_{j=1}^m(z-\zeta_j),\qquad G=Ce^{az^2+bz},\ |a|<1/2 .
\end{equation}
Then $G\in\mathcal B$, $G/\norm G$ is the stellar function of a Gaussian state $\ket{G_\psi}$, and
\begin{equation}\label{eq:can-decomp}
\ket\psi=\norm G\prod_{j=1}^m(a^\dagger-\zeta_j)\ket{G_\psi}
=\norm G\prod_{j=1}^m D(\overline\zeta_j)\,a^\dagger D(\overline\zeta_j)^\dagger\ket{G_\psi},
\end{equation}
where $\overline\zeta_1,\dots,\overline\zeta_m$ are the zeros of the Husimi function $Q_\psi$. The decomposition is unique up to a permutation of the factors.
\end{theorem}
\begin{proof}
Suppose that $F_\psi$ has exactly $m$ zeros, counted with multiplicity. We define $P$ to be the monic polynomial with these zeros and let $G=F_\psi/P$. By construction, the quotient is entire and zero-free. For sufficiently large $|z|$, we have $|P(z)|\geq1$, implying $|G|\leq|F_\psi|$ outside a disk. On the disk the quotient is continuous. It follows from Lemma~\ref{lem:can-integral} that $G\in\mathcal B$. Theorem~\ref{thm:can-rank0} fixes the Gaussian form of $G$. Furthermore, each partial product $G\prod_{j=1}^{k}(z-\zeta_j)$ belongs to $\mathcal B$ by Lemma~\ref{lem:can-gaussadm}. Thus every factor $a^\dagger-\zeta_j$ in Eq.~\eqref{eq:can-decomp} acts on a vector in $\Dom(a^\dagger)$. The second expression follows from $D(\beta)a^\dagger D(\beta)^\dagger=a^\dagger-\overline\beta$, and the Husimi zeros are $\overline\zeta_j$ using Eq.~\eqref{eq:can-overlap}. The zeros uniquely determine the monic polynomial $P$ and hence the quotient $G$. Conversely, since $G$ has no zeros, the stellar rank is equal to the degree of the polynomial.
\end{proof}

To relate the above factorization to the preparation of a state by Gaussian operations, we need to determine how squeezing affects the polynomial part of the stellar function. In general, squeezing changes the coefficients of this polynomial while preserving its degree~\cite{chabaud2020stellar}.

We consider a single-mode Gaussian unitary given by a finite product of displacements, squeezing operators, phase rotations and overall phases~\cite{weedbrook2012}. Each of these operations and its inverse preserve the common domain $\Dom(N^{1/2})$ in Eq.~\eqref{eq:can-domain}. To see this, we first observe that on Schwartz space,
\begin{equation}\label{eq:graph-norm}
 \|x h\|^2+\|h'\|^2=2\|a h\|^2+\|h\|^2
\end{equation}
by integration by parts. From their explicit expressions, translation, modulation and dilation preserve Schwartz space and are bounded with respect to this graph norm. Truncating the Hermite expansion shows that finite Hermite sums form a core. The estimates thus extend to the full domain by completion. Applying them also to the inverse operators gives equality of the domains. For a phase rotation, the invariance of the domain follows directly from its diagonal action in the number basis. This justifies the conjugation formulas on the common domain and their successive application to the images of finite Hermite sums.

\begin{proposition}[Core reduction and Gaussian invariance]\label{prop:corefull}
Let $V$ be a single-mode Gaussian unitary. A normalized vector has rank $m<\infty$ if and only if it is the image, under some Gaussian unitary, of a vector supported on levels $0,\ldots,m$ with nonzero coefficient at $m$. Moreover $V$ preserves rank, including infinite rank.
\end{proposition}
\begin{proof}
Let $G=F_{V\ket0}$ denote the stellar function of the transformed vacuum. Composing the displacement, squeezing and phase rotation formulas gives
$Va^\dagger V^\dagger=u a^\dagger+v a+wI$ with $|u|^2-|v|^2=1$. Taking the adjoint of this relation and using $(VaV^\dagger)V\ket0=0$, we have
\begin{equation}\label{eq:gaussian-ode}
 \bar u G'(z)+(\bar v z+\bar w)G(z)=0.
\end{equation}
The solution is $G=C\exp(Az^2+Bz)$ with $2A=-\bar v/\bar u$, $B=-\bar w/\bar u$ and $|2A|<1$. Acting on a polynomial times $G$, the transformed creation operator takes the form
\begin{equation}\label{eq:transformed-creation}
 P G\longmapsto G\big[vP'+((u+2Av)z+w+Bv)P\big].
\end{equation}
The Gaussian integrability condition ensures that all these products belong to the domains of multiplication and differentiation. Since $|u|>|v|$ and $|2A|<1$, the coefficient $u+2Av$ of the term of highest degree is nonzero. Starting from $P_0=1$, successive applications therefore produce polynomials $P_j$ of degree exactly $j$. In particular, $F_{V\ket j}=P_jG/\sqrt{j!}$.

Conversely, consider an arbitrary state of rank $m$. We normalize the Gaussian factor in Theorem~\ref{thm:can-finite} and choose a Gaussian unitary $V$ which maps the vacuum to this state. Since the polynomials $P_0,\ldots,P_m$ form a triangular basis, we can expand the polynomial of the original state in this basis, with a nonzero coefficient for the highest degree. By applying $V^\dagger$, we recover the desired state with finite Fock support. The composition of a second Gaussian unitary with $V$ is again Gaussian. The above calculation thus proves invariance for every finite rank. If a Gaussian unitary mapped a state of infinite rank to one of finite rank, its inverse would contradict the finite-rank result.
\end{proof}

\begin{example}[The squeezed two-photon state]
For $V=S(r)$ with real $r$, put $u=\cosh r$, $v=\sinh r$. Then $2A=-v/u$, $B=w=0$ and $u+2Av=1/u$. The first two unnormalized polynomials are
\begin{equation}\label{eq:squeezed-polynomials}
 P_1(z)=z/u,\qquad P_2(z)=z^2/u^2+v/u .
\end{equation}
For $r\ne0$, the double zero of the two-photon state splits into two simple zeros. The total multiplicity remains two. In particular, a translation of the zeros alone cannot describe the action of squeezing.
\end{example}

\subsection{Examples}
\begin{itemize}[leftmargin=2em]
\item \emph{Coherent states.} Since $F_{\ket\alpha}=e^{-|\alpha|^2/2}e^{\alpha z}$ has no zeros, a displaced vacuum has rank zero.
\item \emph{Squeezed vacuum.} From Eq.~\eqref{eq:can-squeezed}, the squeezed vacuum has zero stellar rank, with $|a|=\tfrac12\tanh r<1/2$. The limiting case $|a|=1/2$ corresponds to infinite squeezing and is excluded by Lemma~\ref{lem:can-gaussadm}.
\item \emph{Fock states.} For a number state, $F_{\ket n}=z^n/\sqrt{n!}$. The rank is $n$ since the only possible zero is at the origin, with multiplicity $n$. The corresponding Husimi function is $Q_{\ket n}(\alpha)=|\alpha|^{2n}e^{-|\alpha|^2}/(\pi n!)$. More generally, the displaced number state $D(\beta)\ket n$ has rank $n$, with the zero shifted to $\overline\beta$.
\item \emph{Photon-added coherent states.} The normalized state $a^\dagger\ket\alpha/\sqrt{1+|\alpha|^2}$ has stellar function $ze^{\alpha z}e^{-|\alpha|^2/2}/\sqrt{1+|\alpha|^2}$ and hence rank one. The normalization follows from $\norm{a^\dagger\ket\alpha}^2=\langle\alpha|aa^\dagger|\alpha\rangle=1+|\alpha|^2$.
\item \emph{Cat states.} For $\alpha\neq0$, the even superposition $\ket\alpha+\ket{-\alpha}$ has a stellar function proportional to $\cosh(\alpha z)$. The zeros are given by $z=i\pi(k+\tfrac12)/\alpha$, $k\in\mathbb Z$. Thus the state has infinite stellar rank even though its stellar function has order one.
\end{itemize}

\medskip
\noindent\emph{Photon and photon-pair representations.}
The even cat state illustrates the dependence of the stellar rank on the choice of the elementary excitation introduced in Section~\ref{sec:pairintro}. Consider an arbitrary even state $\ket\psi=\sum_{n\ge0}d_n\ket{2n}_{\rm ph}$ in the photon number basis. In the photon-pair basis, the same state has expansion coefficient $d_n$ at level $n$. The two stellar functions are related by
\begin{equation}\label{eq:pair-stellar-map}
 F_{\rm ph}(z)=\sum_{n\ge0}d_n\frac{z^{2n}}{\sqrt{(2n)!}}
              =F_{\rm pair}(z^2),\qquad
 F_{\rm pair}(t)=\sum_{n\ge0}d_n\frac{t^n}{\sqrt{(2n)!}} .
\end{equation}
Consequently, each nonzero root in the photon-pair representation gives rise to two roots of the same multiplicity in the photon representation, whereas a root at the origin doubles in multiplicity. For example, the state $\ket{2}_{\rm ph}=\ket{1}_{\rm pair}$ has stellar ranks two and one in the two representations, respectively. The even cat state is an eigenstate of $a^2$ with eigenvalue $\alpha^2$, and its stellar function in the pair representation is proportional to $\cosh(\alpha\sqrt t)$. The corresponding photon zeros coincide with those calculated above. Thus, in comparing stellar ranks, we need to specify the excitation associated with each number state.

\subsection{Topology of the hierarchy}
Let $\mathcal R_m$ denote the set of normalized rays of stellar rank $m$. For standard bosons, $\bigcup_{k\leq m}\mathcal R_k$ is closed in trace distance, the closure of $\mathcal R_m$ is $\bigcup_{k\leq m}\mathcal R_k$, and the finite-rank states form a dense set~\cite{chabaud2020stellar}. The closedness follows from Rouch\'e's theorem (or Hurwitz's theorem) and the locally uniform convergence implied by Eq.~\eqref{eq:can-eval}. The density follows by truncating the Fock expansion. We recover these results by setting $\varphi(n)=n$ in Theorems~\ref{thm:closed} and \ref{thm:stratum}, since conditions (E) and (C) are satisfied. For general weights, we derive a quantitative lower bound on the distance of a pure state from states of lower rank in Proposition~\ref{prop:witness} and discuss an ensemble version of this witness for mixed states in Section~\ref{sec:ops}.

\clearpage
\subsection{From photons to generalized bosons}\label{sec:map}
For standard bosons, a coherent state can be characterized as a displaced vacuum or as an eigenstate of the annihilation operator, and it has zero stellar rank. For generalized bosons, these properties need no longer coincide. We summarize the comparison below and give the corresponding results in the last column.

\begin{center}
\refstepcounter{table}\label{tab:road}
\textbf{Table \thetable. Stellar rank for photons and generalized bosons}\par
\smallskip
\small
\setlength{\tabcolsep}{4pt}
\renewcommand{\arraystretch}{1.03}
\begin{tabular}{@{}>{\raggedright\arraybackslash}p{.242\linewidth}>{\raggedright\arraybackslash}p{.495\linewidth}>{\raggedright\arraybackslash}p{.219\linewidth}@{}}
\toprule
\textbf{Ordinary photons} & \textbf{Generalized bosons} & \textbf{Results}\\
\midrule
\multicolumn{3}{@{}l}{\textbf{States and their analytic representation}}\\[2pt]
$z^n/\sqrt{n!}$ and a Gaussian integral norm &
The basis functions are $z^n/\Phi_n$. The coefficient norm requires no integral measure or resolution of the identity. &
\S\ref{sec:setup}, Prop.~\ref{prop:kernel}\\
\addlinespace
Coherent probes determine the state &
Derivatives of overlaps recover coefficients. A terminating ladder requires a finite basis. &
\S\ref{sec:recover}, Props.~\ref{prop:local} and \ref{prop:finite}\\
\addlinespace
Growth order at most two &
The state order is at most $\rho_\Phi$. The kernel has order $\rho_\Phi/2$. &
\S\ref{sec:growthmap}, Prop.~\ref{prop:growth}\\
\addlinespace
Photon addition supplies a zero &
Division must preserve the space. Under (A), each zero gives a creation factor $b^\dagger-\zeta$. &
\S\ref{sec:factor}, Thm.~\ref{thm:division} and Cor.~\ref{cor:creation}\\
\addlinespace
Rank zero means a pure Gaussian &
Under (A) and (B), $Ce^Q$ must be normalizable in addition to satisfying $\deg Q\le\lfloor\rho_\Phi\rfloor$. &
\S\ref{sec:factor}, Thm.~\ref{thm:factor} and \S\ref{subsec:power}\\
\midrule
\multicolumn{3}{@{}l}{\textbf{Rank, approximation and coherent states}}\\[2pt]
Closed rank bounds and dense finite ranks &
Both hold under (E). The closure of each exact rank stratum is determined under (E) and (C). &
\S\ref{sec:topology}, Thms.~\ref{thm:closed} and \ref{thm:stratum}\\
\addlinespace
Finite rank allows infinite Fock support &
Under (A) with $\rho_\Phi<1$, finite rank forces finite support. Truncation is optimal. &
\S\ref{sec:collapse}, Thm.~\ref{thm:collapse} and Cor.~\ref{cor:optimal}\\
\addlinespace
Coherent states have rank zero &
The coherent rank counts the zeros of $\KK$. At finite order the positive coefficients of $Pe^Q$ determine the ladder. &
\S\ref{sec:coherent}, Thms.~\ref{thm:coherentstructure}, \ref{thm:recurrence} and \ref{thm:ordertwo}\\
\addlinespace
The photon steps are $\sqrt n$ &
At most one ladder with a given tail has finite coherent rank. We compute the trace distance for one modified weight. &
\S\ref{sec:coherent}, Thm.~\ref{thm:finitechange} and Prop.~\ref{prop:distance}\\
\addlinespace
$\varphi(n)=n$ and $\KK(t)=e^t$ &
Power laws, parabosons and $q$-oscillators give distinct kernels. Rank jumps in the Arik--Coon limit. &
\S\S\ref{subsec:power}--\ref{subsec:q} and \S\ref{sec:modeltable}\\
\midrule
\multicolumn{3}{@{}l}{\textbf{Operations and several modes}}\\[2pt]
Annihilation acts as differentiation &
$b z^n=\varphi(n)z^{n-1}$ for $n\ge1$. Ordinary differentiation is proportional to $b$ only for linear weights. &
\S\ref{sec:setup} and \S\ref{sec:diffmap}, Prop.~\ref{prop:comm}\\
\addlinespace
Displacements translate zeros &
The domain of translation matters. Displacing the vacuum and shifting the ladder are distinct operations. &
\S\ref{sec:diffmap}, Prop.~\ref{prop:W} and \S\ref{sec:rigidmap}\\
\addlinespace
Rank witnesses and mixtures &
A circle estimate gives a pure-state witness and an ensemble bound for mixtures. &
\S\ref{sec:topology}, Prop.~\ref{prop:witness} and \S\ref{sec:mixmap}\\
\addlinespace
Quadratic generators describe squeezing &
Quadratic closure on the finite Fock span selects a parity-dependent family. &
\S\ref{sec:operators}, Thm.~\ref{thm:quadratic}\\
\addlinespace
One variable gives isolated zeros &
Product kernels extend to several modes. Zeros can form lines, and counts depend on the slice. &
\S\ref{sec:multi}, Prop.~\ref{prop:tensormap} and \S\ref{sec:slicesmap}\\
\bottomrule
\end{tabular}
\end{center}
\noindent\small Conditions (E), (A), (B) and (C) are defined in Section~\ref{sec:setup} and compared for several models in Table~\ref{tab:eabc}. The coherent ranks refer to nonzero amplitudes.\normalsize
\clearpage

\section{Generalized bosons and their weighted analytic representation}\label{sec:setup}
In this section, we extend the Bargmann representation to generalized bosons. We show that the normalization function $\KK$ of the coherent states determines the reproducing kernel and relate the growth orders of the kernel and the stellar functions to the ladder weights.

\subsection{Fock states and conditions on the ladder weights}
Let $\FF=\ell^2(\NN)$ be the Fock space with an orthonormal basis $\{\ket n:n\in\NN\}$, and let $\DD$ denote the finite linear span of the basis states. We define
\begin{equation}\label{eq:weights}
\varphi(0)=0,\quad \varphi(n)>0\ (n\geq1),\quad
\lambda_n=\sqrt{\varphi(n)},\quad
\Phi_0=1,\quad \Phi_n=\prod_{j=1}^n\lambda_j,
\quad w_n=\Phi_n^2.
\end{equation}
For standard bosons, $\varphi(n)=n$, which gives $\Phi_n=\sqrt{n!}$ and $w_n=n!$. On $\DD$, we define the ladder operators by
\begin{equation}\label{eq:ladder}
b\ket n=\lambda_n\ket{n-1}\ (n\geq1),\quad b\ket0=0,
\qquad b^\dagger\ket n=\lambda_{n+1}\ket{n+1},\quad N\ket n=n\ket n.
\end{equation}
For $\psi\in\FF$, the domains of the corresponding closed weighted shifts are
\begin{equation}\label{eq:ladder-domains}
\Dom(b)=\Bigl\{\psi:\sum_{n\geq1}\varphi(n)|\psi_n|^2<\infty\Bigr\},\qquad
\Dom(b^\dagger)=\Bigl\{\psi:\sum_{n\geq0}\varphi(n+1)|\psi_n|^2<\infty\Bigr\}.
\end{equation}
Truncating the coefficients gives graph-norm convergence for either shift. Testing the adjoint identity on each number state gives precisely the other shift with its stated domain. On $\DD$, we have $b^\dagger b=\varphi(N)$, $bb^\dagger=\varphi(N+1)$ and $[N,b]=-b$. Thus the number operator can differ from $b^\dagger b$ for a generalized boson.

To compare with Ref.~\cite{kuo2022generalized}, let $F(n)$ denote the diagonal element of $[b,b^\dagger]$, with the bosonic factor normalized by $f(0)=1$. Then
\begin{equation}\label{eq:commutator-sums}
 F(n)=\varphi(n+1)-\varphi(n),\qquad
 \varphi(n)=\sum_{j=0}^{n-1}F(j),\qquad
 f(n)=\norm{(b^\dagger)^n\ket0}=\Phi_n .
\end{equation}
Equation~\eqref{eq:ladder} applied successively gives the last equality. Here $F(n)$ denotes the commutator element and $F_\psi(z)$ the stellar function. We require positive partial sums of the commutator elements and specify additional growth conditions as needed.

Conditions (E) and (B) concern the product $\Phi_n$, while (A) and (C) concern the individual transitions. In (B) we require $\Phi_n>1$ eventually, and interpret $\rho_\Phi$ as a growth order under (E).
\begin{align}
&\Phi_n^{1/n}\longrightarrow\infty; &&\text{(E)}\label{eq:E}\\
&\lambda_n\longrightarrow\infty; &&\text{(A)}\label{eq:A}\\
&\rho_\Phi:=\limsup_{n\to\infty}\frac{n\log n}{\log\Phi_n}<\infty; &&\text{(B)}\label{eq:B}\\
&\log\varphi(n)=o(n). &&\text{(C)}\label{eq:C}
\end{align}
For standard bosons, setting $\varphi(n)=n$ gives $\lambda_n=\sqrt n$ and $\Phi_n=\sqrt{n!}$. Stirling's formula yields
\begin{equation}\label{eq:canonical-growth}
 \log\Phi_n=\tfrac12 n\log n-\tfrac12 n+O(\log n),\qquad
 \Phi_n^{1/n}\sim\sqrt{n/e},\qquad \rho_\Phi=2 .
\end{equation}
Thus (E) and (B) follow from the factorial growth. Conditions (A) and (C) follow from $\sqrt n\to\infty$ and $\log n=o(n)$, respectively.

In general, (A) implies (E). For any $L>0$, all but finitely many $\lambda_j$ exceed $L$, so $\liminf\Phi_n^{1/n}\ge L$. Alternating large and bounded amplitudes can violate the converse. Under (E), $\log\Phi_n$ is eventually positive, but $\rho_\Phi$ may be infinite. No monotonicity is assumed.

\newpage
\noindent We use the four assumptions as follows.
\begin{itemize}[leftmargin=2em]
\item Under (E), every state has an entire stellar function and the kernel $\KK$ is also entire. This condition suffices for the analytic representation, the closedness and witness results in Section~\ref{sec:topology}, and the kernel and rigidity results in Section~\ref{sec:coherent} (Lemma~\ref{lem:coherentrank} and Theorems~\ref{thm:recurrence} and \ref{thm:finitechange}).
\item We use (A) to show that division by a zero preserves the Hilbert space (Theorem~\ref{thm:division}). This property enters the factorization of general states and the proof of the collapse theorem.
\item Condition (B) imposes a finite growth order. It allows us to express the zero-free factor of a finite-rank state as the exponential of a \emph{polynomial}. For general states, we use (B) together with (A) in Theorem~\ref{thm:factor}. For coherent states, (E) and (B) suffice in Theorem~\ref{thm:coherentstructure}.
\item We use (C) only in determining the closure of the set of states of a given rank (Theorem~\ref{thm:stratum}).
\end{itemize}
We emphasize the difference between the growth parameter $\rho_\Phi$ of the ladder in (B) and the order $\rho(\KK)$ of the kernel. In Proposition~\ref{prop:growth}, we show that $\rho(\KK)=\rho_\Phi/2$, whereas the stellar function of a state can have order as large as $\rho_\Phi$. For example, for standard bosons, $\rho_\Phi=2$ and the kernel $\KK(t)=e^t$ has order one.

\begin{center}
\refstepcounter{table}\label{tab:eabc}
\textbf{Table \thetable. Growth conditions for generalized bosons}\par
\smallskip
\small
\setlength{\tabcolsep}{3.5pt}
\renewcommand{\arraystretch}{1.15}
\begin{tabular*}{\linewidth}{@{\extracolsep{\fill}}llccccc@{}}
\toprule
Model & $\varphi(n)$ or defining data & (E) & (A) & (B) & (C) & $\rho_\Phi$\\
\midrule
\textbf{Ordinary boson} & $n$ & Yes & Yes & Yes & Yes & $2$\\
Photon pairs (\S\ref{sec:pairintro}) & $2n(2n-1)$ & Yes & Yes & Yes & Yes & $1$\\
Power law (\S\ref{subsec:power}) & $n^s$, $s>0$ & Yes & Yes & Yes & Yes & $2/s$\\
Parabose (\S\ref{subsec:parabose}) & $\varphi_p(n)$, $p>0$ & Yes & Yes & Yes & Yes & $2$\\
Quadratic kernel (Prop.~\ref{prop:quadgrowth}) & $\KK(t)=e^{at+bt^2}$, $a,b>0$ & Yes & Yes & Yes & Yes & $4$\\
\midrule
Alternating steps (Ex.~\ref{ex:paired}) & $\KK(t)=(1+t)e^{t^2}$ & Yes & \textbf{No} & Yes & Yes & $4$\\
Logarithmic steps & $\log(n+1)$ & Yes & Yes & \textbf{No} & Yes & $\infty$\\
Arik--Coon (\S\ref{subsec:q}) & $q>1$ & Yes & Yes & Yes & \textbf{No} & $0$\\
Biedenharn--Macfarlane & $q>0$, $q\ne1$ & Yes & Yes & Yes & \textbf{No} & $0$\\
\midrule
Arik--Coon (\S\ref{subsec:q}) & $0<q<1$ & \textbf{No} & \textbf{No} & \textbf{No} & Yes & ---\\
\bottomrule
\end{tabular*}
\end{center}
\noindent\small In the last row, $\varphi(n)\to1/(1-q)$. Thus (C) holds, but $\log\Phi_n\sim-\tfrac n2\log(1-q)$ and the ratio in (B) diverges. A dash indicates that the kernel has a finite radius of convergence.\normalsize

For a structure function satisfying $\varphi(n)\sim c n^s$ with $c,s>0$, summing the logarithms of the transition amplitudes gives $\log\Phi_n=(s/2)n\log n+O(n)$. This calculation applies to the first five rows, including the quadratic-exponential kernel by Proposition~\ref{prop:quadgrowth}. In particular, photons and photon pairs satisfy all four conditions. Their coherent ranks, however, are different since the corresponding kernels have different zero sets.

To illustrate the difference between the conditions, consider Example~\ref{ex:paired}, where $\varphi(2j)=j$ for $j\ge1$ and $\varphi(2j+1)=1$ for $j\ge0$. In this case, $\Phi_{2j}=\Phi_{2j+1}=\sqrt{j!}$. Hence (E) holds with growth order four, although (A) fails. For logarithmically growing weights, (A) implies (E), whereas $\log\Phi_n\le(n/2)\log\log(n+1)$ gives $\rho_\Phi=\infty$. Both models satisfy (C).

For the two exponentially growing $q$-deformations, $\log\varphi(n)=n\log Q+O(1)$, where $Q=q>1$ for Arik--Coon and $Q=\max(q,q^{-1})>1$ for Biedenharn--Macfarlane. Thus (C) fails, whereas $\log\Phi_n=(n^2/4)\log Q+O(n)$ implies that the growth order is zero. Nevertheless, we can still determine the closure of each rank stratum in these two models. By Theorem~\ref{thm:collapse}, the rank of a state of finite support is the highest occupied level. Adding an arbitrarily small nonzero component at level $m$ to a state supported below $m$ and normalizing the resulting vector gives one inclusion in $\overline{\mathcal R_m}=\mathcal R_{\le m}$. The reverse inclusion follows from Theorem~\ref{thm:closed}.

\newpage
\begin{definition}
Under (E), define
\begin{equation}\label{eq:space}
\HH=\Bigl\{f(z)=\sum_{n\geq0}c_nz^n:
\norm f_\Phi^2:=\sum_{n\geq0}|c_n|^2\Phi_n^2<\infty\Bigr\},
\qquad
(U\psi)(z)=F_\psi(z)=\sum_{n\geq0}\psi_n\frac{z^n}{\Phi_n}.
\end{equation}
We use the convention that the inner product is conjugate-linear in its first argument. The \emph{stellar rank} $\rank(\psi)$ of a nonzero state $\psi$ is defined as the number of zeros of $F_\psi$ in $\CC$, counted with multiplicity. We set the rank equal to $\infty$ if the number of zeros is infinite. Clearly, the rank depends only on the ray of $\psi$. We call an entire function \emph{admissible} if it belongs to $\HH$, i.e., if it represents a state which need not be normalized.
\end{definition}

For standard bosons, the expansion coefficients of an unnormalized coherent state in the Fock basis are $\alpha^n/\sqrt{n!}$. Since their squared norm is $\sum_{n\ge0}|\alpha|^{2n}/n!=e^{|\alpha|^2}$, the normalization factor is given by $e^{-|\alpha|^2/2}$. We can proceed analogously for generalized bosons by solving the eigenvalue equation for the annihilation operator.

More specifically, let $v=\sum_{n\ge0}v_n\ket n$ satisfy $bv=\alpha v$. By comparing the coefficients of $\ket n$ on both sides and iterating the resulting recurrence relation starting from the vacuum, we obtain
\begin{equation}\label{eq:eigenvector-coefficients}
 \lambda_{n+1}v_{n+1}=\alpha v_n\quad(n\ge0),\qquad
 v_n=v_0\frac{\alpha^n}{\lambda_1\cdots\lambda_n}
     =v_0\frac{\alpha^n}{\Phi_n}\quad(n\ge1).
\end{equation}
Choosing the overall phase such that $v_0>0$ and using the orthonormality of the Fock states, we have
\begin{equation}\label{eq:eigenvector-normalization}
 1=\norm v^2=v_0^2\sum_{n\ge0}\frac{|\alpha|^{2n}}{\Phi_n^2}.
\end{equation}
We therefore define the normalization function $\KK(t)=\sum_{n\ge0}t^n/\Phi_n^2$. Under (E), the series converges for any complex number $t$ by the root test. Since the constant term is one and all the coefficients are positive, $\KK(|\alpha|^2)\ge1$. Consequently, $v_0=1/\sqrt{\KK(|\alpha|^2)}$. The recurrence relation also gives
\begin{equation}\label{eq:annihilation-domain}
 \sum_{n\ge1}\varphi(n)|v_n|^2
 =|\alpha|^2\sum_{n\ge0}|v_n|^2=|\alpha|^2,
\end{equation}
which shows that the normalized state belongs to $\Dom(b)$ and satisfies the eigenvalue equation.

Although the normalization of a single coherent state only involves $t=|\alpha|^2$, the overlap between two coherent states depends on the same function evaluated at a complex argument. To see this, let $u_\alpha=\sum_{n\ge0}(\alpha^n/\Phi_n)\ket n$ be the unnormalized eigenstate with vacuum amplitude one. Taking the inner product of two such states gives
\begin{equation}\label{eq:unnormalized-overlap}
 \langle u_\alpha,u_\beta\rangle
 =\sum_{n\ge0}\frac{(\overline\alpha\beta)^n}{\Phi_n^2}
 =\KK(\overline\alpha\beta).
\end{equation}
For $\beta=\alpha$, this expression reduces to the squared norm. We now fix the amplitude of the coherent probe and replace the second state by an arbitrary vector. For $w\in\CC$, the overlap becomes
\begin{equation}\label{eq:probe-evaluation}
 \langle u_{\overline w},\psi\rangle
 =\sum_{n\ge0}\frac{w^n\psi_n}{\Phi_n}=F_\psi(w).
\end{equation}
Thus, evaluating the stellar function at $w$ is equivalent to calculating an overlap in the Fock space. In the following proposition, we show that the corresponding unnormalized coherent state is mapped by $U$ to the reproducing kernel $K_w$.

\begin{proposition}[The unitary stellar map and its reproducing kernel]\label{prop:kernel}
Assume (E). Every element of $\HH$ is entire, and the mapping $U:\FF\to\HH$ is unitary. The image of the number basis is the orthonormal basis $e_n(z)=z^n/\Phi_n$. In terms of the normalization function, we have
\begin{equation}\label{eq:kernel}
\KK(t)=\sum_{n\ge0}\frac{t^n}{\Phi_n^2}=\sum_{n\ge0}\frac{t^n}{w_n},
\qquad K_w(z)=\KK(z\overline w).
\end{equation}
For each $w\in\CC$, the vector $K_w\in\HH$ reproduces the value of every $f\in\HH$ via
\begin{equation}\label{eq:eval}
 f(w)=\langle K_w,f\rangle_\Phi,\qquad
 |f(w)|\le \norm f_\Phi\sqrt{\KK(|w|^2)}.
\end{equation}
Convergence in $\HH$ therefore implies uniform convergence on every compact set.
\end{proposition}

\begin{proof}

We first show that the power series defining the kernel and the stellar functions converge on the complex plane. For a fixed $t$, the $n$th root of the absolute value of the $n$th term in $\KK(t)$ is $|t|/\Phi_n^{2/n}$, which approaches zero by (E). Thus $\KK$ is entire. For $f(z)=\sum_n c_nz^n$, we write the absolute value of each term as the product of $|c_n|\Phi_n$ and $|z|^n/\Phi_n$. Applying the Cauchy--Schwarz inequality on $|z|\le R$, we obtain
\begin{equation}\label{eq:power-series-tail}
 \sum_{n\ge N}|c_n z^n|
 \le \left(\sum_{n\ge N}|c_n|^2\Phi_n^2\right)^{1/2}
     \left(\sum_{n\ge N}\frac{R^{2n}}{\Phi_n^2}\right)^{1/2}
 \le \left(\sum_{n\ge N}|c_n|^2\Phi_n^2\right)^{1/2}\sqrt{\KK(R^2)} .
\end{equation}
Since the first factor approaches zero as $N\to\infty$, the series converges uniformly on every disk and defines an entire function.

Next, we show that the transformation preserves the inner product. The coefficient of $z^n$ in $U\psi$ is $\psi_n/\Phi_n$. Substituting the expansion coefficients of the two states in the inner product, we find that the two factors of $1/\Phi_n$ cancel the weight, giving
\begin{equation}\label{eq:stellar-isometry}
 \langle U\psi,U\chi\rangle_\Phi
 =\sum_{n\ge0}\overline{\left(\frac{\psi_n}{\Phi_n}\right)}
   \frac{\chi_n}{\Phi_n}\,\Phi_n^2
 =\sum_{n\ge0}\overline{\psi_n}\chi_n=\langle\psi\mid\chi\rangle .
\end{equation}
Conversely, for any function in the weighted space, the sequence $\psi_n=c_n\Phi_n$ is square summable by Eq.~\eqref{eq:space} and satisfies $U\psi=f$. Hence $U$ is surjective, and the orthonormal basis follows from $U\ket n=e_n$.

To derive the reproducing property, we set $K_w=Uu_{\overline w}$ as suggested by the overlap. The coefficient of $\ket n$ in $u_{\overline w}$ is $\overline w^{\,n}/\Phi_n=\overline{e_n(w)}$, giving
\begin{equation}\label{eq:kernel-expansion}
 K_w(z)=\sum_{n\ge0}\overline{e_n(w)}e_n(z)
 =\sum_{n\ge0}\frac{\overline w^{\,n}z^n}{\Phi_n^2},
 \qquad \norm{K_w}_\Phi^2=\sum_{n\ge0}|e_n(w)|^2=\KK(|w|^2)<\infty .
\end{equation}
The inner product with $f$ is $\langle K_w,f\rangle_\Phi=\sum_n e_n(w)c_n\Phi_n=f(w)$. The Cauchy--Schwarz inequality gives Eq.~\eqref{eq:eval}.

Finally, for $f_j\to f$ in $\HH$, positivity of the Taylor coefficients of the kernel implies
\begin{equation}\label{eq:compact-convergence}
 \sup_{|w|\le R}|f_j(w)-f(w)|\le\sqrt{\KK(R^2)}\,\norm{f_j-f}_\Phi\longrightarrow0 .
\end{equation}
This proves local uniform convergence since every compact subset of $\CC$ is contained in a disk of finite radius.
\end{proof}

Thus $\HH$ is a reproducing kernel Hilbert space. For standard bosons, $\KK(t)=e^t$ and Eq.~\eqref{eq:eval} reduces to $|f(w)|\le\norm f_\Phi e^{|w|^2/2}$. In general, for an entire function to represent a physical state, its coefficients must satisfy the norm condition in Eq.~\eqref{eq:space}. For such a function, we use $f(b^\dagger)\ket0$ to denote the norm-convergent series $\sum_n c_n\Phi_n\ket n$.

Under this representation, the multiplication operator $M_zf=zf$ with domain $\Dom(M_z)=\{f\in\HH:zf\in\HH\}$ corresponds to $b^\dagger$, and its adjoint corresponds to $b$. In fact, $M_ze_n=\lambda_{n+1}e_{n+1}$ and $M_z^*e_n=\lambda_ne_{n-1}$ for $n\ge1$, with $M_z^*e_0=0$. The polynomials form a core for both operators.

\subsection{Generalized coherent states as normalized kernels}\label{sec:kernelstates}

Substituting the vacuum amplitude derived before Proposition~\ref{prop:kernel} into the Fock expansion gives the normalized coherent state

\begin{equation}\label{eq:coherent}
 \ket\alpha_\Phi=\frac{1}{\sqrt{\KK(|\alpha|^2)}}\sum_{n\ge0}\frac{\alpha^n}{\Phi_n}\ket n .
\end{equation}

The expansion coefficient of the coherent state contains one factor of $1/\Phi_n$. A second factor comes from $U\ket n=z^n/\Phi_n$, so that
\begin{equation}\label{eq:normalized-kernel}
 \boxed{\displaystyle
 (U\ket\alpha_\Phi)(z)=
 \frac{1}{\sqrt{\KK(|\alpha|^2)}}\sum_{n\ge0}\frac{(\alpha z)^n}{\Phi_n^2}
 =\frac{K_{\overline\alpha}(z)}{\norm{K_{\overline\alpha}}_\Phi}.}
\end{equation}
The complex conjugation of the coherent amplitude follows from our convention $K_w(z)=\KK(z\overline w)$. In particular, to evaluate the stellar function at $z$, we use a coherent state with amplitude $\overline z$. By unitarity and the reproducing property,
\begin{equation}\label{eq:coherentstellar}
 F_{\ket\alpha_\Phi}(z)=\frac{\KK(\alpha z)}{\sqrt{\KK(|\alpha|^2)}},
 \qquad F_\psi(z)=\sqrt{\KK(|z|^2)}\,{}_\Phi\langle\overline z\mid\psi\rangle .
\end{equation}
In deriving these relations, we have used only the number basis and its inner product. We do not require a resolution of the identity in terms of coherent states or a measure solving the associated moment problem.

Dividing the inner product of $u_\alpha$ and $u_\beta$ by their respective norms gives the coherent-state overlap
\begin{equation}\label{eq:coherent-overlap}
 {}_\Phi\langle\alpha\mid\beta\rangle_\Phi
 =\frac{\KK(\overline\alpha\beta)}
 {\sqrt{\KK(|\alpha|^2)\KK(|\beta|^2)}} .
\end{equation}
For standard bosons, the numerator is an exponential function and the overlap is always nonzero. For the photon pairs considered in Section~\ref{sec:pairintro}, the numerator vanishes, for example, at $\overline\alpha\beta=-\pi^2/4$. Thus it is possible to have two orthogonal coherent states of photon pairs.

In general, for $\alpha\ne0$, every zero $\tau$ of $\KK$ corresponds to a zero $z=\tau/\alpha$ of $F_{\ket\alpha_\Phi}$ with the same multiplicity. Varying the nonzero amplitude therefore changes the positions of the zeros while preserving the stellar rank. For $\alpha=0$, we recover the vacuum state with stellar function $1$. We use this observation to classify the coherent states in Section~\ref{sec:coherent}.

\subsection{Reconstruction from overlaps and the finite ladder}\label{sec:recover}
The above relation between the overlap and the stellar function also allows us to reconstruct the state if the complex amplitudes, including their relative phases, are known.

\begin{proposition}[Local reconstruction]\label{prop:local}
Under (E), the amplitude function on any set with a finite accumulation point determines $\psi$. In particular,
\begin{equation}\label{eq:local-reconstruction}
 \psi_n=\frac{\Phi_n}{n!} F_\psi^{(n)}(0)
 =\frac{\Phi_n}{2\pi R^n}\int_0^{2\pi} F_\psi(Re^{i\theta})e^{-in\theta}\,d\theta
 \quad (R>0).
\end{equation}
If two normalized states give the same modulus of the overlaps on an open disk, they differ by a constant phase.
\end{proposition}
\begin{proof}
Let $A(w)={}_\Phi\langle\overline w\mid\psi\rangle$. From Eq.~\eqref{eq:coherentstellar}, multiplying the overlap by $\sqrt{\KK(|w|^2)}$ converts $A(w)$ into $F_\psi(w)$. This step is necessary since the normalization factor itself depends on $|w|$. By the identity theorem, the values on a set with a finite accumulation point determine $F_\psi$ on the entire complex plane. To obtain the expansion coefficient at level $n$, we integrate the series on a circle and use the orthogonality of the Fourier modes,
\begin{equation}\label{eq:circle-coefficients}
 \frac1{2\pi}\int_0^{2\pi}F_\psi(Re^{i\theta})e^{-in\theta}\,d\theta
 =\sum_{k\ge0}\frac{\psi_k R^k}{\Phi_k}
 \frac1{2\pi}\int_0^{2\pi} e^{i(k-n)\theta}\,d\theta
 =\frac{\psi_n R^n}{\Phi_n}.
\end{equation}
Proposition~\ref{prop:kernel} justifies integrating the series term by term. The angular integral divided by $2\pi$ is one for $k=n$ and zero otherwise. After removing the radial factor, the coefficient is $F_\psi^{(n)}(0)/n!$ by Taylor's formula.

Suppose now that we only know the absolute values of the overlaps. The corresponding stellar functions $F,G$ have the same modulus on the given disk. Since the states are normalized, we cannot have $G\equiv0$. Thus there exists a smaller disk on which $G\ne0$. The quotient $F/G$ is holomorphic on this disk and takes values on the unit circle. By the open mapping theorem, it is a constant $e^{i\theta}$. Applying the identity theorem to $F-e^{i\theta}G$ extends the equality to the whole plane, including the zeros. The result follows by applying $U^{-1}$.
\end{proof}
The positions and multiplicities of the zeros alone are insufficient for reconstructing a state. For example, the vacuum and all standard coherent states have the same empty zero set.

So far we have allowed the occupation number of a single mode to be arbitrarily large. For a spin $S$, the occupation number at each site is bounded by $2S$. This restriction truncates the stellar function to a polynomial and makes the annihilation operator nilpotent. The following proposition describes how these two properties affect the stellar rank and the existence of coherent states on a finite ladder.

\begin{proposition}[Truncation at level $M$]\label{prop:finite}
Consider a ladder with $M+1$ levels, positive transition amplitudes $\lambda_1,\ldots,\lambda_M$ and $b^\dagger\ket M=0$. The analytic space consists of polynomials of degree at most $M$ with squared norm $\sum_{n=0}^M |c_n|^2\Phi_n^2$. The stellar rank of a nonzero state is the highest occupied level. All eigenvectors of the annihilation operator are multiples of the vacuum. For $0\le m\le M$, the closure of the rank-$m$ rays consists of all rays supported on the levels $0,\ldots,m$.
\end{proposition}
\begin{proof}
By the definition of the coefficient norm, the polynomials $z^n/\Phi_n$ form an orthonormal basis. If $\psi_m$ is the last nonzero expansion coefficient, the polynomial has degree $m$. By the fundamental theorem of algebra, it has exactly $m$ zeros counted with multiplicity.

Since the ladder terminates, applying $b$ successively $M+1$ times annihilates every state. In particular, $bv=\alpha v$ with $v\ne0$ implies $\alpha^{M+1}=0$. Comparing coefficients in $bv=0$ gives $\lambda_n v_n=0$ for $1\le n\le M$. The positivity of the transition amplitudes then implies that only the vacuum component can be nonzero.

Finally, the subspace spanned by the levels $0,\ldots,m$ is closed and thus contains all limits of rank-$m$ rays. Conversely, given a normalized state $v$ supported strictly below level $m$, the normalized state $(v+\epsilon\ket m)/\sqrt{1+|\epsilon|^2}$ has rank $m$ for any $\epsilon\ne0$ and converges to $v$ as the perturbation approaches zero.
\end{proof}

\begin{example}[Spin one and the choice of polynomial]
For a spin $S$, let $M=2S$ and $b=S_-$. The corresponding structure function is $\varphi(n)=n(M-n+1)$, giving $w_n=n!M!/(M-n)!$. For a spin-one system with $M=2$, the state $(\ket0+\ket2)/\sqrt2$ is represented by $(1+z^2/2)/\sqrt2$ with zeros at $\pm i\sqrt2$, whereas the vacuum has no finite zeros. Here we use an affine variable with the weights determined by the spin ladder. A homogeneous spin polynomial which includes roots at infinity gives a different counting convention. In our finite-dimensional representation, the creation operator acts by multiplication by $z$ followed by removal of the term of degree $M+1$.
\end{example}

\subsection{Growth order of the kernel and of states}\label{sec:growthmap}
We now relate the growth of the transition amplitudes to the growth of the analytic functions. For an entire function $f$, the maximum modulus and the growth order are defined as
\begin{equation}\label{eq:order-definition}
 M_f(r)=\max_{|z|=r}|f(z)|,\qquad \rho(f)=\limsup_{r\to\infty}\frac{\log\log\max\{e,M_f(r)\}}{\log r}.
\end{equation}
In particular, polynomials have order zero.

\begin{proposition}[Growth order]\label{prop:growth}
Under (E), $\rho(\KK)=\rho_\Phi/2$ and $\rho(f)\leq\rho_\Phi$ for every $f\in\HH$. If (B) holds, the bound is attained by a nonpolynomial element of $\HH$.
\end{proposition}
\begin{proof}
We first calculate the order of the normalization function. For a nonpolynomial entire function $h(t)=\sum a_nt^n$, the order can be expressed in terms of the expansion coefficients as
\begin{equation}\label{eq:coefficientorder}
\rho(h)=\limsup_{n\to\infty}\frac{n\log n}{\log(1/|a_n|)},
\end{equation}
where a vanishing coefficient contributes zero to the upper limit (Appendix~\ref{app:order}). In our case, the Taylor coefficient of the kernel is $\Phi_n^{-2}$. The corresponding denominator is therefore $2\log\Phi_n$, which gives $\rho(\KK)=\rho_\Phi/2$, including the case of infinite order.

To obtain the bound for an arbitrary state, we use Eq.~\eqref{eq:eval} to write
\begin{equation}\label{eq:maximum-growth}
 M_f(r)\le\norm f_\Phi\sqrt{\KK(r^2)}
           =\norm f_\Phi\sqrt{M_{\KK}(r^2)}.
\end{equation}
The equality follows from the positivity of the coefficients. For a kernel of finite order and any $s>\rho(\KK)$, we have $\log M_{\KK}(r^2)\le r^{2s}$ for sufficiently large radii. Taking logarithms gives $\rho(f)\le2s$. Letting $s$ approach $\rho(\KK)$ from above proves the desired bound. For a kernel of infinite order the upper bound holds automatically, and the zero function satisfies the bound as well.

To show that the upper bound is attainable, we choose the coefficients of the state to decay slowly enough that they do not affect the growth determined by $\Phi_n^{-1}$. In particular, consider the square-summable sequence $\psi_n=C/(n+1)$ with $C^{-2}=\sum_{n\ge0}(n+1)^{-2}$. We then have
\begin{equation}\label{eq:sharp-growth}
 \log(1/|c_n|)=\log\Phi_n+\log(n+1)-\log C\sim\log\Phi_n ,
\end{equation}
since (E) implies $\log\Phi_n/n\to\infty$. Equation~\eqref{eq:coefficientorder} then gives $\rho(F_\psi)=\rho_\Phi$. All the coefficients are nonzero, so the function is nonpolynomial.
\end{proof}

\section{Division and finite-zero factorization}\label{sec:factor}
For standard bosons, we can prepare a state of finite stellar rank by applying a finite number of operators of the form $b^\dagger-\zeta$ to a state of rank zero. In extending this construction to generalized bosons, an important issue is the normalizability of the intermediate states. More specifically, if $f(\beta)=0$, division by the corresponding linear factor gives an entire function, but we also need $f/(z-\beta)$ to represent a state in the same Hilbert space. We first show that, for a fixed zero, this division is bounded uniformly in $f$ when the transition amplitudes tend to infinity. We then characterize the state obtained after removing all the zeros.

\begin{theorem}[Divided differences]\label{thm:division}
Under (A), for each $\beta\in\CC$ the operator $(D_\beta f)(z)=(f(z)-f(\beta))/(z-\beta)$, with its removable value at $z=\beta$, is bounded on $\HH$. In particular, if $f(\beta)=0$ then $f/(z-\beta)\in\HH$.
\end{theorem}
\begin{proof}

We first consider division at the origin and define $Bf=(f-f(0))/z$. Subtracting the constant term makes the quotient entire. To study its norm, we use $Be_0=0$ and $Be_n=\lambda_n^{-1}e_{n-1}$ for $n\ge1$. By (A), the inverse transition amplitudes are bounded. Since the nonzero images of the basis functions after $k$ applications are still orthogonal, we obtain
\begin{equation}\label{eq:backward-powers}
 B^k e_{n+k}=\frac{\Phi_n}{\Phi_{n+k}}e_n,\qquad
 \norm{B^k}=\sup_{n\ge0}\prod_{j=n+1}^{n+k}\frac1{\lambda_j}.
\end{equation}
The supremum bounds the norm on any unit vector, while evaluating the operator on the individual basis vectors proves the reverse inequality.

To estimate the above product, for any $\varepsilon>0$ we choose $N$ such that $\lambda_j^{-1}\le\varepsilon$ for $j>N$. Factoring out $\varepsilon$ from each term, we see that only indices less than or equal to $N$ can give a factor larger than one in the remaining product. Since each of these indices occurs at most once, we have
\begin{equation}\label{eq:spectral-bound}
 \norm{B^k}\le C_\varepsilon\varepsilon^k,\qquad
 C_\varepsilon=\prod_{j=1}^N\max\{1,(\varepsilon\lambda_j)^{-1}\}.
\end{equation}
It follows that the spectral radius of $B$ is zero. For any fixed $\beta$, we can choose $\varepsilon$ such that $|\beta|\varepsilon<1$. The above geometric bound then implies convergence in the operator norm of the series
\begin{equation}\label{eq:divided-resolvent}
 T_\beta=\sum_{k\ge0}\beta^k B^{k+1}=(I-\beta B)^{-1}B .
\end{equation}

We now consider division at an arbitrary point $\beta$.
For $g=T_\beta f$, multiplying the relation $g-\beta Bg=Bf$ by $z$ as an identity of entire functions gives
\begin{equation}\label{eq:divided-identity}
 (z-\beta)g(z)=f(z)-f(0)-\beta g(0).
\end{equation}
Evaluating at $z=\beta$ gives $f(0)+\beta g(0)=f(\beta)$. Substituting this equality back into the expression for the quotient gives $g=D_\beta f$ away from $\beta$, and the equality extends to the entire plane by continuity. When $f(\beta)=0$, $zg=f+\beta g\in\HH$. Hence $g$ belongs to the domain of multiplication by $z$.
\end{proof}
Our proof uses the explicit form of the weighted shift in the number basis. For a more general treatment of division-invariant Fock-type spaces, see Ref.~\cite{aleman2022backward}.
\begin{remark}[A weaker division hypothesis]\label{rem:weakdivision}
The proof also allows us to relax the assumption on the individual transition amplitudes. In fact, it suffices to assume (E) and
\begin{equation}\label{eq:weak-division}
 \sup_{n\ge1}\lambda_n^{-1}<\infty,\qquad
 \lim_{k\to\infty}\left(\sup_{n\ge0}\frac{\Phi_n}{\Phi_{n+k}}\right)^{1/k}=0.
\end{equation}
The first condition guarantees the boundedness of $B$. By the root test, the second condition ensures that the above operator series converges for any $\beta$. The remaining steps of the proof are identical. In Example~\ref{ex:paired}, we give a ladder satisfying both conditions for which infinitely many transition amplitudes are equal to one.
\end{remark}

Applying the division theorem successively to a finite-rank state, we obtain a normalizable state whose stellar function has no zeros. We now use the finite growth order assumption (B) to show that this function is the exponential of a polynomial up to a constant factor.

\begin{theorem}[Finite-zero factorization]\label{thm:factor}
Assume (A) and (B). A nonzero $f\in\HH$ with exactly $m<\infty$ zeros has the representation
\begin{equation}\label{eq:factor}
f(z)=C P(z)e^{Q(z)},\qquad
P(z)=\prod_{j=1}^{m}(z-\zeta_j),\quad Q(0)=0,\quad
\deg Q\leq\lfloor\rho_\Phi\rfloor,
\end{equation}
where $P=1$ for $m=0$, $C\neq0$, and we allow $Q=0$. The triple $(C,P,Q)$ is unique, and $E=f/P=Ce^Q$ belongs to $\HH$. Conversely, a function of the form \eqref{eq:factor} has stellar rank $m$ provided that it belongs to $\HH$. The degree bound alone does not guarantee normalizability.
\end{theorem}
\begin{proof}
We first apply Theorem~\ref{thm:division} to each zero according to its multiplicity. After $m$ divisions, the zero-free quotient $E=f/P$ belongs to $\HH$. If $m=0$, we take $E=f$. Proposition~\ref{prop:growth} implies $\rho(E)\le\rho_\Phi$. Alternatively, we can derive this bound directly by considering circles with radii larger than twice the modulus of every zero. On these circles, $|P(z)|\ge(r/2)^m$ and hence $M_E(r)\le(2/r)^mM_f(r)$.

Since $E'/E$ is entire and the complex plane is simply connected, the logarithmic derivative has a primitive. We choose
\begin{equation}\label{eq:entire-logarithm}
 h(z)=h(0)+\int_0^z\frac{E'(\xi)}{E(\xi)}\,d\xi,\qquad e^{h(0)}=E(0).
\end{equation}
The function $Ee^{-h}$ has zero derivative and takes the value one at the origin. Therefore, $E=e^h$.

To show that the logarithm is a polynomial, we first use the growth bound on $\Re h=\log|E|$ and then estimate the modulus of the logarithm in order to apply Cauchy's estimate. For any $\varepsilon>0$, the definition of the order implies
$\max_{|z|\le2R}\Re h\le A_\varepsilon(1+R^{\rho_\Phi+\varepsilon})$.
The Borel--Carath\'eodory inequality on two concentric disks gives
\begin{equation}\label{eq:borel-carath}
 \max_{|z|\le R}|h(z)-h(0)|
 \le2\left(\max_{|z|\le2R}\Re h(z)-\Re h(0)\right).
\end{equation}
Cauchy's estimate applied to $h-h(0)$ now yields
\begin{equation}\label{eq:cauchy-logarithm}
\frac{|h^{(k)}(0)|}{k!}\leq\frac{2A_\varepsilon(1+R^{\rho_\Phi+\varepsilon})+2|\Re h(0)|}{R^k}\qquad(k\geq1).
\end{equation}
For any integer $k>\rho_\Phi$, choose $0<\varepsilon<k-\rho_\Phi$. As $R\to\infty$, the right-hand side vanishes. Thus all the derivatives of these orders vanish at the origin, and $Q=h-h(0)$ is a polynomial of degree at most $\lfloor\rho_\Phi\rfloor$ with the overall constant given by $C=E(0)$. This part of the proof is the finite-zero case of the classical factorization theorem~\cite{stein2003complex}. The successive divisions at the beginning of the proof ensure that the zero-free factor belongs to the original Hilbert space.

Finally, the zeros uniquely determine the monic polynomial $P$. Division then determines $E$ and its value $C$ at the origin. Any two choices of the exponent differ by a continuous function taking values in $2\pi i\mathbb Z$. Their difference is therefore constant and vanishes at the origin. Conversely, for a normalizable product the exponential is zero-free, so all $m$ zeros are precisely the zeros of $P$.
\end{proof}

In the Fock representation, multiplication by the complex variable corresponds to the creation operator, leading to the following decomposition.

\begin{corollary}[Creation-polynomial decomposition]\label{cor:creation}
Assume (A), or the division hypotheses of Remark~\ref{rem:weakdivision}. Let $\psi$ be normalized with finite rank $m$. List its stellar zeros $\zeta_1,\ldots,\zeta_m$ with multiplicities and put $P(z)=\prod_{j=1}^m(z-\zeta_j)$. Successive division gives $E=F_\psi/P\in\HH$. Set $\ket G=U^{-1}(E/\norm E_\Phi)$. Then
\begin{equation}\label{eq:creation}
\ket\psi=\norm E_\Phi\prod_{j=1}^{m}(b^\dagger-\zeta_j)\ket G,
\end{equation}
where each factor acts on a vector in its domain for any ordering of the zeros. The state $G$ has stellar rank zero. Identifying it as a Gaussian state would require a separate physical definition of Gaussianity for the generalized boson.
\end{corollary}
\begin{proof}
For any ordering of the zeros, we define $h_0=E$ and $h_k=(z-\zeta_k)h_{k-1}$. Equivalently, we can obtain each intermediate function by dividing $F_\psi$ by the remaining $m-k$ factors. This implies $h_k\in\HH$ even when multiplication by $z$ is unbounded. In particular,
\begin{equation}\label{eq:creation-domain}
 zh_{k-1}=h_k+\zeta_k h_{k-1}\in\HH .
\end{equation}
Thus the domain condition is satisfied at each step. Applying $U^{-1}$ to the recursion, we start with $U^{-1}h_0=\norm E_\Phi\ket G$ and recover $U^{-1}h_m=\ket\psi$ after the last multiplication.
\end{proof}

To illustrate the role of the division hypothesis, we give an example for which (E) and (B) hold but division by a zero takes the state outside the Hilbert space. For $j\ge0$, let $w_{2j}=(j!)^2$ and $w_{2j+1}=(j!)^2/(j+1)^2$, with $\varphi(n)=w_n/w_{n-1}$ for $n\ge1$. Stirling's formula implies (E) and $\rho_\Phi=2$, whereas $\lambda_{2j+1}=1/(j+1)$. Consider the function $f(z)=ze^{z^2}$, which has a simple zero at the origin and squared norm $\sum_{j\ge0}(j+1)^{-2}<\infty$. After division, we obtain $f(z)/z=e^{z^2}$ with squared norm $\sum_{j\ge0}1=\infty$. The same obstruction persists after normalizing $f$.

\section{Closure of the stellar rank strata}\label{sec:topology}
In an experimental realization, a prepared state generally differs from the desired state. It is therefore useful to determine how closely a state of a given stellar rank can be approximated by states of lower rank. Let $\mathcal R_m$ denote the set of normalized pure-state rays of rank $m$ and let $\mathcal R_{\leq m}=\bigcup_{k\leq m}\mathcal R_k$. For two normalized representatives, the trace distance is given by
\begin{equation}\label{eq:trace}
D(\psi,\chi)=\tfrac12\norm{\ket\psi\bra\psi-\ket\chi\bra\chi}_1=\sqrt{1-|\langle\psi,\chi\rangle|^2}.
\end{equation}
By choosing the phase of $\chi$ such that the overlap is real and nonnegative, we obtain
\begin{equation}\label{eq:deltatrace}
\delta^2:=\norm{\psi-\chi}^2=2-2|\langle\psi,\chi\rangle|,
\qquad D=\delta\sqrt{1-\delta^2/4},\quad0\leq\delta\leq\sqrt2,
\end{equation}
which shows that norm convergence of the unit representatives after a suitable phase choice is equivalent to trace-distance convergence of the rays. By Proposition~\ref{prop:kernel}, the stellar functions then converge uniformly on each circle, allowing us to compare the numbers of zeros inside the circle by Rouch\'e's theorem.

\begin{theorem}[Closedness and density]\label{thm:closed}
Under (E), $\mathcal R_{\leq m}$ is closed for every finite $m$, and $\bigcup_m\mathcal R_m$ is dense in the pure-state space.
\end{theorem}
\begin{proof}
By Eq.~\eqref{eq:deltatrace} we can choose phases such that the normalized representatives $f_j$ converge in norm to a normalized function $f$. Suppose that each $f_j$ has at most $m$ zeros. If $f$ had more zeros, we could enclose at least $m+1$ of them, counted with multiplicity, in a disk $|z|<R$. Since the zeros of $f$ are isolated, we can choose $R$ such that $\mu=\min_{|z|=R}|f(z)|>0$.

The evaluation bound in Proposition~\ref{prop:kernel} implies
\begin{equation}\label{eq:rouche-limit}
 \max_{|z|=R}|f_j(z)-f(z)|
 \le \sqrt{\KK(R^2)}\,\norm{f_j-f}_\Phi<\mu
\end{equation}
for sufficiently large $j$. By Rouch\'e's theorem, $f_j$ and $f$ have the same number of zeros in the disk, which gives a contradiction.

To prove density, we project $\psi$ onto the first $L+1$ number states. For sufficiently large $L$, the projection is nonzero, and the stellar function of the normalized projection is a polynomial. The overlap of the normalized projection with $\psi$ is the norm of the projection. Thus the squared trace distance is $1-\sum_{n=0}^L|\psi_n|^2$, which approaches zero.
\end{proof}

We next consider the converse approximation problem. Given a state of rank $k<m$, we would like to approximate it by a sequence of states of rank exactly $m$. In the stellar representation, this amounts to adding zeros while introducing an arbitrarily small perturbation in the norm. We proceed in three steps.
(i) We first consider the dilation $f_r(z)=f(rz)$ with $0<r<1$, which improves the decay of the expansion coefficients and preserves the multiplicities of the zeros, with their locations scaled by $1/r$.
(ii) We then multiply the dilated function by $(1+\varepsilon z)^{\Delta}$ to introduce $\Delta=m-k$ additional zeros at $-1/\varepsilon$.
(iii) By taking $\varepsilon\to0$, we move the additional zeros to infinity and make the perturbation arbitrarily small for a fixed dilation.
To justify the last step, we need a bound on the norm of the dilated function after multiplication by each fixed power $z^\ell$. This is where we use condition (C).

\begin{theorem}[Closure of an exact stratum]\label{thm:stratum}
Assume (E) and (C). Then $\overline{\mathcal R_m}=\mathcal R_{\leq m}$ for every $m\in\NN$, in trace distance.
\end{theorem}
\begin{proof}
One inclusion follows from Theorem~\ref{thm:closed}. To prove the converse, consider a normalized function $f(z)=\sum c_nz^n$ of rank $k\le m$. The result is immediate when $k=m$. Otherwise, we need to introduce $\Delta=m-k$ additional zeros. Although we can do this by multiplying the stellar function by a polynomial, the multiplication operator associated with $z$ need not be defined on the entire space $\HH$.

We therefore introduce $f_r(z)=f(rz)$ for $0<r<1$. Each zero $\zeta$ is mapped to $\zeta/r$ with the same multiplicity. Furthermore,
\begin{equation}\label{eq:dilation-convergence}
 \norm{f_r-f}_\Phi^2=\sum_{n\ge0}|c_n|^2w_n(1-r^n)^2\longrightarrow0
 \qquad(r\uparrow1)
\end{equation}
by the dominated convergence theorem, since the dominating sequence $|c_n|^2w_n$ is summable. For a fixed $r$ and $1\le\ell\le\Delta$,
\begin{equation}\label{eq:shifted-dilation}
 \norm{z^\ell f_r}_\Phi^2
 =\sum_{n\ge0}|c_n|^2 w_n
     B_n,\qquad B_n=r^{2n}\frac{w_{n+\ell}}{w_n}.
\end{equation}
By condition (C), $\log B_n=2n\log r+\sum_{h=1}^{\ell}\log\varphi(n+h)
=2n\log r+o(n)$. Since $\log r<0$, the sequence $B_n$ converges to zero and is therefore bounded. Consequently, all the required powers of $z$ can be applied to $f_r$.

For $\varepsilon\ne0$, we now define $g_{r,\varepsilon}(z)=f_r(z)\,(1+\varepsilon z)^\Delta$. All the additional zeros occur at $-1/\varepsilon$. Even if this point is already a zero, the multiplicities add, and the resulting rank is exactly $m$. For a fixed $r$, the binomial expansion gives
\begin{equation}\label{eq:added-zeros}
 \norm{g_{r,\varepsilon}-f_r}_\Phi
 \le \sum_{\ell=1}^{\Delta}\binom{\Delta}{\ell}
 |\varepsilon|^\ell\norm{z^\ell f_r}_\Phi\longrightarrow0 .
\end{equation}

Finally, we choose $r_j\uparrow1$ such that $\norm{f_{r_j}-f}_\Phi<1/j$. For each $r_j$, we choose $0<|\varepsilon_j|<1/j$ such that the preceding bound is less than $1/j$. In this way we avoid assuming a uniform estimate as $r\uparrow1$. The distance between $g_j=g_{r_j,\varepsilon_j}$ and the dilated function is less than $1/j$, so the distance to the original function is less than $2/j$. Since $f$ is normalized, $\norm{g_j}_\Phi\to1$. Normalization preserves the zeros, and the convergence of the rays follows from Eq.~\eqref{eq:deltatrace}.
\end{proof}

The proof of Theorem~\ref{thm:closed} also provides a quantitative witness for stellar rank. By choosing a circle in a zero-free annulus enclosing at least $m+1$ zeros, we can bound the trace distance to any state of rank at most $m$ from below.

\begin{proposition}[Pure-state rank witness]\label{prop:witness}
Under (E), let $f$ be normalized and let $|z|=R$ enclose at least $m+1$ zeros of $f$ with none on the circle. Put $\mu_R=\min_{|z|=R}|f|$ and $\eta_R=\mu_R/\sqrt{\KK(R^2)}\leq1$. Then every normalized $g$ of rank at most $m$ satisfies $D(f,g)\geq\eta_R\sqrt{1-\eta_R^2/4}$.
\end{proposition}
\begin{proof}
We choose the phase of $g$ to minimize $\delta=\norm{f-g}_\Phi$. Suppose that $\delta<\eta_R$. Then on $|z|=R$, we have
\begin{equation}\label{eq:witness-circle}
 |f(z)-g(z)|\le\sqrt{\KK(R^2)}\,\delta<\mu_R\le|f(z)|.
\end{equation}
By Rouch\'e's theorem, $g$ would have at least $m+1$ zeros, which contradicts the rank assumption. Therefore, $\delta\ge\eta_R$. To express this bound in terms of the trace distance, we use the identity $D^2=\delta^2-\delta^4/4$ from Eq.~\eqref{eq:deltatrace}. The derivative with respect to $\delta$ is $\delta(2-\delta^2)\ge0$ on the allowed interval.
\end{proof}
Here the comparison is with pure states. We extend the witness to ensembles of pure states in Section~\ref{sec:ops}. As an example, consider $\varphi(n)=n$ and $f=z^k/\sqrt{k!}$ with $k>m$. In this case, $\eta_R^2=e^{-R^2}R^{2k}/k!$. Its logarithmic derivative $2k/R-2R$ changes sign at $R=\sqrt{k}$, giving the optimal radius for this bound.

\section{Finite Fock support for growth order below one}\label{sec:collapse}
For standard bosons, a coherent state with a nonzero amplitude has infinite Fock support and zero stellar rank. For generalized bosons with $\rho_\Phi<1$, the degree bound in Theorem~\ref{thm:factor} forces the exponential factor to be constant. As a result, we can determine the stellar rank directly from the occupied Fock levels.

\begin{theorem}[Finite rank equals finite support]\label{thm:collapse}
Under (A) and (B) with $\rho_\Phi<1$, every nonzero finite-rank function in $\HH$ is a polynomial. A pure state has finite rank if and only if its Fock support is finite, in which case $\rank(\psi)=\max\{n:\psi_n\neq0\}$. In particular, the vacuum is the only ray of rank zero.
\end{theorem}
\begin{proof}
By Theorem~\ref{thm:factor}, the degree of the exponent is bounded by $\rho_\Phi<1$. The exponent is therefore constant, and the normalization $Q(0)=0$ implies that it vanishes. Thus the stellar function is a polynomial. Conversely, if the highest occupied level is $N$, the leading coefficient of $F_\psi$ is $\psi_N/\Phi_N\ne0$. The degree of the polynomial and hence the number of zeros counted with multiplicity are equal to $N$. For $N=0$, the only such ray is the vacuum.
\end{proof}

\begin{corollary}[Rank-preserving unitaries]\label{cor:unitaries}
In this regime a unitary $V$ preserves the stellar rank of all pure states if and only if $V\ket n=e^{i\theta_n}\ket n$ for real phases $\theta_n$.
\end{corollary}
\begin{proof}
By Theorem~\ref{thm:collapse}, the subspace $E_m=\Span\{\ket0,\dots,\ket m\}$ consists of the zero vector and all vectors of rank at most $m$. A rank-preserving unitary therefore satisfies $VE_m\subseteq E_m$. Equality follows from the injectivity of $V$ and the finite dimension of $E_m$. Setting $E_{-1}=\{0\}$, unitarity gives
\begin{equation}\label{eq:invariant-lines}
 V(\CC\ket m)=V(E_m\cap E_{m-1}^\perp)
 =E_m\cap E_{m-1}^\perp=\CC\ket m .
\end{equation}
The action on each of these one-dimensional subspaces is multiplication by a phase. Conversely, arbitrary number-dependent phases preserve the support of every state, including states of infinite support, and hence preserve the rank.
\end{proof}

\begin{corollary}[Optimal bounded-rank approximation]\label{cor:optimal}
Under the hypotheses of Theorem~\ref{thm:collapse}, the optimal error for a normalized state $\psi$ is
\begin{equation}\label{eq:optimal-distance}
 \inf_{\chi\in\mathcal R_{\leq m}}D(\psi,\chi)=\Big(\sum_{n>m}|\psi_n|^2\Big)^{1/2}.
\end{equation}
The normalized projection onto $E_m$ attains this bound whenever the projection is nonzero.
\end{corollary}
\begin{proof}
By Eq.~\eqref{eq:trace}, minimizing the trace distance is equivalent to maximizing the absolute value of the overlap. For any normalized $\chi\in E_m$, the component of the original state orthogonal to $E_m$ gives no contribution to the overlap. Thus
\begin{equation}\label{eq:projection-bound}
 |\langle\chi,\psi\rangle|=|\langle\chi,P_m\psi\rangle|
 \le\norm{P_m\psi}.
\end{equation}
For $P_m\psi\ne0$, equality is achieved by choosing $\chi=P_m\psi/\norm{P_m\psi}$. If the projection vanishes, the trace distance is one for all candidate states. In either case, the minimum squared distance is $1-\norm{P_m\psi}^2=\sum_{n>m}|\psi_n|^2$.
\end{proof}
In this regime we also recover Theorem~\ref{thm:stratum} without assuming (C). The rank-preserving unitaries act by arbitrary number-dependent phases. This characterization uses only the Fock support of the state and makes no assumption of Gaussianity.

\begin{example}[An exact approximation error]
For $\varphi(n)=n^3$, consider the state with expansion coefficients $\psi_n=\sqrt{1-t^2}\,t^n$, where $0<t<1$. The infinite Fock support implies that the stellar rank is infinite. The optimal approximation of rank at most $m$ has coefficients proportional to $1,t,\ldots,t^m$ on the first $m+1$ levels. From Corollary~\ref{cor:optimal}, the trace distance is exactly $t^{m+1}$. For instance, at $t=1/2$, truncation at levels three and six gives errors $1/16$ and $1/128$, respectively. Here we have chosen a geometric sequence of Fock amplitudes. The resulting state is not an eigenstate of $b$.
\end{example}

\section{Inverse classification and rigidity of coherent states}\label{sec:coherent}
We now present our main results on the stellar rank of coherent states of generalized bosons. As shown in Section~\ref{sec:kernelstates}, solving the eigenvalue equation for the annihilation operator gives a stellar function proportional to $\KK(\alpha z)$. For $\alpha\ne0$, the stellar rank is therefore equal to the number of zeros of $\KK$. We use this relation to characterize the family of ladders with a prescribed finite coherent rank. The rank alone does not determine the ladder. For example, every $\varphi(n)=\kappa n$ with $\kappa>0$ gives rank zero. Under the finite-order assumption (B), we show that the kernel of a ladder with finite coherent rank has the form $\KK=Pe^Q$, where $P,Q$ are polynomials. We then derive a recurrence relation to determine which pairs of polynomials give rise to positive ladder weights and to reconstruct these weights. Finally, we study the effect of modifying a finite number of transition amplitudes and prove a rigidity result under (E) alone.

Throughout this section we assume (E), so that $\KK$ is entire. We state any further hypotheses explicitly. The Taylor expansion and the relation between successive coefficients are given by
\begin{equation}\label{eq:kernel-weights}
\KK(t)=\sum_{n\geq0}c_nt^n,\qquad c_n=\frac1{w_n}>0,\qquad c_0=1,\qquad
\varphi(n)=\frac{c_{n-1}}{c_n}\quad(n\geq1).
\end{equation}
In particular, the last relation allows us to recover all the transition amplitudes from the coefficients of $\KK$. We denote by $Z(\KK)\in\NN\cup\{\infty\}$ the number of zeros of $\KK$ counted with multiplicity.

\begin{example}[A zero-free kernel of infinite order]
Consider $\KK(t)=\exp(e^t-1)$. By expanding the outer exponential in powers of $e^t-1$, we see that the constant term is one and all the Taylor coefficients are strictly positive. Thus the ratios of consecutive coefficients define a positive ladder. Since $\KK$ is entire, $c_n^{1/n}\to0$ and hence $\Phi_n^{1/n}=c_n^{-1/(2n)}\to\infty$. On the other hand, $\log\log\KK(r)\sim r$, implying that the growth order is infinite. This example shows that under (E) alone, even a kernel with no zeros need not be the exponential of a polynomial.
\end{example}

\begin{lemma}[Coherent rank and zeros of the normalization function]\label{lem:coherentrank}
The vacuum $\ket0_\Phi=\ket0$ has rank zero. For every $\alpha\neq0$,
$\rank(\ket\alpha_\Phi)=Z(\KK)$. In particular, the coherent rank is independent of the choice of $\alpha\neq0$.
\end{lemma}
\begin{proof}
From Eq.~\eqref{eq:coherentstellar}, $F_{\ket\alpha_\Phi}$ is proportional to $z\mapsto\KK(\alpha z)$ with a nonzero proportionality constant. For $\alpha\neq0$, the transformation $z\mapsto\alpha z$ is a biholomorphism of $\CC$ and preserves the multiplicity of each zero. Thus the zeros of $\KK(\alpha z)$ are given by $\{\tau/\alpha\}$, where $\tau$ runs over the zeros of $\KK$. For $\alpha=0$, the stellar function reduces to the constant $1$.
\end{proof}

\begin{lemma}[Reality and leading-coefficient positivity]\label{lem:leading}
Suppose $Z(\KK)=m<\infty$ and $\rho(\KK)<\infty$. Then
\begin{equation}\label{eq:KPQ}
\KK(t)=P(t)e^{Q(t)},\qquad P(0)=1,\quad \deg P=m,\quad Q(0)=0,
\end{equation}
where $P$ and $Q$ are uniquely determined polynomials with real coefficients, $P$ has no zero in $[0,\infty)$, $d:=\deg Q\geq1$, and the leading coefficient $q_d$ of $Q$ is strictly positive. Moreover $\rho(\KK)=d$.
\end{lemma}

For an entire function of finite order with finitely many zeros, the classical factorization theorem gives $\KK=Pe^{Q}$. The additional restriction in our problem comes from the positivity of the Taylor coefficients of $\KK$, which constrains both $P$ and $Q$. First, since the coefficients are real, the zeros occur in complex conjugate pairs whenever they are nonreal. This determines the reality of the normalized polynomials $P$ and $Q$. Second, the maximum modulus on a circle is attained on the positive real axis, i.e., $|\KK(z)|\leq\KK(|z|)$. For large $|z|=r$, the leading contribution to $\log|\KK(z)|$ is $\Re(q_dz^d)$, with corrections of order $O(r^{d-1})$ from the lower powers of $Q$ and $O(\log r)$ from $P$. Along the positive real axis this leading term is $(\Re q_d)\,r^d$, whereas in a direction satisfying $q_dz^d>0$ it is $|q_d|\,r^d$. Comparing the two expressions gives $|q_d|\leq\Re q_d$ and hence $q_d>0$. We derive the corresponding estimate in Eq.~\eqref{eq:maxmodulus} below.

\begin{proof}
Since $\KK(0)=1$, the kernel has no zero at the origin. The finite-zero case of the factorization theorem~\cite{stein2003complex} applied to $\KK$ gives $\KK=CP_1e^{Q}$, where $P_1$ is monic, $Q(0)=0$ and $\deg Q\leq\lfloor\rho(\KK)\rfloor$. Here we do not need to divide by a zero in the weighted Hilbert space. We normalize the polynomial by setting $P=P_1/P_1(0)$. The condition $\KK(0)=1$ then implies $\KK=Pe^Q$ with $P(0)=1$.

Since all $c_n$ are real, $\KK(\overline t)=\overline{\KK(t)}$. Thus the zeros, including their multiplicities, are invariant under complex conjugation, and $P(t)=\prod_j(1-t/\tau_j)$ has real coefficients. For real $t$ near $0$, $P(t)\neq0$ and $e^{Q(t)}=\KK(t)/P(t)$ is real and positive. Consequently, $\Im Q(t)\in2\pi\mathbb Z$. By continuity and the normalization at $t=0$, we find that $\Im Q$ vanishes on a real interval. This implies that $Q$ has real coefficients. Furthermore, since $\KK(t)\geq1$ for $t\geq0$, the polynomial $P$ has no zeros on $[0,\infty)$.

The zeros with their multiplicities and $P(0)=1$ determine $P$ uniquely. Any two admissible exponents differ by a continuous function taking values in $2\pi i\mathbb Z$. This difference is constant and vanishes at the origin. If $Q$ were constant, the kernel $\KK=P$ would be a polynomial, contradicting the fact that $c_n>0$ for every $n$.

To determine the sign of the leading coefficient, we write $Q(z)=q_dz^d+Q_1(z)$, where $|Q_1(z)|\leq Sr^{d-1}$ for $|z|=r\geq1$ and $S=\sum_{j<d}|q_j|$. Let $R_0=\max_j|\tau_j|$ and $P=\gamma\prod_j(t-\tau_j)$ with $\gamma\neq0$. For $m=0$, we use $P=1$, $\gamma=1$ and $R_0=0$. For $r\geq2R_0+2$ and $|z|=r$, we have
\begin{equation}\label{eq:polynomial-bounds}
|\gamma|(r/2)^m\leq|P(z)|\leq|\gamma|(2r)^m .
\end{equation}
Positivity of the coefficients of $\KK$ implies $|\KK(z)|\leq\KK(|z|)$. Along the positive real axis this gives the upper bound
\begin{equation}\label{eq:positive-ray}
\log\KK(r)\leq\log|\gamma|+m\log(2r)+\Re(q_d)\,r^d+Sr^{d-1}.
\end{equation}
Choosing $\theta_0$ such that $q_de^{id\theta_0}=|q_d|$ gives a lower bound along the corresponding ray,
\begin{equation}\label{eq:maximal-ray}
\log|\KK(re^{i\theta_0})|\geq\log|\gamma|+m\log(r/2)+|q_d|\,r^d-Sr^{d-1}.
\end{equation}
Combining these estimates with $|\KK(re^{i\theta_0})|\leq\KK(r)$ yields
\begin{equation}\label{eq:maxmodulus}
\bigl(|q_d|-\Re q_d\bigr)r^d\leq2Sr^{d-1}+m\log4 ,
\end{equation}
and the limit $r^d\to\infty$, after division by the leading power, gives $|q_d|\leq\Re q_d$. Since $q_d$ is real and nonzero, $q_d>0$. The same upper and lower bounds imply $\log M_{\KK}(r)=q_dr^d+O(r^{d-1}+\log r)$ and hence $\rho(\KK)=d$.
\end{proof}

\begin{remark}\label{rem:remainder}
The comparison leading to Eq.~\eqref{eq:maxmodulus} determines the sign of $q_d$. A similar argument gives a constraint on the next coefficient. For $d\ge2$, we choose $\omega=e^{2\pi i/d}$. Using $|\KK(r\omega)|\le\KK(r)$ and $\log|P(r\omega)|-\log|P(r)|=O(1/r)$ as $r\to\infty$, we find that the terms of degree $d$ cancel, giving
\begin{equation}\label{eq:next-coefficient}
 0\ge\lim_{r\to\infty}\frac{\log|\KK(r\omega)|-\log\KK(r)}{r^{d-1}}
 =q_{d-1}\bigl(\cos(2\pi/d)-1\bigr).
\end{equation}
In particular, $q_{d-1}\ge0$. For any degree, the linear coefficient satisfies $P'(0)+q_1=c_1>0$. These are necessary conditions. Theorem~\ref{thm:recurrence} tests positivity coefficient by coefficient.
\end{remark}

Combining the above two lemmas with the relation $\rho(\KK)=\rho_\Phi/2$, we obtain the following characterization of finite coherent rank.

\begin{theorem}[Structure of finite coherent rank]\label{thm:coherentstructure}
Under (E) and (B), the following conditions are equivalent for $m\in\NN$.
\begin{enumerate}[label=(\alph*)]
\item For some (equivalently, every) $\alpha\neq0$, $\rank(\ket\alpha_\Phi)=m$.
\item $\KK=Pe^Q$ for polynomials $P,Q$ with real coefficients, $P(0)=1$, $Q(0)=0$ and $\deg P=m$.
\end{enumerate}
In that case $\rho_\Phi=2d$ with $d=\deg Q\geq1$, $q_d>0$, $P$ and $Q$ are real, and $P$ has no zero on $[0,\infty)$.
\end{theorem}
\begin{proof}
For any nonzero amplitude $\alpha$, the mapping $z\mapsto\alpha z$ is bijective and the normalization factor is nonzero. By Lemma~\ref{lem:coherentrank}, condition (a) is equivalent to $Z(\KK)=m$. We exclude the vacuum since for $\alpha=0$ the same mapping sends every point of the complex plane to the origin.

Suppose that (a) holds. By Proposition~\ref{prop:growth}, $\rho(\KK)=\rho_\Phi/2<\infty$. Applying Lemma~\ref{lem:leading}, we incorporate the $m$ zeros into the polynomial $P$ and obtain the exponential factor in (b). Conversely, the exponential factor in (b) is zero-free, implying that $\KK$ has exactly $\deg P=m$ zeros. This proves (a). Finally, the same lemma gives $\rho(\KK)=\deg Q$ and thus $\rho_\Phi=2\deg Q$.
\end{proof}

In particular, the relation $\rho_\Phi=2d$ restricts the possible growth orders of ladders with finite coherent rank.

\begin{corollary}[Orders that force infinite coherent rank]\label{cor:nonintegerorder}
Assume (E) and (B). If $\rho_\Phi\notin\{2,4,6,\dots\}$, then every nonvacuum coherent vector has infinite stellar rank. In particular, this includes zero growth order.
\end{corollary}
\begin{proof}
A finite coherent rank forces $\rho_\Phi=2d$ with an integer $d\geq1$ by Theorem~\ref{thm:coherentstructure}.
\end{proof}

\subsection*{Reconstruction of the ladder from $(P,Q)$}

Theorem~\ref{thm:coherentstructure} characterizes the normalization functions of generalized bosons with finite coherent rank. We now consider the converse problem of constructing a generalized boson starting from a pair of real polynomials $(P,Q)$. The Taylor expansion of $Pe^Q$ has coefficients $c_n$ which must coincide with the inverse weights $1/w_n$. Thus we can reconstruct a positive ladder if and only if \emph{every} coefficient is strictly positive, in which case $\varphi(n)=c_{n-1}/c_n$. In particular, we need to consider the coefficients of the product. For growth order two, their signs can be determined by evaluating a polynomial at the nonnegative integers. Imposing positivity between consecutive integers would exclude some admissible models, as illustrated by Examples~\ref{ex:rankone} and \ref{ex:ranktwo}. In the following theorem, we derive a finite-order recurrence relation which allows us to calculate these coefficients successively.

\begin{theorem}[Recurrence and realization]\label{thm:recurrence}
Let $P(t)=\sum_{i=0}^mp_it^i$ and $Q(t)=\sum_{j=1}^dq_jt^j$ be real polynomials with $p_0=1$, $p_m\neq0$, $d\geq1$, $q_d\neq0$, and let $R=P'+PQ'=\sum_{l=0}^{m+d-1}r_lt^l$, i.e.
\begin{equation}\label{eq:recurrence-auxiliary}
r_l=(l+1)p_{l+1}+\sum_{\substack{i+j=l+1\\ j\geq1}}j\,q_j\,p_i ,
\end{equation}
where $p_i=0$ for $i\notin\{0,\dots,m\}$ and $q_j=0$ for $j\notin\{1,\dots,d\}$. In the case $m=0$, we have $R=Q'$ and $r_l=(l+1)q_{l+1}$.
Define $c_0=1$, $c_k=0$ for $k<0$, and for $n\geq0$
\begin{equation}\label{eq:recurrence}
c_{n+1}=\frac1{n+1}\Bigl[\sum_{l=0}^{m+d-1}r_l\,c_{n-l}-\sum_{i=1}^{m}p_i\,(n+1-i)\,c_{n+1-i}\Bigr].
\end{equation}
The following statements hold.
\begin{enumerate}[label=(\roman*)]
\item Equation~\eqref{eq:recurrence} is a linear recurrence relation of order $m+d$. After multiplying both sides by $n+1$ as in Eq.~\eqref{eq:recurrencepoly}, the coefficients are polynomials of degree at most one in $n$. With the given initial conditions, the unique solution is the sequence of Taylor coefficients of $Pe^Q$.
\item There exist positive weights $\varphi$ satisfying $\KK=Pe^Q$ if and only if $c_n>0$ for \emph{every} $n\in\NN$. In this case, the weights are uniquely determined by $\varphi(n)=c_{n-1}/c_n$, condition (E) holds, $\rho_\Phi=2d$, and every nonvacuum coherent state has stellar rank $m$.
\item Necessary conditions for the positivity of all the coefficients are $q_d>0$, $c_1=p_1+q_1>0$ and the absence of zeros of $P$ on $[0,\infty)$. A sufficient condition is that $p_i\geq0$ for all $i$, $q_j\geq0$ for all $j$, and $q_1>0$.
\end{enumerate}
\end{theorem}
\begin{proof}
(i) Differentiating $y=Pe^Q$ and multiplying by $P$ to avoid division at the zeros gives $Py'=Ry$, where $R=P'+PQ'$ and $y(0)=1$. Since the coefficient of $t^{n-i}$ in $y'$ is $(n+1-i)c_{n+1-i}$, comparing coefficients after multiplication by $P$ gives
\begin{equation}\label{eq:recurrencepoly}
\sum_{i=0}^mp_i(n+1-i)c_{n+1-i}=\sum_{l=0}^{m+d-1}r_lc_{n-l},
\end{equation}
where only the term with $i=0$ on the left-hand side contains $c_{n+1}$. Its coefficient is $n+1$ since $p_0=1$. Isolating this term and dividing by its coefficient gives Eq.~\eqref{eq:recurrence}. The coefficient of $c_{n+1-m-d}$ on the right is $r_{m+d-1}=d q_d p_m\ne0$. The smallest index on the left is $n+1-m$, so this term cannot cancel. Thus the displayed recurrence has order $m+d$. The coefficients in Eq.~\eqref{eq:recurrencepoly} are at most linear in $n$ and become rational functions after division. Starting with $c_0=1$, the recurrence uniquely determines the sequence, which must therefore coincide with the Taylor coefficients of $Pe^Q$.

(ii) For a positive ladder, we necessarily have $c_n=1/w_n>0$. Conversely, if all the coefficients are strictly positive, the ratios $\varphi(n)=c_{n-1}/c_n$ are well defined and positive. Their product telescopes,
\begin{equation}\label{eq:telescoping-weights}
 w_n=\prod_{k=1}^n\frac{c_{k-1}}{c_k}=\frac1{c_n}.
\end{equation}
This recovers the prescribed kernel and proves uniqueness. Since $Pe^Q$ is entire, $c_n^{1/n}\to0$ and hence $\Phi_n^{1/n}=c_n^{-1/(2n)}\to\infty$, which verifies (E). Lemma~\ref{lem:leading} and Proposition~\ref{prop:growth} imply $\rho_\Phi=2d$. The rank follows from Theorem~\ref{thm:coherentstructure}.

(iii) The first-order coefficient is $c_1=p_1+q_1$, where we set $p_1=0$ for $m=0$. The positivity of this coefficient together with Lemma~\ref{lem:leading} gives the necessary conditions. To prove sufficiency, we expand $e^Q=\prod_{j=1}^d e^{q_jt^j}$. Under the given assumptions, every contribution to the product is nonnegative. The term of degree $n$ from $e^{q_1t}$ multiplied by the constant terms of all the other factors, including $P$, already gives $c_n\ge q_1^n/n!>0$.
\end{proof}

\begin{remark}\label{rem:positivity}
We emphasize that the positivity condition in (ii) applies to the entire sequence $(c_n)_{n\geq0}$. It is sufficient to require both polynomials to have nonnegative coefficients with $q_1>0$, since the factor $e^{q_1t}$ already has strictly positive coefficients. However, this condition is stronger than necessary. In Example~\ref{ex:ranktwo}, we construct a positive ladder with $p_1<0$ and show that the sign of the relevant polynomial at the integer values of $n$ is sufficient even when the polynomial becomes negative between two consecutive integers.
\end{remark}
\begin{example}[Positive coefficients without (A)]\label{ex:paired}
Consider $\KK(t)=(1+t)e^{t^2}$. Its only zero is $-1$ and its Taylor coefficients satisfy $c_{2j}=c_{2j+1}=1/j!$. The ratios of consecutive coefficients give the weights
\begin{equation}\label{eq:paired-weights}
 \varphi(2j)=j\quad(j\ge1),\qquad \varphi(2j+1)=1\quad(j\ge0).
\end{equation}
Although the coefficients are strictly positive, the odd transition amplitudes are equal to one, violating (A). On the other hand, any block of $k$ consecutive weights contains at least $\lfloor k/2\rfloor$ even indices. The product of the weights at these indices is at least $\lfloor k/2\rfloor!$, and each odd weight is one. Therefore, $\|B^k\|\le(\lfloor k/2\rfloor!)^{-1/2}$, and Remark~\ref{rem:weakdivision} applies. This gives an example of coherent rank one for which the recurrence and the division argument both apply even though the stronger condition (A) fails.
\end{example}

\subsection*{Classification at growth order two}

For $\rho_\Phi<4$ and finite nonvacuum coherent rank, Theorem~\ref{thm:coherentstructure} implies $d=1$, i.e., $Q(t)=qt$. In this case, we can solve the recurrence relation explicitly. We first consider coherent states of rank zero and then extend the calculation to arbitrary finite rank.

\begin{corollary}[Rigidity of rank-zero coherent vectors at order two]\label{cor:rigidity}
Assume (E) and $\rho_\Phi<4$. Nonvacuum coherent states have rank zero if and only if $\varphi(n)=\kappa n$ for some $\kappa>0$, i.e., the weights are canonical up to an overall scaling.
\end{corollary}
\begin{proof}
For coherent rank zero, the polynomial is identically one since $P(0)=1$ and $\deg P=0$. Theorem~\ref{thm:coherentstructure} gives $2d=\rho_\Phi<4$ with $d\ge1$, forcing $d=1$. Thus $\KK(t)=e^{qt}$ for some $q>0$, and its expansion gives
\begin{equation}\label{eq:canonical-rigidity}
 c_n=\frac{q^n}{n!},\qquad
 \varphi(n)=\frac{c_{n-1}}{c_n}=\frac{n}{q}.
\end{equation}
Conversely, $\varphi(n)=\kappa n$ implies $w_n=\kappa^n n!$, giving the zero-free kernel $e^{t/\kappa}$.
\end{proof}

A derivative formula for entire functions of order one with finitely many zeros was also discussed by Rosas~\cite[Lemma~1.2]{rosas2025zeros}. In our case, the signs of the expansion coefficients determine which of these functions correspond to positive ladders.

\begin{theorem}[Complete classification at order two]\label{thm:ordertwo}
Assume (E) and $\rho_\Phi<4$. Nonvacuum coherent vectors have finite rank $m$ if and only if there exist $q>0$ and a real polynomial $P=\sum_{i=0}^mp_it^i$, $p_0=1$, $p_m\neq0$, such that
\begin{equation}\label{eq:Hdef}
H(n):=\sum_{i=0}^{m}p_i\,q^{m-i}\,\ff ni>0\qquad\text{for every integer }n\geq0,
\end{equation}
where $\ff ni=n(n-1)\cdots(n-i+1)$ and $\ff n0=1$, and
\begin{equation}\label{eq:phiH}
\varphi(n)=\frac{n\,H(n-1)}{q\,H(n)}\qquad(n\geq1).
\end{equation}
In this case $p_m>0$, conditions (A), (B), (C) hold, $\rho_\Phi=2$, and $\KK(t)=P(t)e^{qt}$.
\end{theorem}
\begin{proof}
Assume first that the nonvacuum coherent rank is $m<\infty$. Then $2d=\rho_\Phi<4$ by Theorem~\ref{thm:coherentstructure}, so $d=1$. Multiplying the two Taylor series in $\KK=Pe^{qt}$ and factoring out $q^{n-m}/n!$, we find
\begin{equation}\label{eq:linear-exponent-coefficients}
c_n=\sum_{i=0}^{\min(m,n)}p_i\frac{q^{n-i}}{(n-i)!}=\frac{q^{n-m}}{n!}\sum_{i=0}^mp_iq^{m-i}\ff ni=\frac{q^{n-m}H(n)}{n!},
\end{equation}
where $n!/(n-i)!=\ff ni$ for $i\le n$. For $i>n$, the falling factorial contains a zero. Hence the second summation remains valid even when the index of the Taylor coefficient is smaller than the degree of the polynomial.

Since the prefactor $q^{n-m}/n!$ is positive, the sign condition reduces to Eq.~\eqref{eq:Hdef}. For $n\ge1$, the ratio of consecutive coefficients is
\begin{equation}\label{eq:linear-exponent-ratio}
 \frac{c_{n-1}}{c_n}=\frac n q\,\frac{H(n-1)}{H(n)}.
\end{equation}
Conversely, assume Eqs.~\eqref{eq:Hdef} and \eqref{eq:phiH}. The positive numbers $q^{n-m}H(n)/n!$ start at one since $H(0)=q^m$, and their consecutive ratios equal $\varphi(n)$. They therefore coincide with $1/w_n$ by induction. The coefficient identity above now yields $\KK=Pe^{qt}$. By Theorem~\ref{thm:recurrence}, the resulting coherent states have rank $m$ for any nonzero amplitude.

Only the term with $i=m$ contributes to the highest power of $H$, and its coefficient is $p_m$. Positivity on the nonnegative integers then requires $p_m>0$. Thus $H(n-1)/H(n)\to1$, which gives $\varphi(n)\sim n/q$ and implies both (A) and (C). Finally, using $\log w_n=\log n!-(n-m)\log q-\log H(n)=\log n!+O(n)$, we obtain $\rho_\Phi=2$.
\end{proof}

We illustrate the positivity condition in Eq.~\eqref{eq:Hdef} by considering coherent states of ranks one and two.

\begin{example}[Rank one]\label{ex:rankone}
For $q>0$ and $m=1$, let $P=1+\beta t$. Then $H(n)=q+\beta n$ is positive for every $n\geq0$ if and only if $\beta\geq0$. For $\beta>0$,
\begin{equation}\label{eq:rank-one-weights}
\varphi(n)=\frac{n\bigl(q+\beta(n-1)\bigr)}{q\,(q+\beta n)},\qquad
\KK(t)=(1+\beta t)e^{qt},
\end{equation}
with a single stellar zero for $\beta>0$ at any $\alpha\ne0$. Its position is $z=-1/(\beta\alpha)$. For $\alpha=0$, the state is the vacuum and has rank zero. Setting $\beta=0$ recovers the scaled canonical weights $\varphi(n)=n/q$.
\end{example}

\begin{example}[Rank two and positivity on the integers]\label{ex:ranktwo}
For $q>0$ and $m=2$, let $P=1-\beta t+t^2$ and choose $\beta q=4$. Then
\begin{equation}\label{eq:rank-two-polynomial}
H(n)=q^2-4n+n(n-1)=(n-2)(n-3)+(q^2-6).
\end{equation}
The minimum over the nonnegative integers is $\min_{n\geq0}H(n)=q^2-6$, attained at $n=2,3$. Therefore, the weights in Eq.~\eqref{eq:phiH} are admissible if and only if $q^2>6$. At $q^2=6$, $c_2=c_3=0$. Interestingly, for $6<q^2<25/4$, the polynomial $H$ becomes negative on a subinterval of $(2,3)$ while remaining positive at every integer. Requiring positivity on the entire positive real axis would therefore eliminate these solutions. For $q^2>6$, $\beta=4/q<2$, and the two roots of $P$ form a nonreal conjugate pair. Hence every coherent state with a nonzero amplitude has rank two. Furthermore, $p_1=-\beta<0$, so an admissible ladder can be obtained even when one of the coefficients of $P$ is negative.
\end{example}

\subsection*{Coherent states of rank zero at growth order four}

For $\rho_\Phi=4$, the uniqueness result of Corollary~\ref{cor:rigidity} no longer holds. In particular, the choice $m=0$ and $d=2$ already gives noncanonical weights for which every coherent state has zero stellar rank. We first characterize this family and then verify the growth conditions needed to study general states.

\begin{proposition}[Quadratic-exponential rank-zero family]\label{prop:quadfamily}
Let $\KK(t)=e^{at+bt^2}$ with real $a$ and $b\neq0$. Then all Taylor coefficients
\begin{equation}\label{eq:quadcoeff}
c_n=\sum_{k=0}^{\lfloor n/2\rfloor}\frac{a^{n-2k}b^k}{k!\,(n-2k)!},\qquad (n+1)c_{n+1}=a\,c_n+2b\,c_{n-1},
\end{equation}
are positive if and only if $a>0$ and $b>0$. For such $(a,b)$ the weights $\varphi(n)=c_{n-1}/c_n$ satisfy (E) and $\rho_\Phi=4$, and all nonvacuum coherent vectors have rank zero although the weights are not canonical. For example $\varphi(1)=1/a$ and $\varphi(2)=2a/(a^2+2b)$.
\end{proposition}
\begin{proof}
In the expansion of $e^{at}e^{bt^2}$, a term of degree $n$ contains $k$ quadratic factors with $n-2k$ linear ones. This gives the sum in Eq.~\eqref{eq:quadcoeff}. Comparing the coefficients on both sides of $\KK'=(a+2bt)\KK$ gives the recurrence relation. If all the coefficients are positive, then $a=c_1>0$ and Lemma~\ref{lem:leading} implies $b>0$. Conversely, for $a,b>0$, the term with $k=0$ is strictly positive and all other contributions are nonnegative. The remaining statements follow from Theorem~\ref{thm:recurrence}(ii).
\end{proof}
\begin{proposition}[Growth of the quadratic family]\label{prop:quadgrowth}
For $a,b>0$ in Proposition~\ref{prop:quadfamily},
$\varphi(n)\sim\sqrt{n/(2b)}$. In particular (A) and (C) hold.
\end{proposition}
\begin{proof}
For $n\ge1$, to evaluate the ratio of the two consecutive sums in Eq.~\eqref{eq:quadcoeff}, we express the ratio in terms of an expectation value with respect to a single distribution. Let $J=n-2k$ denote the number of linear factors in a term of the expansion. For $0\le j\le n$ with the same parity as $n$, we define
\begin{equation}\label{eq:quadratic-distribution}
 u_j=\frac{a^j b^{(n-j)/2}}{j!((n-j)/2)!},
 \qquad \Pr(J=j)=\frac{u_j}{c_n}.
\end{equation}
By construction, $\sum_j u_j=c_n$. Multiplying each summand by $j$ cancels a factor in $j!$. The term with $j=0$ vanishes, and replacing $j$ by $j-1$ in the remaining sum gives precisely the allowed indices for $n-1$. Consequently,
\begin{equation}\label{eq:quadratic-expectation}
 \sum_j j u_j=a c_{n-1},\qquad
 \mathbb E J=a\frac{c_{n-1}}{c_n}=a\varphi(n).
\end{equation}
We next show that the distribution of $J$ is concentrated around its characteristic scale. Since the allowed values differ by two, for $j+2\le n$ we consider the ratio

\begin{equation}\label{eq:quadratic-ratio}
 \frac{u_{j+2}}{u_j}=\frac{a^2(n-j)}{2b(j+1)(j+2)}.
\end{equation}
Let $L=a\sqrt{n/(2b)}$. The ratio is a decreasing function of $j$. For $j/L\to x>0$, it converges to $x^{-2}$ since $j/n\to0$. Hence, away from a neighborhood of $L$, the terms increase below this scale and decrease above it.

More precisely, fix $0<\delta<1$. By monotonicity there is an $\epsilon\in(0,1)$ such that for all large $n$ the ratio exceeds $1+\epsilon$ below $(1-\delta/2)L$ and is less than $1-\epsilon$ above $(1+\delta/2)L$. Starting from any index outside $[(1-\delta)L,(1+\delta)L]$, we take $h=\lfloor\delta L/4\rfloor$ steps toward $L$. The total distance is $2h\le\delta L/2$, so every step stays within the corresponding ratio bound. Consequently, the initial term is bounded by $\max\{(1+\epsilon)^{-1},1-\epsilon\}^h$ times the final term, which is bounded by $c_n$. Summing over at most $n+1$ starting indices gives, for some $c_\delta>0$,
\begin{equation}\label{eq:quadratic-tail}
 \Pr(|J/L-1|>\delta)\le(n+1)e^{-c_\delta L}.
\end{equation}
Since $J\le n$, we obtain
\begin{equation}\label{eq:quadratic-concentration}
 |\mathbb E(J/L)-1|\le\delta+(1+n/L)(n+1)e^{-c_\delta L}.
\end{equation}
Since $L$ grows as $\sqrt n$, the second term vanishes in the limit. Taking $\delta\downarrow0$ gives $\mathbb E J\sim L$. Dividing by $a$ gives the desired asymptotic expression.

\end{proof}
In particular, we can apply Theorem~\ref{thm:factor} with $\deg Q\leq4$ to general states of this family, whereas the exponent of the coherent states is only quadratic.

\subsection*{Rigidity under finite changes of the ladder}
So far we have constructed generalized bosons with a prescribed finite coherent rank by determining the entire sequence of ladder weights. We now fix the transition amplitudes at high occupation numbers and allow only finitely many of the remaining amplitudes to vary. In Theorem~\ref{thm:finitechange}, we show that the finite coherent rank is sensitive to any nontrivial change of this type. Our proof uses the great Picard theorem and requires only (E). For comparison, we also give a second proof under the additional assumption (B), for which we first establish the following lemma.

\begin{lemma}[Independence of exponentials]\label{lem:borel}
Let $g_1,\dots,g_k$ be polynomials such that $g_i-g_j$ is nonconstant for $i\neq j$, and let $A_1,\dots,A_k$ be polynomials with $\sum_{j=1}^kA_je^{g_j}\equiv0$. Then $A_1=\dots=A_k=0$.
\end{lemma}
\begin{proof}
We prove the statement by induction on the number of exponentials. For $k=1$, the result follows from the fact that an exponential has no zeros. Suppose that the statement holds for $k-1$ terms. If at least one coefficient is nonzero, we can relabel the terms such that $A_k\ne0$. On a disk containing no zeros of $A_k$, we divide by $A_ke^{g_k}$ to obtain
\begin{equation}\label{eq:exponential-division}
 \sum_{j<k}\frac{A_j}{A_k}e^{g_j-g_k}=-1 .
\end{equation}
Differentiating the last equation eliminates the constant term. Multiplying by $A_k^2e^{g_k}$ then gives $\sum_{j<k} C_je^{g_j}=0$ with
\begin{equation}\label{eq:exponential-derivative}
C_j=A_kA_j'-A_jA_k'+A_jA_k(g_j-g_k)' ,
\end{equation}
and the identity extends to $\CC$ by analyticity. The remaining exponents have pairwise nonconstant differences. By induction, $C_j=0$ for every $j<k$. On the disk, each function $(A_j/A_k)e^{g_j-g_k}$ consequently has zero derivative and is constant.

Suppose that $A_j\ne0$. The corresponding constant $\kappa$ is nonzero, and the identity $A_j e^{g_j-g_k}=\kappa A_k$ extends to the complex plane. Thus $e^{g_j-g_k}$ is rational with all finite poles removable and is consequently a polynomial. A zero-free polynomial must be constant, contradicting the assumption on $g_j-g_k$. It follows that every $A_j$ with $j<k$ vanishes, which would imply $A_ke^{g_k}=0$. This contradiction completes the induction.
\end{proof}

\begin{theorem}[Rigidity of finite coherent rank]\label{thm:finitechange}
Suppose that $\varphi$ satisfies (E) and that its nonvacuum coherent states have finite rank. Consider a second positive ladder $\tilde\varphi$ with $\tilde\varphi(0)=0$ and $\tilde\varphi(n)=\varphi(n)$ for all $n>N$, for some $N\ge1$. If $\tilde\varphi\neq\varphi$, the following statements hold.
\begin{enumerate}[label=(\roman*)]
\item With $\varrho=\prod_{k=1}^N\frac{\tilde\varphi(k)}{\varphi(k)}$, the kernels satisfy $\mathcal K_{\tilde\Phi}=\varrho^{-1}\KK+R$, where $R$ is a nonzero polynomial of degree less than $N$.
\item The modified ladder $\tilde\varphi$ satisfies (E) with $\rho_{\tilde\Phi}=\rho_\Phi$. The spaces $\mathcal H_{\tilde\Phi}$ and $\HH$ coincide as sets of entire functions and have equivalent norms. Each of the conditions (A) and (C) holds for $\tilde\varphi$ if and only if it holds for $\varphi$.
\item Every nonvacuum coherent state of $\tilde\varphi$ has infinite stellar rank.
\end{enumerate}
\end{theorem}
\begin{proof}
(i) For $n\ge N$, the product defining $\tilde w_n$ contains all the modified weights. Consequently, $\tilde w_n=\varrho w_n$ and $\tilde c_n=c_n/\varrho$. Subtracting the series after rescaling the common tail gives
\begin{equation}\label{eq:kernel-perturbation}
 \mathcal K_{\tilde\Phi}(t)=\varrho^{-1}\KK(t)+R(t),\qquad
 R(t)=\sum_{n<N}(\tilde c_n-c_n/\varrho)t^n .
\end{equation}
We first show that a cancellation in the product $\varrho$ cannot make the polynomial $R$ vanish identically. Indeed, if $R=0$, comparison of the constant terms gives $\varrho=1$. We would then have $\tilde c_n=c_n$ for every index. Taking the ratios of consecutive coefficients would give identical ladder weights, contrary to our assumption.

(ii) Since the ratios $\tilde w_n/w_n$ take only finitely many positive values, they have a strictly positive minimum $a$ and a finite maximum $b$. Multiplying $aw_n\le\tilde w_n\le bw_n$ by the squared modulus of each Taylor coefficient and summing gives
\begin{equation}\label{eq:equivalent-norms}
 a\norm f_\Phi^2\le\norm f_{\tilde\Phi}^2\le b\norm f_\Phi^2.
\end{equation}
Thus the two weighted spaces contain precisely the same entire functions and have equivalent norms~\cite{shields}. For $n\ge N$, $\log\tilde\Phi_n=\log\Phi_n+\tfrac12\log\varrho$. Taking $n$th roots gives (E) for the modified ladder. Since $\log\Phi_n\to\infty$, the ratio $\log\tilde\Phi_n/\log\Phi_n$ tends to one. The two upper limits in (B) thus agree, including when they are zero or infinite. Conditions (A) and (C) depend only on the asymptotic behavior of the transition amplitudes.

(iii) To determine the number of zeros of the modified kernel, we choose a disk containing all the zeros of $\KK$ and $R$. Outside this disk, we can divide by $R$ and write
\begin{equation}\label{eq:picard-quotient}
 G=\frac{\KK}{\varrho R},\qquad
 \mathcal K_{\tilde\Phi}=R(G+1).
\end{equation}
In the exterior of the disk, $G$ is holomorphic and zero-free. To examine infinity, put $H(w)=G(1/w)$ for $0<|w|$ sufficiently small. If the isolated singularity at zero were removable or a pole, $w^kH(w)$ would be bounded near zero for some integer $k\ge0$. Thus $|G(t)|=O(|t|^k)$ at infinity. Multiplication by $\varrho R$ would then give a polynomial growth bound for $\KK$. By Cauchy's estimates, all its Taylor coefficients of sufficiently high order would vanish, contradicting the strict positivity of each $c_n$.

Hence $H$ has an essential singularity at zero. By the great Picard theorem~\cite{picard}, $H$ can omit at most one finite value in each sufficiently small punctured disk. It omits zero, so it takes the value $-1$ arbitrarily close to zero. Equivalently, $G(t)=-1$ for arbitrarily large $|t|$. Each such point is a zero of $\mathcal K_{\tilde\Phi}$. It follows from Lemma~\ref{lem:coherentrank} that the modified ladder has infinite coherent rank for every nonzero amplitude.
\end{proof}

\begin{proof}[Alternative proof of (iii) under (B)]
Using Theorem~\ref{thm:coherentstructure}, we can write $\KK=Pe^Q$ with $P\ne0$ and $\deg Q=d\ge1$. Suppose that $\mathcal K_{\tilde\Phi}$ also has finitely many zeros. By part (ii) and Proposition~\ref{prop:growth}, the modified kernel has finite order. The same characterization applied to $\tilde\varphi$ gives $\mathcal K_{\tilde\Phi}=\tilde Pe^{\tilde Q}$, where $\tilde P\neq0$ and $\deg\tilde Q\ge1$. Combining these expressions gives
\begin{equation}\label{eq:finitechange}
\varrho^{-1}P\,e^{Q}-\tilde P\,e^{\tilde Q}+R\,e^{0}=0 .
\end{equation}
If $\tilde Q-Q$ is nonconstant, the pairwise differences of the exponents $0,Q,\tilde Q$ are nonconstant. By Lemma~\ref{lem:borel}, we would have $P=0$, which is a contradiction. If $\tilde Q=Q+\kappa$ for a constant $\kappa$, Eq.~\eqref{eq:finitechange} reduces to $(\varrho^{-1}P-e^{\kappa}\tilde P)e^Q+R=0$. Applying Lemma~\ref{lem:borel} with the two exponents $Q$ and $0$ gives $R=0$, contradicting part (i). Thus $\mathcal K_{\tilde\Phi}$ has infinitely many zeros, and the result follows from Lemma~\ref{lem:coherentrank}.
\end{proof}

We say that two sequences of weights are \emph{finitely equivalent} if they differ at only finitely many indices. Applying the above theorem to either of the two sequences gives the following corollary.

\begin{corollary}[At most one finite-rank ladder per class]\label{cor:onepermember}
In each finite-equivalence class of weights satisfying (E), at most one sequence has nonvacuum coherent vectors of finite rank.
\end{corollary}

From a physical point of view, it is interesting to compare the change in stellar rank with the change in the coherent state itself. We first show that we can make the latter arbitrarily small in the common number basis.

\begin{proposition}[Arbitrarily small changes]\label{prop:smallchange}
Let $\varphi$ be as in Theorem~\ref{thm:finitechange}, with coherent rank $m$. For $N\ge1$ and $\varepsilon=(\varepsilon_1,\dots,\varepsilon_N)\in(-\tfrac12,\tfrac12)^N$ define $\varphi_\varepsilon(k)=\varphi(k)(1+\varepsilon_k)$ for $1\le k\le N$ and $\varphi_\varepsilon(k)=\varphi(k)$ otherwise. Let $\ket\alpha_\varepsilon$ denote the corresponding normalized coherent state. For fixed $\alpha$, $\ket\alpha_\varepsilon\to\ket\alpha_\Phi$ in the norm of $\FF$ as $\max_k|\varepsilon_k|\to0$. For $\alpha\neq0$ the rank of $\ket\alpha_\varepsilon$ equals $m$ if $\varepsilon=0$ and is infinite otherwise. For each compact set $D\subset\CC$ and each open neighborhood $V$ of the zero set of $\KK$, the modified kernel has no zeros in $D\setminus V$ for all sufficiently small perturbations.
\end{proposition}
\begin{proof}
To compare the expansion coefficients, let $\theta_n=\Phi_{\varepsilon,n}/\Phi_n=\prod_{k=1}^{\min(n,N)}(1+\varepsilon_k)^{1/2}$ and $\eta=\max_k|\varepsilon_k|$. We then have $(1-\eta)^{N/2}\le\theta_n\le(1+\eta)^{N/2}$ for all $n$. The unnormalized vectors $v_\varepsilon=\sum_n\alpha^n\Phi_{\varepsilon,n}^{-1}\ket n$ satisfy
\begin{equation}\label{eq:perturbation-norm}
\norm{v_\varepsilon-v_0}^2=\sum_n\frac{|\alpha|^{2n}}{\Phi_n^2}\bigl|\theta_n^{-1}-1\bigr|^2\le\sup_n\bigl|\theta_n^{-1}-1\bigr|^2\,\KK(|\alpha|^2)\longrightarrow0,
\end{equation}
and the limiting vector has vacuum component one. Since its norm is nonzero, the normalized vectors converge as well. By Theorem~\ref{thm:finitechange}, any nontrivial change gives infinite coherent rank.

To follow the zeros as the weights approach their original values, consider part (i) of the theorem. Since $\varrho_\varepsilon\to1$ and the finitely many coefficients of $R_\varepsilon$ converge to zero, we have $\mathcal K_{\Phi_\varepsilon}\to\KK$ uniformly on every fixed disk. If $D\setminus V$ is nonempty, $|\KK|$ has a strictly positive minimum there. Uniform convergence excludes zeros of the modified kernel on this set for sufficiently small perturbations. On a circle containing no zeros of $\KK$, the difference between the two kernels is eventually smaller in modulus than the minimum of $|\KK|$ on that circle. By Rouch\'e's theorem, the number of zeros enclosed by the circle remains unchanged. Applying the same argument on small disjoint circles around the original zeros preserves the total multiplicity within each circle. Hence, for any fixed disk containing the original zeros in its interior, the additional zeros lie outside the disk for sufficiently small perturbations.
\end{proof}

In the following, we calculate the trace distance explicitly for a change in a single transition amplitude. We identify the number bases of the two generalized bosons so that both vectors belong to the same Hilbert space. The stellar rank of each vector is evaluated in the analytic representation determined by its own ladder.

\begin{proposition}[Trace distance for a single change]\label{prop:distance}
Let $u$ and $v$ be normalized coherent vectors of the same amplitude before and after multiplying $\varphi(j)$ by $1+\varepsilon>0$, $j\ge1$. Put $s=(1+\varepsilon)^{-1/2}$ and $p=\sum_{n\ge j}|\langle n\mid u\rangle|^2$. The trace distance of their pure states satisfies
\begin{equation}\label{eq:trace-single-weight}
 D(u,v)=\sqrt{1-|\langle u\mid v\rangle|^2}
 =\frac{|1-s|\sqrt{p(1-p)}}{\sqrt{1-p+s^2p}}
 \le \frac{|1-s|}{1+s}.
\end{equation}
The bound is uniform in both $\alpha$ and $j$. It is attained when $p=1/(1+s)$.
\end{proposition}
\begin{proof}
With the phase convention of Eq.~\eqref{eq:coherent}, both vacuum amplitudes are positive. We decompose the original state as $u=u_{<j}+u_{\ge j}$, where the two orthogonal components have squared norms $1-p$ and $p$, respectively. Only the expansion coefficients with $n\ge j$ contain the modified weight in the denominator. Before normalization, all these coefficients are multiplied by the same factor $s$. We therefore obtain
\begin{equation}\label{eq:tail-overlap}
 v=\frac{u_{<j}+s u_{\ge j}}{\sqrt{1-p+s^2p}},\qquad
 \langle u,v\rangle=\frac{1-p+sp}{\sqrt{1-p+s^2p}} .
\end{equation}
Subtracting the squared modulus of the overlap from one gives
\begin{equation}\label{eq:distance-squared}
 D^2=\frac{1-p+s^2p-(1-p+sp)^2}{1-p+s^2p}
 =\frac{(1-s)^2p(1-p)}{1-p+s^2p}.
\end{equation}
To obtain a bound independent of the coherent amplitude, we complete the square,
\begin{equation}\label{eq:distance-bound-square}
 1-p+s^2p-(1+s)^2p(1-p)=(1-(1+s)p)^2\ge0 .
\end{equation}
Hence $p(1-p)/(1-p+s^2p)\le(1+s)^{-2}$, with equality at $p=1/(1+s)$.

\end{proof}

\begin{example}[One step of the canonical ladder]\label{ex:onestep}
As an example, consider $\varphi(n)=n$ and modify only the first weight by setting $\tilde\varphi(1)=1+\varepsilon$ with $\varepsilon>-1$ and $\varepsilon\ne0$. In this case, $\tilde w_n=(1+\varepsilon)n!$ for $n\ge1$, giving
\begin{equation}\label{eq:canonical-perturbation}
\mathcal K_{\tilde\Phi}(t)=1+\frac{e^t-1}{1+\varepsilon}=\frac{e^t+\varepsilon}{1+\varepsilon}.
\end{equation}
The zeros are determined by $e^t=-\varepsilon$. More explicitly, the solutions are $t_\ell=\log|\varepsilon|+i\pi(2\ell+1)$ for $\varepsilon>0$ and $t_\ell=\log|\varepsilon|+2\pi i\ell$ for $\varepsilon<0$, with $\ell\in\mathbb Z$. All the zeros are simple, and their real parts approach $-\infty$ as $\varepsilon\to0$. Thus the coherent state $\ket\alpha_{\tilde\Phi}$ with $\alpha\ne0$ has stellar zeros at $t_\ell/\alpha$. Setting $x=|\alpha|^2$ and $A=e^x$, we obtain the following overlap with the canonical coherent state in the common Fock basis,
\begin{equation}\label{eq:canonical-overlap}
\langle u\mid v\rangle=\frac{A-1+\sqrt{1+\varepsilon}}{\sqrt{A(A+\varepsilon)}}
=1-\frac{(A-1)\,\varepsilon^2}{8A^2}+O(\varepsilon^3),
\end{equation}
where $u$ and $v$ denote the original and modified normalized states, respectively. For a fixed $\alpha\ne0$, the smallest modulus of a stellar zero is $|\alpha|^{-1}\log(1/|\varepsilon|)+o(1)$ as $\varepsilon\to0$. The corresponding trace distance is $D=\tfrac12|\varepsilon|\,e^{-x}\sqrt{e^x-1}+O(\varepsilon^2)$. Since $p=1-e^{-x}$ takes all values in $[0,1)$, we can attain the bound in Proposition~\ref{prop:distance} by varying the coherent amplitude. Thus, in the limit $\varepsilon\to0$, the trace distance can be made arbitrarily small even though the two states have ranks $0$ and $\infty$ in their respective representations.
\end{example}

\begin{remark}[Dependence of the rank on the representation]
The two stellar maps are related by $F^{\tilde\Phi}_\psi=F^\Phi_{T\psi}$, where $T\ket n=(\Phi_n/\tilde\Phi_n)\ket n$. In particular, the difference $T-\varrho^{-1/2}I$ is a finite-rank operator. We are therefore comparing two different rank functionals. The above example makes no assertion about discontinuity for a fixed representation and is consistent with Theorem~\ref{thm:closed}.
\end{remark}

\section{Applications to generalized bosonic models}\label{sec:models}
In this section, we apply our results to several families of generalized bosons. We first evaluate $\rho_\Phi$ and determine which of the conditions (E), (A), (B) and (C) are satisfied. We then study the normalizability of explicit stellar functions and calculate the stellar rank of the corresponding coherent states.

\subsection{Power-law weights}\label{subsec:power}
We first consider the power-law structure function $\varphi(n)=n^s$ with $s>0$. In this case, $w_n=(n!)^s$. Applying Stirling's formula gives $\log\Phi_n=\tfrac s2n\log n+O(n)$ and hence $\rho_\Phi=2/s$. Conditions (A)--(C) are all satisfied.

To determine which zero-free factors are allowed, we need to check the coefficient norm in addition to the degree bound in Theorem~\ref{thm:factor}. Consider $f(z)=z^ke^{az^d}$ with $k\in\NN$, an integer $d\geq1$ and $a\neq0$. We have
\begin{equation}\label{eq:powernorm}
\norm{z^ke^{az^d}}_\Phi^2=\sum_{j\geq0}t_j,\qquad t_j=\frac{|a|^{2j}((dj+k)!)^s}{(j!)^2},\qquad
\frac{t_{j+1}}{t_j}\sim|a|^2d^{sd}j^{sd-2}.
\end{equation}
By the ratio test, the series converges for all $a$ when $sd<2$ and diverges for any $a\neq0$ when $sd>2$. In the critical case $sd=2$, the series converges for $|a|<1/d$ and diverges for $|a|>1/d$. At the boundary $|a|=1/d$, we use Stirling's formula to obtain $t_j\sim C_{d,k}j^{s(k+1/2)-1}$ with $C_{d,k}>0$ (Appendix~\ref{app:stirling}), which implies divergence. The resulting criterion is
\begin{equation}\label{eq:criterion}
z^ke^{az^d}\in\HH\iff sd<2\ \text{ or }\ (sd=2\text{ and }|a|<1/d)\qquad(a\neq0),
\end{equation}
and the stellar rank of each admissible function of this form is $k$. For example, by setting $s=2/3$ and $d=3$, we obtain a zero-free cubic exponential for $|a|<1/3$. This gives a state of rank zero in the corresponding weighted space, although a cubic exponential does not represent a canonical Gaussian state. For $s>2$, we recover the collapse of the hierarchy in Theorem~\ref{thm:collapse}.

We next consider the coherent states. The normalization function is given by $\mathcal K_{s}(t)=\sum_nt^n/(n!)^s$. It follows from Corollary~\ref{cor:nonintegerorder} that the coherent rank is infinite for any nonzero amplitude unless $2/s$ is an even integer, i.e., $s=1/d$ with $d\in\{1,2,\dots\}$. For $s=1$, we recover the standard bosonic coherent states of rank zero. Interestingly, for $s\in(1,2)$ we have $\rho_\Phi\in(1,2)$. In this regime there exist nonpolynomial stellar functions of finite rank, as seen from the norm calculation above, and Theorem~\ref{thm:collapse} does not apply. Nevertheless, all nonvacuum coherent states have infinite rank.

The normalization function in this case is the Le Roy function. Kabluchko and Marynych~\cite{kabluchko2026leroy} obtained infinitely many simple negative zeros for $s\ge2$ and infinitely many nonreal zeros for $0<s<2$, $s\ne1$. For $s>1$, the result also follows from Rosas~\cite{rosas2025zeros}. Here we give an independent derivation for the cases $s=1/d$, $d\ge2$ for which the growth order criterion alone is inconclusive. We determine the only possible exponent $Q$ from the growth along the positive real axis and exclude this possibility by comparing Taylor coefficients.

\begin{proposition}[Power-law coherent rank]\label{prop:powercoherent}
For $\varphi(n)=n^s$ with $s>0$, nonvacuum coherent vectors have finite stellar rank if and only if $s=1$, in which case the rank is zero.
\end{proposition}
\begin{proof}
In view of the preceding discussion, it suffices to consider $s=1/d$ for an integer $d\geq2$. We denote the kernel and its individual terms by $\mathcal K_{1/d}(x)=\sum_{n\geq0}x^n/(n!)^{1/d}$ and $a_n(x)=x^n/(n!)^{1/d}$, respectively.
We first estimate the kernel along the positive real axis and then compare the coefficients whose indices are multiples of $d$.

\emph{Step 1. Asymptotic behavior on the positive real axis.} For $x\to+\infty$, we show that
\begin{equation}\label{eq:leroy-asymptotic}
 \log\mathcal K_{1/d}(x)=x^d/d+O(\log x).
\end{equation}
Stirling's formula gives $\log a_n(x)=g(n)+O(\log(n+2))$, where
\begin{equation}\label{eq:leroy-saddle}
 g(y)=y\log x-(y\log y-y)/d,\quad
 g'(y)=\log x-\tfrac1d\log y,\quad g''(y)=-1/(dy).
\end{equation}
The maximum value is $g(x^d)=x^d/d$. By Taylor's theorem, replacing $x^d$ by its integer part changes $g$ by at most $O(1)$. Keeping only the corresponding positive term in the series gives the desired lower bound.

To derive an upper bound, let $N=\lceil2^dx^d\rceil$. For $1\le n\le N$, the error in Stirling's formula is uniformly $O(\log x)$ for a fixed $d$. For all subsequent terms, the ratio $a_{n+1}/a_n=x/(n+1)^{1/d}$ is bounded by $1/2$. Thus the sum starting from $N$ is at most $2a_N$. Including $a_0=1$ gives
\begin{equation}\label{eq:leroy-upper}
 \mathcal K_{1/d}(x)\le(N+2)\max_{0\le n\le N}a_n(x).
\end{equation}
Taking logarithms introduces a correction of at most $\log(N+2)=O(\log x)$ to the logarithm of the largest term. This proves the claimed estimate.

\emph{Step 2. Determination of the exponent.} Suppose that the coherent rank is finite. Since $\rho_\Phi=2d<\infty$, Theorem~\ref{thm:coherentstructure} implies $\mathcal K_{1/d}=Pe^Q$, where $P,Q$ are real polynomials, $P(0)=1$, $Q(0)=0$ and $P>0$ on $[0,\infty)$. Consequently, $\log P(x)=O(\log x)$. Step 1 then implies $Q(x)-x^d/d=O(\log x)$ as $x\to+\infty$. A real polynomial growing at most logarithmically must be constant. Evaluating it at $0$, we find that the constant vanishes, giving $Q(t)=t^d/d$.

\emph{Step 3. Comparison of Taylor coefficients.} Let $m=\deg P$ and write $P(t)=\sum_{j=0}^mp_jt^j$, where $p_j=0$ for $j>m$. Since $e^{t^d/d}=\sum_k t^{dk}/(d^kk!)$, only powers in $P$ whose degrees are multiples of $d$ contribute to the coefficient of $t^{dn}$. Comparing the coefficients of $t^{dn}$ in $\mathcal K_{1/d}=Pe^{t^d/d}$ gives
\begin{equation}\label{eq:leroy-multiples}
\frac1{((dn)!)^{1/d}}=\sum_{0\leq k\leq\min(n,\lfloor m/d\rfloor)}\frac{p_{dk}}{d^{\,n-k}(n-k)!},
\quad\text{so}\quad
\frac{d^n\,n!}{((dn)!)^{1/d}}=\sum_{0\leq k\leq\lfloor m/d\rfloor}p_{dk}\,d^k\,\ff nk
\end{equation}
for $n\geq m/d$. The right-hand side is a fixed polynomial $T(n)$. By Stirling's formula, the left-hand side is asymptotic to
\begin{equation}\label{eq:leroy-stirling}
\frac{\sqrt{2\pi n}}{(2\pi dn)^{1/(2d)}}=(2\pi)^{\frac12-\frac1{2d}}\,d^{-\frac1{2d}}\;n^{\frac{d-1}{2d}}.
\end{equation}
The left-hand side is positive, so $T\not\equiv0$. In particular, $T(n)$ must be asymptotic to a nonzero multiple of $n^k$ for an integer $k$. This contradicts $(d-1)/(2d)\in(0,1/2)$ for $d\geq2$.
\end{proof}

\subsection{Parabose weights}\label{subsec:parabose}
We next consider parabosons. In this case, the growth order is the same as for standard bosons, i.e., $\rho_\Phi=2$, and we can apply Theorem~\ref{thm:ordertwo} to determine the coherent rank. The structure function depends on the parity of the occupation number and is given by
\begin{equation}\label{eq:parabose}
\varphi_p(n)=n+\frac{p-1}{2}\bigl(1-(-1)^n\bigr),\qquad p>0,
\end{equation}
which for integer $p$ reproduces the single-mode deformed-oscillator realization of parabosons of order $p$ \cite{green1953generalized,jagannathan1981boson,chaturvedi1991bose}. We use $(x)_0=1$ and $(x)_j=\prod_{i=0}^{j-1}(x+i)$ for $j\ge1$. Thus $(x)_j=\Gamma(x+j)/\Gamma(x)$ whenever both gamma factors are finite. Multiplying the even and odd steps separately gives
\begin{equation}\label{eq:parafactorials}
\begin{aligned}
 w_{2j}&=4^jj!\,(p/2)_j, & w_{2j+1}&=2\cdot4^jj!\,(p/2)_{j+1},\\
 \frac{w_{2j}}{(2j)!}&=\frac{(p/2)_j}{(1/2)_j}, &
 \frac{w_{2j+1}}{(2j+1)!}&=p\,\frac{(p/2+1)_j}{(3/2)_j}.
\end{aligned}
\end{equation}
It follows that $\log w_n=\log n!+\tfrac{p-1}2\log n+O(1)$ and $\rho_\Phi=2$. Conditions (A)--(C) hold. For $|a|<1/2$, the binomial series gives
\begin{equation}\label{eq:paranorms}
\norm{e^{az^2}}_\Phi^2=(1-4|a|^2)^{-p/2},\qquad
\norm{ze^{az^2}}_\Phi^2=p\,(1-4|a|^2)^{-p/2-1},
\end{equation}
and both series diverge for $|a|\geq1/2$. In particular, at $|a|=1/2$, the terms are asymptotic to positive multiples of $j^{p/2-1}$ and $j^{p/2}$, respectively. Within the convergence region, the two norm formulas allow us to construct normalized states of ranks zero and one.

\begin{proposition}[Parabose coherent rank]\label{prop:paracoherent}
For the weights \eqref{eq:parabose}, nonvacuum coherent vectors have rank zero if $p=1$ and infinite rank if $p\neq1$.
\end{proposition}
\begin{proof}
For $p=1$, we recover the standard bosonic ladder. Suppose that $p\neq1$ and that the coherent rank is finite. Since $\rho_\Phi=2<4$, Theorem~\ref{thm:ordertwo} implies that $n!\,c_n=q^{n-m}H(n)$ for some $q>0$ and a polynomial $H$ of degree $m$. Denote its leading coefficient by $h_m$. This coefficient is equal to the leading coefficient of $P$ in Theorem~\ref{thm:ordertwo}, and $h_m>0$. Equation~\eqref{eq:parafactorials} gives
\begin{equation}\label{eq:parabose-asymptotic}
(2j)!\,c_{2j}=\frac{(1/2)_j}{(p/2)_j}\sim\frac{\Gamma(p/2)}{\Gamma(1/2)}\,j^{(1-p)/2}\qquad(j\to\infty),
\end{equation}
where we have used $\Gamma(j+x)/\Gamma(j+y)\sim j^{x-y}$. Let $b_j=(2j)!\,c_{2j}$. The asymptotic behavior of the ratio of gamma functions gives a power law, implying $b_{j+1}/b_j\to1$. On the other hand, the expression for finite coherent rank gives
\begin{equation}\label{eq:parabose-ratio}
 \frac{b_{j+1}}{b_j}=q^2\frac{H(2j+2)}{H(2j)}\longrightarrow q^2.
\end{equation}
Positivity of the exponential parameter implies $q=1$. Comparing powers of $j$, we find that $H(2j)\sim h_m2^mj^m$ must grow as a positive multiple of $j^{(1-p)/2}$, which requires $m=(1-p)/2$. For $p>0$, the exponent is strictly less than $1/2$, so the only possible nonnegative integer is zero. This implies $p=1$, contradicting the assumption.
\end{proof}
\begin{remark}[Relation to the Kummer function]
Let $k=(p-1)/2$ and $M={}_1F_1$. For $k>0$, the one-dimensional Dunkl kernel can be expressed in terms of the Kummer function~\cite{anker}. We show that this representation gives the normalization function over the full range $k>-1/2$,
\begin{equation}\label{eq:kummer-kernel}
\KK(t)=e^t M(k,2k+1,-2t).
\end{equation}
To verify this relation, set $f(t)=e^t M(k,2k+1,-2t)$. Kummer's transformation gives $f(-t)=e^t M(k+1,2k+1,-2t)$. For $j\ge0$, the identity $k[(k+1)_j-(k)_j]=j(k)_j$ holds also at $k=0$. Applied term by term with $x=-2t$, it gives $x\partial_x M(k,2k+1,x)=k[M(k+1,2k+1,x)-M(k,2k+1,x)]$. Differentiating $f$ therefore yields
$t f'(t)+k(f(t)-f(-t))=t f(t)$.
Together with $f(0)=1$, this gives exactly the recurrence relation $\varphi_p(n)c_n=c_{n-1}$ for $n\ge1$, which is also valid for $-1/2<k<0$. For $p\ne1$, neither $k$ nor $k+1$ is a nonpositive integer. Thus the theorem on the zeros of the Kummer function~\cite{dlmf1309} gives the same result for the coherent rank.
\end{remark}

\begin{remark}[Even and odd parts of the kernel]
Setting $u=p/2$ and separating the even and odd terms in Eq.~\eqref{eq:parafactorials}, we obtain
\begin{equation}\label{eq:bessel-kernel}
\begin{aligned}
 \KK(t)&=\sum_{j\ge0}\frac{(t/2)^{2j}}{j!(u)_j}
       +\sum_{j\ge0}\frac{(t/2)^{2j+1}}{j!(u)_{j+1}}\\
 &=\Gamma(u)(t/2)^{1-u}\big[I_{u-1}(t)+I_u(t)\big].
\end{aligned}
\end{equation}
Indeed, inserting the defining series
$I_\gamma(t)=\sum_{j\ge0}(t/2)^{2j+\gamma}/(j!\,\Gamma(j+\gamma+1))$
reproduces both sums term by term. The equality holds initially on the positive real axis, and the series give its single-valued entire continuation with $\KK(0)=1$. For $p=1$, we recover $\cosh t$ and $\sinh t$, respectively. For $p=3$, $\KK(t)=(te^t-\sinh t)/t^2$, where the singularity at the origin is removable.
\end{remark}

\begin{remark}[Indexing the vacuum]\label{rem:CV}
To clarify the convention for the vacuum, consider the shifted sequence $\varphi_{\mathrm{old}}(2k)=2k+1+2\nu$, $\varphi_{\mathrm{old}}(2k+1)=2k+2$. Setting $p=1+2\nu$, we obtain
\begin{equation}\label{eq:shifted-index}
\varphi_{\mathrm{old}}(n)=\varphi_p(n+1)\qquad(n\geq0),
\end{equation}
since $\varphi_p(2k+1)=2k+1+2\nu$ and $\varphi_p(2k+2)=2k+2$. Thus $\varphi_{\mathrm{old}}$ corresponds to shifting the parabose sequence by one index. In particular, $\varphi_{\mathrm{old}}(0)=1+2\nu$, which violates the vacuum condition $\varphi(0)=0$ in Eq.~\eqref{eq:weights} for $\nu\neq-1/2$. The only exception, $\nu=-1/2$, corresponds to $p=0$ and lies outside the parameter regime $p>0$ in Eq.~\eqref{eq:parabose}.

If we consider only the entries with $n\geq1$, positivity is equivalent to $\nu>-3/2$, since the most restrictive condition comes from $\varphi_{\mathrm{old}}(2)=3+2\nu$. This observation alone does not imply that $\varphi_{\mathrm{old}}$ defines an admissible ladder in the sense of Eq.~\eqref{eq:weights}. In Proposition~\ref{prop:paracoherent}, we use the \emph{unshifted} sequence $\varphi_p$ with $p=1+2\nu>0$, i.e., $\nu>-1/2$. Shifting the index changes the products $(w_n)$, which determine both $\KK$ and the stellar functions. Consequently, the results on the kernel and coherent rank for $\varphi_p$ do not automatically extend to a model defined by $\varphi_{\mathrm{old}}$.
\end{remark}

\subsection{Real \texorpdfstring{$q$}{q}-oscillators with entire kernels}\label{subsec:q}
For the two real $q$-deformations considered below, the ladder weights grow exponentially for $q>1$. The resulting growth order is zero and the collapse theorem in Section~\ref{sec:collapse} applies. For the Arik--Coon structure function~\cite{arik1976hilbert} with real $q>1$, we have
\begin{equation}\label{eq:AC}
\varphi_q(n)=[n]_q=\frac{q^n-1}{q-1},\qquad
w_n=[n]_q!=\frac{q^{n(n+1)/2}}{(q-1)^n}\prod_{j=1}^n(1-q^{-j}),
\end{equation}
where the finite product approaches a positive limit. Consequently, $\log w_n=\tfrac12n(n+1)\log q-n\log(q-1)+O(1)$ and $\rho_\Phi=0$. Conditions (A) and (B) hold, whereas (C) fails. For the Biedenharn--Macfarlane oscillator~\cite{biedenharn1989,macfarlane1989} with $q>0$, $q\neq1$ and $\bar q=\max\{q,q^{-1}\}$, we have $\varphi_q(n)=(\bar q^{\,n}-\bar q^{\,-n})/(\bar q-\bar q^{\,-1})$. The same argument gives $\rho_\Phi=0$ and condition (A). For the Arik--Coon oscillator with $0<q<1$, however, $\Phi_n^{1/n}\to(1-q)^{-1/2}$. Thus (E) fails and the entire-function representation no longer applies. We will discuss complex deformation parameters separately in terms of convergence of the corresponding series.

\begin{corollary}[Coherent vectors of infinite rank]\label{cor:qcoherent}
In both entire-regime $q$-families, $\ket\alpha_\Phi$ has infinite rank for every $\alpha\neq0$.
\end{corollary}
\begin{proof}
For $\alpha\ne0$, every coefficient $\alpha^n/\Phi_n$ in Eq.~\eqref{eq:coherent} is nonzero. Thus the coherent state has infinite support in the number basis. Since $\rho_\Phi=0<1$, it follows from Theorem~\ref{thm:collapse} that its stellar rank is infinite. Alternatively, we can apply Corollary~\ref{cor:nonintegerorder} directly to exclude finite coherent rank.
\end{proof}

An interesting consequence is that the coherent states of the Arik--Coon oscillator converge to the standard coherent states in the canonical limit, although their stellar rank changes from $\infty$ to $0$.

\begin{proposition}[Canonical limit with changing rank]\label{prop:qlimit}
Identify the Fock bases of the Arik--Coon models for $q>1$ and the canonical model. For fixed $\alpha$, the normalized coherent vectors converge in norm, hence in trace distance, to the canonical coherent vector as $q\downarrow1$, while for $\alpha\neq0$ their ranks are infinite for $q>1$ and zero at $q=1$.
\end{proposition}
\begin{proof}
We first consider the unnormalized expansion coefficients $a_n(q)=\alpha^n/\sqrt{[n]_q!}$. For each fixed $n$, $[n]_q!\to n!$. To establish convergence of the states, we use the inequality $[n]_q\ge n$ for $q\ge1$ to obtain
\begin{equation}\label{eq:canonical-limit}
 |a_n(q)-a_n(1)|^2\le 4\frac{|\alpha|^{2n}}{n!},\qquad
 \sum_{n\ge0}4\frac{|\alpha|^{2n}}{n!}=4e^{|\alpha|^2}.
\end{equation}
By the dominated convergence theorem, the coefficients converge in $\ell^2$. Their norms therefore converge to $e^{|\alpha|^2/2}$, and the convergence is preserved after normalization. This is consistent with Theorem~\ref{thm:closed}, which concerns a fixed stellar map. In the present case, the stellar map depends on $q$.
\end{proof}

\subsection{Generating functions for the basis and the coherent-state overlap}\label{sec:two}
As we have seen in deriving the overlap of two coherent states, the denominator in each term of the kernel is the square of that in the corresponding basis function. To make the resulting factor of two in the growth order explicit, we define
\begin{equation}\label{eq:generating-functions}
 H_\sigma(z)=\sum_{n\ge0}\frac{z^n}{w_n^\sigma},\qquad
 \sigma\in\{1/2,1\}.
\end{equation}
The Jackson-type series $H_1$ coincides with $\KK$. The series $H_{1/2}$ has the same denominators as the basis functions in the stellar representation. Its formal Fock coefficients are all equal to one and thus do not define a normalizable state for an infinite ladder.

\begin{lemma}[Factorial growth and radii]\label{lem:two}
For positive weights, the radius of $H_\sigma$ is
\begin{equation}\label{eq:generating-radius}
R_\sigma=(\liminf_{n\to\infty} w_n^{1/n})^\sigma.
\end{equation}
If (E) holds, its order is $\rho_\Phi/(2\sigma)$. In particular, for $\varphi(n)\sim C n^h$, $C,h>0$, the respective orders of $H_{1/2}$ and $H_1$ are $2/h$ and $1/h$.
\end{lemma}
\begin{proof}
By the Cauchy--Hadamard formula, the reciprocal of the radius of convergence is the upper limit of the $n$th roots of the coefficients,
\begin{equation}\label{eq:hadamard-radius}
 R_\sigma^{-1}=\limsup_n w_n^{-\sigma/n}
 =(\liminf_n w_n^{1/n})^{-\sigma}.
\end{equation}
This expression includes the cases of zero and infinite radius. Under (E), the radius is infinite, and we can apply Eq.~\eqref{eq:coefficientorder}. Since $\log w_n=2\log\Phi_n$, we obtain
\begin{equation}\label{eq:generating-order}
 \rho(H_\sigma)=\limsup_n\frac{n\log n}{\sigma\log w_n}
 =\frac{\rho_\Phi}{2\sigma}.
\end{equation}
For $\varphi(n)\sim Cn^h$, summing $\log\varphi(j)=\log C+h\log j+o(1)$ gives $\log w_n=n\log C+h\log(n!)+o(n)\sim hn\log n$. Thus the order is $1/(\sigma h)$, which gives the two stated values.

\end{proof}

\begin{proposition}[Bounds for the two real one-parameter models]
For Arik--Coon with $q>1$ set $(Q,r)=(q,q^{-1})$. For Biedenharn--Macfarlane with $q>0$, $q\ne1$, put $Q=\max(q,q^{-1})$ and $r=Q^{-2}$. For both models and every $n\ge1$, we have
\begin{equation}\label{eq:real-q-bounds}
 Q^{n-1}\le\varphi(n)=Q^{n-1}\frac{1-r^n}{1-r}\le\frac{Q^{n-1}}{1-r},
\quad
 w_n=Q^{n(n-1)/2}(1-r)^{-n}\prod_{j=1}^n(1-r^j).
\end{equation}
The product formula also holds at $n=0$ with the empty product equal to one. Both generating functions have order zero. At $q=1$ their orders are two and one, respectively. For Arik--Coon with $0<q<1$ the radii are $(1-q)^{-1/2}$ and $(1-q)^{-1}$, respectively, with divergence everywhere on each boundary circle.
\end{proposition}
\begin{proof}
Factoring out the larger exponential gives the stated expression for $\varphi(n)$. Since $0<r<1$, the factor $(1-r^n)/(1-r)$ lies between $1$ and $(1-r)^{-1}$. In the product over $j$, the total exponent of $Q$ is $\sum_{j=1}^n(j-1)=n(n-1)/2$. Taking logarithms, we obtain
\begin{equation}\label{eq:real-q-growth}
 \log w_n=\tfrac12 n(n-1)\log Q-n\log(1-r)
           +\sum_{j=1}^n\log(1-r^j).
\end{equation}
The last sum is bounded since $-\log(1-r^j)\sim r^j$. The positive quadratic term dominates $n\log n$, and Lemma~\ref{lem:two} therefore gives an infinite radius of convergence and growth order zero. At $q=1$, the weights reduce to $n$ and we can apply the same lemma with $h=1$.

For the Arik--Coon model with $0<q<1$, let $P_n=\prod_{j=1}^n(1-q^j)$. The same logarithmic estimate gives $P_n\to P_\infty>0$. Substituting $w_n=(1-q)^{-n}P_n$ into the radius formula yields $R_\sigma=(1-q)^{-\sigma}$. On $|z|=R_\sigma$, the term $|z|^n/w_n^\sigma=P_n^{-\sigma}$ approaches a positive constant, so the series diverges everywhere on the boundary.
\end{proof}

\begin{example}[The same $q$ on two different ladders]
For example, at $q=1/2$, the first few Arik--Coon weights are $1,3/2,7/4$ and the sequence approaches $2$. The radius of convergence of the kernel is two. For the symmetric deformation, the first few weights are $1,5/2,21/4$ and the sequence is invariant under replacing $q$ by $2$. Its kernel is entire and every nonvacuum coherent state has infinite rank. The behavior for $q<1$ therefore depends on the choice of the deformed oscillator.
\end{example}

\subsection{Several deformation parameters and a parity term}\label{sec:manyq}
We now consider the unified oscillator family studied by Burban~\cite{burbanUnified}, using the same vacuum normalization. To determine the radii of convergence and the growth orders, we first derive the positivity conditions in our notation. Let $x,y,C>0$ and $\nu\in\mathbb R$. In the usual parametrization, $x=q^\gamma$, $y=q^\alpha$ and $C=q^\beta$ with $q>0$. We define
\begin{align}
 D_n&=\sum_{j=0}^{n-1}x^{n-1-j}y^j,\qquad
 T_n=\sum_{j=0}^{n-1}x^{n-1-j}(-y)^j,\label{eq:family-sums}\\
 \varphi(n)&=C(D_n+2\nu T_n),\qquad \varphi(0)=0 .\label{eq:familyXY}
\end{align}
Summing the geometric series gives $D_n=(x^n-y^n)/(x-y)$ for $x\ne y$, $D_n=nx^{n-1}$ for equal parameters, and $T_n=(x^n-(-y)^n)/(x+y)$. These expressions satisfy
$\varphi(n+1)-x\varphi(n)=Cy^n(1+2\nu(-1)^n)$
by telescoping. For equal parameters, the defining sum gives the diagonal expression directly and avoids division by zero.

\begin{theorem}[Positive parameter region and growth]\label{thm:manyq}
All steps $\varphi(n)$ in \eqref{eq:familyXY} with $n\ge1$ are positive exactly when
\begin{equation}\label{eq:family-positive}
 1+2\nu>0,\qquad 1+2\nu\frac{x-y}{x+y}>0 .
\end{equation}
Within this region, write $M=\max(x,y)$. The following table gives both radii and, in the entire cases, both orders. Entries within each pair refer to $H_{1/2}$ and $H_1$, in that order.
\begin{center}
\begin{tabular}{@{}lll@{}}
\toprule
Parameters & Radii & Orders\\\midrule
$M>1$ & $\infty,\infty$ & $0,0$\\
$M=1$, $x=y$ & $\infty,\infty$ & $2,1$\\
$M=1$, $x\ne y$ & $\sqrt L,L$ & finite radii\\
$M<1$ & $0,0$ & no analytic germ\\
\bottomrule
\end{tabular}
\end{center}
In the third row $L$ is the geometric mean of the two limiting steps, given below.
\end{theorem}
\begin{proof}
\emph{Positivity of the weights.} Since $D_n>0$, we divide by $CD_n$ and set $u_n=T_n/D_n$. The first two terms give
\begin{equation}\label{eq:family-first-ratios}
 u_1=1,\qquad u_2=(x-y)/(x+y).
\end{equation}
This proves the necessity of both inequalities. For even $n$, the closed-form expressions give $u_n=u_2$ after cancellation. This also holds for equal parameters since $T_n=0$ in that case. For odd $n$, we have $T_n=(x^n+y^n)/(x+y)>0$, and applying the triangle inequality to the defining sum gives $T_n\le D_n$. Hence $0<u_n\le1$ at every odd index, implying $1+2\nu u_n\ge\min(1,1+2\nu)$. Combining this estimate with the value at even indices proves sufficiency. In particular, the ratio $\varphi(n)/D_n$ is bounded above and away from zero uniformly in $n$.

\emph{Growth of the weights.} The uniform comparison implies $\log w_n=\sum_{j=1}^n\log D_j+O(n)$. For $x\ne y$, set $r=\min(x,y)/M$. Then $D_j=M^{j-1}(1-r^j)/(1-r)$, with the last factor bounded above and away from zero. On the diagonal, $D_j=jM^{j-1}$. Summing the logarithms gives
\begin{equation}\label{eq:family-growth}
 \log w_n=\tfrac12 n(n-1)\log M+\mathbb{I}_{\{x=y\}}\log(n!)+O(n).
\end{equation}
For $M>1$ the quadratic term gives infinite radius and order zero. For $M<1$ it implies $w_n^{1/n}\to0$. On the diagonal at $M=1$, the asymptotic relation $\log w_n\sim n\log n$ gives orders two and one, respectively.

\emph{Finite radius of convergence.} For $M=1$ and $x\ne y$, the contribution of the $O(n)$ term affects the radius of convergence. Thus we need to determine the limiting values of the weights explicitly. Let $h=\min(x,y)<1$. Then $D_n\to(1-h)^{-1}$. For $x=1$, $T_n=(1-(-h)^n)/(1+h)$, so the even and odd subsequences of $\varphi(n)$ have the common limit $L_e=L_o=C[(1-h)^{-1}+2\nu/(1+h)]$. For $y=1$, $T_n=(h^n-(-1)^n)/(1+h)$, giving
\begin{equation}\label{eq:family-limits}
 L_e=C\big[(1-h)^{-1}-2\nu/(1+h)\big],\qquad
 L_o=C\big[(1-h)^{-1}+2\nu/(1+h)\big].
\end{equation}
By the uniform comparison with $D_n$, both limits are strictly positive. Since the even and odd indices each contribute asymptotically one half of the terms in the logarithm of the product, we obtain
\begin{equation}\label{eq:family-geometric-mean}
 \frac{\log w_n}{n}=\frac1n\sum_{j=1}^n\log\varphi(j)
 \longrightarrow \tfrac12(\log L_e+\log L_o).
\end{equation}
Exponentiating gives $w_n^{1/n}\to\sqrt{L_eL_o}=L$, which also includes the case of $L_e=L_o$. The two radii now follow from Lemma~\ref{lem:two}.
\end{proof}

\begin{example}[Reciprocal parameters and the $(q,\nu)$ ladder]
As an application, we set $x=q$, $y=q^{-1}$ and $C=1$. In this case,
\begin{equation}\label{eq:reciprocal-weights}
 \varphi(n)=\frac{q^n-q^{-n}}{q-q^{-1}}
       +2\nu\frac{q^n-(-1)^n q^{-n}}{q+q^{-1}} .
\end{equation}
Here the quotient at $q=1$ is understood by continuity. For $q>1$, the only restriction is $\nu>-1/2$. For $0<q<1$, there is an additional upper bound $\nu<(1+q^2)/(2(1-q^2))$. In both regimes, $M>1$, so the two series are entire of order zero. By Theorem~\ref{thm:collapse}, all nonvacuum coherent states have infinite stellar rank. At $q=1$ the weights reduce to the weights $n+\nu(1-(-1)^n)$, which correspond to the parabose parameter $p=1+2\nu$. Interestingly, for $q=1/2$ and $\nu=5/6$, the second weight vanishes. Replacing the weights by their absolute values does not resolve this singularity at the boundary.
\end{example}

\begin{example}[A repeated root and a finite disk]
For example, setting $x=y=2$, $C=1$ and $\nu=0$ gives $w_n=2^{n(n-1)/2}n!$. The growth order is zero even in the presence of the factorial. As an example with a finite radius of convergence, let $x=1/2$, $y=1$, $C=1$ and $\nu=1/2$. The limiting weights are $4/3$ and $8/3$, giving a radius of convergence $4\sqrt2/3$ for the kernel. Since this series defines a function on a finite disk, the order of an entire function does not apply.
\end{example}

\subsection{Complex parameters and vanishing steps}
For a complex deformation parameter $q$, the algebraic weights need no longer be positive. We thus restrict our analysis to the absolute convergence of the two scalar series without assuming that the complex ladder defines a positive Hilbert space representation. For either of the sequences
\begin{equation}\label{eq:complex-weights}
 A_j=\frac{1-q^j}{1-q},\qquad
 B_j=\frac{q^j-q^{-j}}{q-q^{-1}},
\end{equation}
we denote by $v_n$ the product of the first $n$ absolute values and set $v_0=1$. As long as the weights are nonzero, the moduli of the coefficients of the two series are $v_n^{-\sigma}$, independently of the choice of square roots.

\begin{proposition}[Absolute convergence for complex parameters]
For $|q|>1$ both sequences give entire series of order zero for either exponent $\sigma$. For $0<|q|<1$ the $B$ series still have order zero, while the $A$ series have radius $|1-q|^{-\sigma}$. For $|q|=1$ with $q$ not a root of unity neither sequence gives an entire series.
\end{proposition}
\begin{proof}
We first consider $|q|>1$. In this case, the absolute values of the two numerators are $|q|^j|1-q^{-j}|$ and $|q|^j|1-q^{-2j}|$. Since for sufficiently small $z$ we have $|\log|1-z||=O(|z|)$, the logarithmic corrections are absolutely summable. The constant denominators contribute only $O(n)$ to the logarithm of the product. Hence
\begin{equation}\label{eq:complex-growth}
 \log v_n=\sum_{j=1}^n j\log|q|+O(n)=\tfrac12n^2\log|q|+O(n).
\end{equation}
The root test and the coefficient formula imply an infinite radius of convergence and growth order zero.

Inside the unit circle, replacing $q$ by $1/q$ leaves $B_j$ invariant. For $A_j$, we have $v_n=|1-q|^{-n}\prod_{j=1}^n|1-q^j|$. By the same logarithmic estimate, the product of the moduli converges to a positive constant. Taking $n$th roots gives the stated radius of convergence.

Finally, on the unit circle and away from roots of unity, the two numerators have modulus at most two and the denominators are fixed and nonzero. Consequently, $v_n\le C^n$ for some finite $C$. This gives an upper bound of $C^\sigma$ on the radius of convergence without requiring a lower bound on the product.
\end{proof}

\begin{example}[Vanishing weights at roots of unity]
For a primitive $m$th root of unity with $m>2$, the first zero of $A_j$ occurs at $j=m$, whereas that of $B_j$ occurs at $j=m/\gcd(m,2)$. For example, at $q=i$, the corresponding indices are four and two, respectively. At the first vanishing weight the reciprocal factorial is undefined. To obtain a finite polynomial, we would have to truncate the ladder separately before this index. At $q=-1$, differentiation gives the removable limit $(-1)^{j-1}j$ for the symmetric quotient. Taking the absolute values reproduces the canonical factorial, although the original signs preclude a positive ladder.
\end{example}
\subsection{Summary for selected entire models}\label{sec:modeltable}
In Table~\ref{tab:eabc}, we compared the growth conditions for different generalized bosons. We now summarize their coherent ranks for nonzero amplitudes. The first column specifies each model in terms of either its structure function $\varphi(n)$ or its kernel $\KK(t)$. In the latter case the weights are given by $\varphi(n)=c_{n-1}/c_n$.
\begin{center}\small\setlength{\tabcolsep}{4pt}
\begin{tabular}{@{}lllll@{}}
\toprule
Input & Model & $\rho_\Phi$ & Rank ($\alpha\neq0$) & Status\\
\midrule
weights & $\varphi(n)=\kappa n$ & $2$ & $0$ & proved\\
kernel & $\KK=Pe^{qt}$ (Thm.~\ref{thm:ordertwo}, Examples~\ref{ex:rankone}, \ref{ex:ranktwo}) & $2$ & $m=\deg P$ & proved\\
kernel & $\KK=e^{at+bt^2}$, $a,b>0$ & $4$ & $0$ & Prop.~\ref{prop:quadgrowth}\\
weights & $\varphi(n)=n^s$, $s>0$, $s\neq1$ & $2/s$ & $\infty$ & Le Roy \cite{rosas2025zeros,kabluchko2026leroy}\\
weights & parabose $\varphi_p$, $p\neq1$ & $2$ & $\infty$ & Kummer \cite{dlmf1309}\\
weights & Arik--Coon, BM ($q>1$) & $0$ & $\infty$ & proved\\
\bottomrule
\end{tabular}
\end{center}

\section{Transformations of generalized bosonic states}\label{sec:ops}
For standard bosons, applying a displacement operator translates the stellar zeros and preserves the norm of the state. In extending this operation to generalized bosons, we need to distinguish three properties of a transformation. We first consider whether the transformation preserves the number of stellar zeros, including their multiplicities. We then examine whether the transformed function represents a normalizable state and whether the transformation can be implemented by a unitary operator on the whole Hilbert space. As we will see below, these properties are distinct even for simple choices of the ladder weights.

\subsection{Differentiation and generalized displacement}\label{sec:diffmap}
To study translations of the stellar function, we introduce the ordinary differentiation operator $J$ acting on polynomials in $\HH$. In the basis $e_n=z^n/\Phi_n$, we have
\begin{equation}\label{eq:ordinary-derivative}
 Je_n=\frac{n}{\lambda_n}e_{n-1}\ (n\ge1),\qquad
 J^*e_n=\frac{n+1}{\lambda_{n+1}}e_{n+1},\qquad
 [J,b^\dagger]e_n=e_n ,
\end{equation}
where $Je_0=0$. Here and in the following, we identify the ladder operators with their analytic representations. Although the commutator of $J$ with multiplication by the complex variable gives the identity, its adjoint generally differs from the creation operator.

\begin{proposition}[A commutator criterion]\label{prop:comm}
The identity $[J^*,b^\dagger]=0$ on polynomials holds exactly when $\varphi(n)=\kappa n$ for some $\kappa>0$.
\end{proposition}
\begin{proof}
Both operators increase the occupation number by one. For $J^*b^\dagger e_n$, the first step contributes $\lambda_{n+1}$ and the second contributes $(n+2)/\lambda_{n+2}$. The reverse ordering gives factors of $(n+1)/\lambda_{n+1}$ and $\lambda_{n+2}$, respectively. Subtracting the two terms yields
\begin{equation}\label{eq:adjoint-commutator}
 [J^*,b^\dagger]e_n=
 \left((n+2)\frac{\lambda_{n+1}}{\lambda_{n+2}}
       -(n+1)\frac{\lambda_{n+2}}{\lambda_{n+1}}\right)e_{n+2}.
\end{equation}
Multiplying by the positive denominator $\lambda_{n+1}\lambda_{n+2}$, we find that the commutator vanishes if and only if $(n+2)\varphi(n+1)=(n+1)\varphi(n+2)$. Thus the consecutive values of $\varphi(j)/j$ coincide for all $j\ge1$ and are equal to $\kappa=\varphi(1)$. Conversely, substituting these weights gives zero on every basis vector and hence on every polynomial.
\end{proof}

\begin{example}[A unitary without the commutator identity]\label{ex:unitary}
Consider $\varphi(n)=n^2$. In this case, $J$ extends to a backward shift of norm one on $\HH$. Hereafter $J$ denotes this extension. On the basis vectors we have $[J^*,b^\dagger]e_n=-e_{n+2}$. The bounded operator $X=\beta J^*-\overline\beta J$ satisfies \mbox{$X^*=-X$}. Consequently, its exponential converges in the operator norm and satisfies
$(e^X)^*e^X=e^{-X}e^X=I$. This example shows that the unitarity of the exponential alone is insufficient to derive the commutator identity in Proposition~\ref{prop:comm}. For a generalized displacement, one also needs to specify the transformation of the ladder operators under conjugation.
\end{example}

\begin{proposition}[Weighted translations on their maximal domains]\label{prop:W}
Assume (E). For $g$ a polynomial and $c\in\CC$, set
\begin{equation}\label{eq:weighted-translation}
 (W_{g,c}f)(z)=e^{g(z)}f(z-c),\qquad
 \Dom(W_{g,c})=\{ f\in\HH : W_{g,c}f\in\HH\}.
\end{equation}
The map is closed and injective. It preserves the zero count with multiplicities for every nonzero input in its domain. Its inverse on its range sends $h$ to $e^{-g(z+c)}h(z+c)$.
\end{proposition}
\begin{proof}
Suppose that $f_j\to f$ and $W_{g,c}f_j\to h$ in norm. Applying the point evaluation bound at $z-c$ to the first sequence and at $z$ to the second gives, for each $z$,
\begin{equation}\label{eq:translation-closed}
 h(z)=\lim_j(W_{g,c}f_j)(z)=e^{g(z)}\lim_j f_j(z-c)=e^{g(z)}f(z-c).
\end{equation}
Since $h\in\HH$, it follows from the definition of the maximal domain that $f$ belongs to this domain and its image is $h$. Thus the operator is closed.

Evaluating the same expression at $z+c$ gives $f(z)=e^{-g(z+c)}h(z+c)$, which proves injectivity and gives the inverse on the range. To determine the multiplicity of a translated zero, suppose that $f(z)=(z-\zeta)^k h_0(z)$ locally with $h_0(\zeta)\ne0$. We then have
\begin{equation}\label{eq:translation-multiplicity}
 (W_{g,c}f)(z)=(z-\zeta-c)^k e^{g(z)}h_0(z-c).
\end{equation}
Since the last two factors are nonzero at $\zeta+c$, the multiplicity of the translated zero is precisely $k$. Applying the inverse formula shows that all zeros of the output arise in this way.
\end{proof}

\begin{example}[Normalizability of the transformed vacuum]
Consider $\varphi(n)=n^3$ and $g(z)=z$. Even for $c=0$, the image of the vacuum $W_{g,0}1=e^z$ has infinite squared norm $\sum_{n\ge0} n!$. More generally, for any nonconstant polynomial $g$, no nonzero state of finite rank belongs to the domain of this weighted translation. Indeed, by Theorem~\ref{thm:collapse}, the input is a polynomial. Multiplying the translated polynomial by $e^g$ gives a nonpolynomial entire function with finitely many zeros, which would contradict the same theorem if the function were normalizable.
\end{example}

\begin{corollary}[Creation factors under translation]
On polynomials, write $T_c f(z)=f(z-c)$. Then
\begin{equation}\label{eq:polynomial-translation}
 T_c=\sum_{k\ge0}\frac{(-c)^k J^k}{k!},\qquad
 T_c b^\dagger T_{-c}=b^\dagger-cI.
\end{equation}
Thus, for a polynomial input, we can express the action of $b^\dagger-\zeta I$ algebraically in terms of a translation, a multiplication and the inverse translation. The identity does not require the existence of a bounded extension of $T_c$.
\end{corollary}
\begin{proof}
Since $J$ is the ordinary derivative, $J^kf=0$ for $k>\deg f$ whenever the polynomial is nonzero. Expanding about $z$, we therefore obtain $f(z-c)$ as a finite Taylor series. To determine the sign of the shift, we apply the three operators successively from right to left,
\begin{equation}\label{eq:translation-order}
 f(z)\ \xrightarrow{T_{-c}}\ f(z+c)\
 \xrightarrow{b^\dagger}\ zf(z+c)\
 \xrightarrow{T_c}\ (z-c)f(z).
\end{equation}
The same calculation holds pointwise for a more general input provided that all intermediate states belong to the corresponding operator domains.
\end{proof}

\subsection{Ordering of translation and multiplication}
In deriving a displacement operator, the order of translation and multiplication is important since the exponential of a sum of two operators generally differs from the product of their exponentials. For an entire function $f$ and a polynomial $G$, consider the following evolution equation,
\begin{equation}\label{eq:transport-equation}
 \partial_t u=-c\partial_z u+G(z)u,\qquad u(0,z)=f(z).
\end{equation}
We seek solutions that are continuously differentiable in real time and holomorphic in $z$, with continuous first derivatives. For fixed $t,z$, we consider the characteristic $s\mapsto(s,z-c(t-s))$. The total derivative of $u$ along this line equals $G(z-c(t-s))u$. Integrating the scalar equation gives the unique classical solution
\begin{equation}\label{eq:transport-solution}
 u(t,z)=\exp\left(\int_0^t G(z-cs)\,ds\right) f(z-ct).
\end{equation}
The above expression determines the pointwise evolution. Establishing a norm-continuous group on $\HH$ requires additional estimates.

\begin{example}[Linear and quadratic generators]
For $G(z)=\beta z$ and $c=\overline\beta$, the exponent at time one reduces to $\beta z-|\beta|^2/2$, which reproduces the usual displacement factor for standard bosons. For $G(z)=\gamma z^2$, the exponent is $\gamma(z^2-cz+c^2/3)$. In this case, omitting the integration along the characteristic changes both the linear term and the constant term. Whenever the two resulting functions are admissible, their zeros are translated by the same amount.
\end{example}

\subsection{Conditional transformations of mixed states}\label{sec:mixmap}
We next consider how a rank-preserving transformation on pure states acts on an ensemble. For a density operator $\sigma$, we define the ensemble rank as
\begin{equation}\label{eq:ensemble-rank}
 R(\sigma)=\inf_{\sigma=\sum_i p_i\ket{\psi_i}\bra{\psi_i}}
                \sup_{i:p_i>0}\rank(\psi_i),
\end{equation}
where we consider countable ensembles of normalized states and require convergence in the trace norm. For a pure state, this definition agrees with the stellar rank since every component with positive probability is supported on the same ray.

\begin{proposition}[Reversible filters]\label{prop:filter}
Let $T$ be bounded with bounded inverse and preserve the rank of every nonzero pure vector. Then
\begin{equation}\label{eq:filter-invariance}
 R\left(\frac{T\sigma T^*}{\Tr(T\sigma T^*)}\right)=R(\sigma).
\end{equation}
\end{proposition}
\begin{proof}
Consider an arbitrary ensemble decomposition of $\sigma$ and let $Z=\Tr(T\sigma T^*)$. Since the filter is bounded, multiplication by $T$ and $T^*$ preserves trace-norm convergence. We can therefore evaluate the trace term by term to obtain
\begin{equation}\label{eq:filter-trace}
 Z=\sum_i p_i\norm{T\psi_i}^2,\qquad
 \norm{T^{-1}}^{-2}\le Z\le\norm T^2,
\end{equation}
where we have used $1\le\norm{T^{-1}}\norm{T\psi_i}$ for the lower bound. Thus every output vector can be normalized. We define the new states and probabilities by
\begin{equation}\label{eq:filtered-ensemble}
 \chi_i=\frac{T\psi_i}{\norm{T\psi_i}},\qquad
 q_i=\frac{p_i\norm{T\psi_i}^2}{Z}.
\end{equation}
We then have $\sum_iq_i=1$ and $\sum_iq_i\ket{\chi_i}\bra{\chi_i}=T\sigma T^*/Z$. The positive probabilities correspond to precisely the same indices as in the original ensemble, and $\rank(\chi_i)=\rank(\psi_i)$. Taking the infimum over all input ensembles, we conclude that the ensemble rank of the output is bounded above by $R(\sigma)$.

Conversely, any nonzero vector can be expressed as $T\psi$. Hence $T^{-1}$ also preserves the stellar rank of pure states. Applying the inverse filter to the output gives $\sigma/Z$ before normalization and $\sigma$ after normalization. The same argument applied to the inverse filter gives the opposite inequality and proves the desired equality.
\end{proof}

\begin{example}[Normalization of a filtered state]
In the regime of Theorem~\ref{thm:collapse}, consider a filter satisfying $T\ket0=\ket0$ and $T\ket1=2\ket1$, and let $T$ act as the identity on all higher levels. Since the filter preserves the Fock support, it preserves the stellar rank. For an equal mixture of the vacuum and the first excited state, the probabilities after filtering and normalization are $1/5$ and $4/5$, respectively. Both density operators have ensemble rank one. The above decompositions give the upper bound, and an ensemble containing only vacuum states cannot have nonzero population in the first excited level. In comparison, the similarity transformation $T\sigma T^{-1}$ would leave both probabilities unchanged.
\end{example}

\begin{corollary}[From a pure witness to a mixed-state bound]
For $f$ and $\eta_R$ as in Proposition~\ref{prop:witness}, if $R(\sigma)\le m$ then
\begin{equation}\label{eq:mixed-witness}
 \langle f,\sigma f\rangle\le 1-\eta_R^2(1-\eta_R^2/4).
\end{equation}
\end{corollary}
\begin{proof}
The supremum of the ranks in an ensemble is a nonnegative integer or infinity. If this supremum were larger than $m$ for every ensemble, its infimum would be at least $m+1$. Thus there exists a decomposition in which all states with positive probability have rank at most $m$. Proposition~\ref{prop:witness} and Eq.~\eqref{eq:trace} give
\begin{equation}\label{eq:pure-fidelity}
 |\langle f,\psi_i\rangle|^2=1-D(f,\psi_i)^2
 \le1-\eta_R^2(1-\eta_R^2/4).
\end{equation}
Multiplying by $p_i$ and summing over the ensemble gives $\langle f,\sigma f\rangle$ on the left-hand side and leaves the right-hand side unchanged. The bound also holds in the trace-norm closure since $|\langle f,(\sigma-\tau)f\rangle|\le\norm{\sigma-\tau}_1$.
\end{proof}

\subsection{Quadratic commutators and squeezing}\label{sec:operators}
For standard bosons, we can generate any pure state of rank zero from the vacuum by displacement and squeezing. In particular, the generators of squeezing satisfy a closed set of quadratic commutation relations. We now determine which generalized bosons satisfy the same relations and compare the resulting family with the coherent-state classification in Section~\ref{sec:coherent}. On $\DD$ we have $bg(N)=g(N+1)b$ and $b^\dagger g(N)=g(N-1)b^\dagger$. We may assign any value to $g(-1)$, since the range of $b^\dagger$ is orthogonal to the vacuum.
\begin{theorem}[Parity-affine quadratic closure]\label{thm:quadratic}
For the positive ladder representation \eqref{eq:weights}--\eqref{eq:ladder} and $\kappa>0$, the identities
\begin{equation}\label{eq:Bogo}
[b^2,b^\dagger]=2\kappa b,\qquad[(b^\dagger)^2,b]=-2\kappa b^\dagger
\end{equation}
hold on $\DD$ if and only if, for some $\eta>0$, $\varphi(2j)=2\kappa j$ and $\varphi(2j+1)=2\kappa j+\eta$ for all $j\geq0$.
\end{theorem}
\begin{proof}
To prove necessity, we evaluate the second commutator on $\ket n$. Both terms are proportional to $\ket{n+1}$, with the annihilation operator acting at different occupation numbers. More explicitly, we have
\begin{equation}\label{eq:quadratic-products}
 \begin{aligned}
 (b^\dagger)^2 b\ket n&=\varphi(n)\lambda_{n+1}\ket{n+1},\\
 b(b^\dagger)^2\ket n&=\varphi(n+2)\lambda_{n+1}\ket{n+1}.
 \end{aligned}
\end{equation}
The first expression is also valid for the vacuum since $\varphi(0)=0$. Subtracting and canceling the common factor $\lambda_{n+1}>0$ gives
\begin{equation}\label{eq:parity-recurrence}
 \varphi(n+2)=\varphi(n)+2\kappa .
\end{equation}
Since this recurrence relation connects levels differing by two, we can solve it independently for even and odd occupation numbers. The vacuum condition fixes the even subsequence, and $\varphi(1)=\eta$ fixes the odd subsequence. Iterating the recurrence $j$ times gives the stated expressions.

Conversely, these two expressions satisfy the recurrence relation and hence the second commutator identity. To verify the first identity, for $n\ge1$ we have
\begin{equation}\label{eq:lowering-commutator}
 [b^2,b^\dagger]\ket n
 =[\varphi(n+1)-\varphi(n-1)]\lambda_n\ket{n-1}
 =2\kappa b\ket n .
\end{equation}
Both sides annihilate the vacuum. By linearity, the two commutator identities hold on $\DD$.
\end{proof}
To identify the corresponding Lie algebra, we define $K_+=(b^\dagger)^2/(2\kappa)$, $K_-=b^2/(2\kappa)$ and $K_0=(bb^\dagger+b^\dagger b)/(4\kappa)$. For either parity, $\varphi(n+1)+\varphi(n)=2\kappa n+\eta$, which gives $K_0=N/2+\eta/(4\kappa)$. Since $K_\pm$ change the occupation number by two, we have $[K_0,K_\pm]=\pm K_\pm$. The product rule for commutators and Eq.~\eqref{eq:Bogo} give
\begin{equation}\label{eq:quadratic-commutator}
 [b^2,(b^\dagger)^2]=[b^2,b^\dagger]b^\dagger+b^\dagger[b^2,b^\dagger]
 =2\kappa(bb^\dagger+b^\dagger b),
\end{equation}
and hence $[K_-,K_+]=2K_0$ on $\DD$.

For $\eta=\kappa$, we recover the scaled canonical ladder, whereas $\kappa=1$ and $\eta=p$ give the parabose structure function in Eq.~\eqref{eq:parabose}. Combining this result with Proposition~\ref{prop:paracoherent}, we see that parabosons with $p\neq1$ satisfy the quadratic $\mathfrak{su}(1,1)$ commutation relations, although their nonvacuum annihilation eigenstates have infinite stellar rank. Our classification concerns the unweighted commutation relations in Eq.~\eqref{eq:Bogo} on $\DD$. Squeezing of parabosons has been studied in Ref.~\cite{yang2002parabose}.

\begin{example}[A noncanonical closed quadratic algebra]
For $p=3$ and $\kappa=1$, the weights are $3,2,5,4,7,6,\ldots$. Since $[b,b^\dagger]\ket n=(1+2(-1)^n)\ket n$, the commutator is not proportional to the identity. Nevertheless, $\varphi(n+2)-\varphi(n)=2$ and the relations in Eq.~\eqref{eq:Bogo} hold. More generally, for any $p>0$, the even and odd subspaces are invariant under all three quadratic generators. The lowest eigenvalues of $K_0$ in the two subspaces are $p/4$ and $p/4+1/2$, respectively, since $b^2$ annihilates both $\ket0$ and $\ket1$. This example illustrates why commutation relations involving transitions by two levels alone cannot distinguish standard bosons from all parity-dependent deformations.
\end{example}

\begin{lemma}[Infinitesimal squeezing test]
Set $X=(b^2-(b^\dagger)^2)/(2\kappa)$ on $\DD$. The equalities $[X,b]=b^\dagger$ and $[X,b^\dagger]=b$ on this core hold exactly for the parity-affine family of Theorem~\ref{thm:quadratic}.
\end{lemma}
\begin{proof}
Using the fact that each operator commutes with its own square, we have
\begin{equation}\label{eq:squeezing-commutators}
 [X,b]=-\frac{[(b^\dagger)^2,b]}{2\kappa},\qquad
 [X,b^\dagger]=\frac{[b^2,b^\dagger]}{2\kappa}.
\end{equation}
These two relations are equivalent to Eq.~\eqref{eq:Bogo}, and the result follows in both directions from Theorem~\ref{thm:quadratic}. Commuting successively with $X$, we recover $b$ after an even number of commutators and $b^\dagger$ after an odd number. Collecting the even and odd powers in the formal series gives $b\cosh t+b^\dagger\sinh t$. This is an identity of formal power series on $\DD$. We make no assertion here about the exponentiation of the unbounded generator or the invariance of its domain.
\end{proof}

\subsection{Displacing the vacuum and translating the ladder}\label{sec:rigidmap}
Given a normalized coherent state, we can always construct a unitary operator mapping the vacuum to this state by extending each vector to an orthonormal basis. For standard bosons, the displacement operator also translates the annihilation operator. We now show that requiring the latter identity on the full operator domain imposes a strong constraint on the generalized boson.

\begin{proposition}[Rigid translations of the ladder]
Suppose $U$ is unitary, $U\Dom(b)=\Dom(b)$ and $U^\dagger bU=b+\alpha I$ for $\alpha\ne0$. Then $\varphi(n)=n\varphi(1)$ for all $n$.
\end{proposition}
\begin{proof}
Let $v=U\ket0$. The domain assumption and the translation identity imply $bv=\alpha v$. In the Fock basis, this becomes
\begin{equation}\label{eq:displaced-vacuum}
 \lambda_{n+1}v_{n+1}=\alpha v_n,\qquad
 v_n=\frac{\alpha^n}{\Phi_n}v_0 .
\end{equation}
If $v_0=0$, the recurrence would give the zero vector, contradicting unitarity. Since $\alpha\ne0$, every Fock coefficient of the displaced vacuum is nonzero.

Before evaluating the commutator, we verify that both products are well defined on the displaced vacuum. Taking adjoints, we have $U^\dagger b^\dagger U=b^\dagger+\overline\alpha I$ with $U\Dom(b^\dagger)=\Dom(b^\dagger)$. In particular, $U\DD$ is contained in both domains. Furthermore,
\begin{equation}\label{eq:displaced-domains}
 b^\dagger v=U(b^\dagger+\overline\alpha I)\ket0\in U\DD,\qquad
 bv=U(b+\alpha I)\ket0\in U\DD .
\end{equation}
Thus $bb^\dagger v$ and $b^\dagger bv$ are both well defined. Conjugating the two products by $U$, we see that the scalar shifts cancel in the commutator,
\begin{equation}\label{eq:displaced-commutator}
 [b,b^\dagger]v=U[b+\alpha I,b^\dagger+\overline\alpha I]\ket0
 =U[b,b^\dagger]\ket0=\varphi(1)v .
\end{equation}
On the other hand, $bb^\dagger$ and $b^\dagger b$ are diagonal in the number basis. Equating the corresponding expansion coefficients gives
\begin{equation}\label{eq:weight-difference}
  \big(\varphi(n+1)-\varphi(n)\big)v_n=\varphi(1)v_n .
\end{equation}
Since the displaced vacuum has full support, we can cancel $v_n$ at every level. Summing the resulting constant differences from $0$ to $n-1$ gives $\varphi(n)-\varphi(0)=n\varphi(1)$, completing the proof.
\end{proof}
The restriction on the ladder follows from the exact translation of the operator. Specifying only the action of a unitary on the vacuum leaves the choice of ladder unrestricted.

\section{Multimode generalized bosons and stellar zeros}\label{sec:multi}
\subsection{Independent ladders}
On the finite span of the multimode number states, creation and annihilation operators acting on different modes commute, as in Ref.~\cite{kuo2022generalized}. For $l$ independent modes, each satisfying condition (E), we use the multi-index notation $\vec n=(n_1,\ldots,n_l)$, $\Phi_{\vec n}=\prod_j\Phi^{(j)}_{n_j}$ and $\vec z^{\vec n}=\prod_j z_j^{n_j}$. For standard bosons, we recover the holomorphic representation used in Ref.~\cite{chabaud2022holomorphic}.

\begin{proposition}[Tensor realization and reconstruction]\label{prop:tensormap}
The map
\begin{equation}\label{eq:tensor-stellar}
 \psi\longmapsto F(\vec z)=\sum_{\vec n}\psi_{\vec n}
      \frac{\vec z^{\vec n}}{\Phi_{\vec n}}
\end{equation}
is an isometry onto the space of entire functions satisfying $\sum_{\vec n}|c_{\vec n}|^2\Phi_{\vec n}^2<\infty$. The reproducing kernel and the reconstruction formula are given by
\begin{equation}\label{eq:tensor-kernel}
 K_{\vec w}(\vec z)=\prod_{j=1}^l\mathcal K_j(z_j\overline w_j),
 \qquad
 \psi_{\vec n}=\frac{\Phi_{\vec n}}{\prod_j n_j!}
   \partial^{\vec n} F(0).
\end{equation}
\end{proposition}
\begin{proof}
On the polydisk $|z_j|\le R_j$, we apply the Cauchy--Schwarz inequality to a finite set $S$ of multi-indices in the tail of the expansion to obtain
\begin{equation}\label{eq:polydisk-bound}
 \left|\sum_{\vec n\in S}\psi_{\vec n}\frac{\vec z^{\vec n}}{\Phi_{\vec n}}\right|
 \le\left(\sum_{\vec n\in S}|\psi_{\vec n}|^2\right)^{1/2}
 \left(\prod_{j=1}^l\mathcal K_j(R_j^2)\right)^{1/2}.
\end{equation}
To obtain the product in this bound, we extend the sum of the squared moduli of the basis functions to all multi-indices and perform the summation independently for each mode. The product is finite by (E), whereas the first factor approaches zero as the rectangle of retained indices increases. Thus the rectangular partial sums converge locally uniformly and the resulting function is entire.

Substituting $c_{\vec n}=\psi_{\vec n}/\Phi_{\vec n}$ into the coefficient norm gives $\sum|c_{\vec n}|^2\Phi_{\vec n}^2=\sum|\psi_{\vec n}|^2$. This proves the isometry. Conversely, given an entire function of finite coefficient norm, we can invert the relation between the coefficients to recover a state in the Fock space. Separating the indices as above gives the reproducing kernel
\begin{equation}\label{eq:product-kernel}
 \sum_{\vec n}\frac{\vec z^{\vec n}\overline{\vec w}^{\,\vec n}}{\Phi_{\vec n}^2}
 =\prod_{j=1}^l\sum_{n\ge0}\frac{(z_j\overline w_j)^n}{(\Phi_n^{(j)})^2}.
\end{equation}
The absolute convergence follows by applying the preceding estimate at both points. Finally, the derivative $\partial^{\vec n}F(0)$ selects the corresponding monomial and multiplies its coefficient by $\prod_j n_j!$, giving the reconstruction formula.
\end{proof}

\subsection{Products, entanglement and affine slices}\label{sec:slicesmap}
To illustrate the difference between the single-mode and multimode cases, consider a two-mode pure state with expansion coefficients $\psi_{jk}$. The corresponding stellar function is given by
\begin{equation}\label{eq:two-mode-stellar}
 F(z_1,z_2)=\sum_{j,k\ge0}\frac{\psi_{jk}z_1^jz_2^k}{\Phi_j^{(1)}\Phi_k^{(2)}}.
\end{equation}
By the Cauchy--Schwarz inequality, the modulus of this function is bounded by the norm of the state multiplied by
$\big(\mathcal K_1(|z_1|^2)\mathcal K_2(|z_2|^2)\big)^{1/2}$, where the subscripts label the kernels of the two modes. Applying the same estimate to the tails gives local uniform convergence. For a product state, the stellar function factorizes into two single-mode functions. Consequently, a single zero of either factor gives a complex line of zeros of the two-mode function.

A similar situation arises for an entangled state with only one excitation. For two standard bosonic modes, the state $(\ket{1,0}+\ket{0,1})/\sqrt2$ has stellar function $(z_1+z_2)/\sqrt2$, which vanishes on the line $z_1+z_2=0$. Restricting the function to $(z_1,z_2)=(t,0)$ gives one simple zero. On $(t,1-t)$, the function has no zeros, whereas on $(t,-t)$ it vanishes identically. Thus counting points in the full zero set or counting zeros on an arbitrary affine line does not by itself give a multimode generalization of the single-mode rank. Additional geometric information is required.

\begin{example}[A product with a finite slice count]
Consider $F(z_1,z_2)=f(z_1)g(z_2)$, where $f$ and $g$ have $m$ and $n$ zeros, respectively. Restricting the product to an affine line $(a+bt,c+dt)$ with $bd\ne0$, each zero of $f$ and each zero of $g$ gives a root in $t$ with the same multiplicity. Since multiplicities add for coincident roots, the total count is $m+n$. For a line parallel to one of the coordinate axes, one of the factors can become constant or the entire line can lie in the zero set. For example, the restriction of $F=z_1^2(z_2-1)$ to $(t,t+1)$ gives $t^3$, whereas the restriction to $(t,0)$ gives $-t^2$.
\end{example}

\begin{example}[An entangled two-level vector]
For two standard bosonic modes, consider the state $(\ket{0,0}+\lambda\ket{1,1})/\sqrt{1+|\lambda|^2}$ with $\lambda\ne0$. Its stellar function is proportional to $1+\lambda z_1z_2$. Along $(t,t)$, the restricted polynomial has two roots, whereas along $(t,0)$ it has none. More generally, for a polynomial of total degree $k$ with highest homogeneous part $P_k$, the coefficient of the highest possible power along $\vec a+t\vec b$ is $P_k(\vec b)$. Thus any direction satisfying $P_k(\vec b)\ne0$ gives exactly $k$ roots counted with multiplicity. This argument relies on the finite degree of a polynomial and does not define a degree for an arbitrary entire function.
\end{example}

\section{Conclusions}\label{sec:discussion}
In this paper, we have studied the stellar rank of generalized bosons by modifying the local commutation relation of a single bosonic mode. In the case of standard bosons, all coherent states have zero stellar rank. As illustrated by the example of photon pairs, even within the same optical system, changing the elementary excitation can lead to coherent states of infinite stellar rank. The normalization of the annihilation eigenstates provides a direct way of studying this dependence. Once we fix the ladder, varying the nonzero coherent amplitude only rescales the positions of the zeros. For a general state, removing the zeros also requires that the successive quotients remain normalizable, as illustrated by the example following Corollary~\ref{cor:creation}.

Using the relation between the coherent rank and the zeros of $\KK$, we have characterized the ladders with finite coherent rank under a finite growth order assumption. In particular, $\rho_\Phi$ must be a positive even integer. For zero coherent rank, we recover the canonical ladder up to a scaling at order two, whereas at order four we obtain a two-parameter family of quadratic-exponential kernels. Given $P$ and $Q$ with $\deg Q=d$, our recurrence determines the Taylor coefficients of the normalized kernel one at a time. If they are all strictly positive, the ratios of successive coefficients uniquely determine the ladder. Example~\ref{ex:paired} shows that strict positivity alone does not imply (A).

For the noncanonical power-law models, including those of even order $2d$, the noncanonical parabose models and the two real $q>1$ families, the coherent rank is infinite at every nonzero amplitude despite some of their algebraic similarities to standard bosons. On the other hand, Theorem~\ref{thm:ordertwo} allows us to construct noncanonical ladders of order two with any prescribed \emph{positive} finite coherent rank. At this order only the scaled canonical ladder has rank zero.

The dependence on the transition weights is particularly striking when only finitely many of them are changed. Suppose that the normalization function is entire and that the nonvacuum coherent states have finite stellar rank. By Theorem~\ref{thm:finitechange}, any nontrivial change of finitely many weights that preserves positivity makes this rank infinite. In particular, once the tail of the ladder is fixed, at most one choice of the remaining weights gives finite coherent rank (Corollary~\ref{cor:onepermember}). This conclusion holds even for normalization functions of infinite order.

The change in rank can occur even when the two coherent states are arbitrarily close in trace distance. Indeed, for a sufficiently small change of a single weight, the bound in Proposition~\ref{prop:distance} is uniformly small for all coherent amplitudes. The two states are compared in the same number basis, whereas each stellar rank is evaluated in the representation of its own ladder. This distinction is essential since, for a fixed ladder, the set of states of rank at most $m$ is closed in trace distance.

\section*{Acknowledgments}
The author began exploring the extension of the stellar representation to generalized bosons in 2022, following his earlier work on generalized boson sampling~\cite{kuo2022generalized}. The present work grew out of these initial investigations.

The author acknowledges financial support from the National Science and Technology Council (NSTC) of Taiwan under Grant No.~NSTC~114-2112-M-A49-036-MY3.

\par\penalty-50
\begin{samepage}
\section*{AI Disclosure}
Throughout this work, the author used large language models (LLMs) to brainstorm research ideas, explore proof strategies, draft mathematical arguments, edit the manuscript, and assist in checking the proofs. The author takes full responsibility for the results presented in this work.

\end{samepage}
\appendix
\section{Growth order in terms of the Taylor coefficients}\label{app:order}
For completeness, we derive the coefficient formula in Eq.~\eqref{eq:coefficientorder} used in Proposition~\ref{prop:growth}. For a nonpolynomial entire function $h(z)=\sum a_nz^n$, the root test gives $|a_n|^{1/n}\to0$. In the following upper limit the denominator is therefore positive for all sufficiently large indices with $a_n\ne0$. Let
\begin{equation}\label{eq:coefficient-limsup}
 L=\limsup_{n\to\infty,\ a_n\ne0}\frac{n\log n}{\log(1/|a_n|)} .
\end{equation}
We prove $L=\rho(h)$ by deriving the two inequalities separately.

We first bound the expansion coefficients in terms of the growth order. For any $t>\rho(h)$, the estimate $\log M_h(r)\le Cr^t$ holds for sufficiently large $r$. Cauchy's estimate gives
\begin{equation}\label{eq:cauchy-coefficients}
 \log(1/|a_n|)\ge n\log r-Cr^t .
\end{equation}
The right-hand side is maximized at $Ct r^t=n$. The corresponding radius increases to infinity with $n$. Thus for sufficiently large $n$, substituting this value of the radius gives
\begin{equation}\label{eq:coefficient-lower}
 \log(1/|a_n|)\ge\frac nt\big(\log n-\log(Ct)-1\big).
\end{equation}
Taking the upper limit in the ratio defining the coefficient growth gives $L\le t$. Since we can take the exponent arbitrarily close to the order of the function, we have $L\le\rho(h)$.

Conversely, choose $t>L$. For all sufficiently large indices, we have $|a_n|\le n^{-n/t}$. For large $r$, we split the Taylor series at $A_r=\lceil(2r)^t\rceil$. For $n\ge A_r$, we have $r/n^{1/t}\le1/2$, so the sum of the absolute values of the remaining terms is bounded by $\sum_{n\ge A_r}2^{-n}$. To estimate the earlier terms satisfying the coefficient bound, we maximize the function
\begin{equation}\label{eq:saddle-maximum}
 x\log r-\frac xt\log x\qquad(x>0).
\end{equation}
The derivative vanishes at $x=r^t/e$, giving the maximum value $r^t/(et)$. Thus the total contribution of these terms is at most $A_r\exp(r^t/(et))$. The finitely many exceptional coefficients contribute at most a fixed polynomial in $r$. Taking logarithms yields $\log M_h(r)=O(r^t+\log r)$, implying $\rho(h)\le t$. Letting $t$ decrease to $L$ proves the reverse inequality. If either quantity is infinite, the inequality with infinity on the right-hand side holds automatically.

\section{Asymptotic behavior at the boundary of the power-law model}\label{app:stirling}
For $sd=2$ and $|a|=1/d$, the ratio in Eq.~\eqref{eq:powernorm} approaches one, and the ratio test is inconclusive. To determine convergence at the boundary, we retain the powers of $j$ in Stirling's formula. For fixed $k$, the shift in the factorial gives
\begin{equation}\label{eq:shifted-factorial}
 \frac{(dj+k)!}{(dj)!}=(dj)^k\prod_{i=1}^k\left(1+\frac{i}{dj}\right)\sim(dj)^k .
\end{equation}
Substituting the asymptotic expressions $(dj)!\sim\sqrt{2\pi dj}\,(dj/e)^{dj}$ and $j!\sim\sqrt{2\pi j}\,(j/e)^j$ into $t_j=|a|^{2j}((dj+k)!)^s/(j!)^2$ and collecting the powers, we obtain
\begin{equation}\label{eq:boundary-stirling}
t_j\sim\frac{(2\pi d)^{s/2}d^{sk}}{2\pi}\,j^{s(k+1/2)-1}\bigl(|a|^2d^{sd}\bigr)^jj^{(sd-2)j}e^{(2-sd)j}.
\end{equation}
For $sd=2$, the factors $j^{(sd-2)j}$ and $e^{(2-sd)j}$ are both equal to one. The remaining exponential base is $|a|^2d^2=1$. Thus $t_j$ is asymptotic to a positive constant times $j^{s(k+1/2)-1}$. Since $k\ge0$ and $s>0$, the exponent is greater than $-1$. Comparing with the corresponding divergent sum of powers of $j$, we conclude that the boundary is excluded from Eq.~\eqref{eq:criterion}.

\small
\let\stellarrefs\thebibliography
\renewcommand{\thebibliography}[1]{\stellarrefs{#1}\setlength{\itemsep}{1.5pt plus .5pt minus .5pt}}
\bibliographystyle{unsrt}
\bibliography{revised_references}

@article{chabaud2020stellar,
  title={Stellar representation of non-{Gaussian} quantum states},
  author={Chabaud, Ulysse and Markham, Damian and Grosshans, Fr{\'e}d{\'e}ric},
  journal={Physical Review Letters},
  volume={124},
  number={6},
  pages={063605},
  year={2020},
  doi={10.1103/PhysRevLett.124.063605}
}

@article{chabaud2021classical,
  title={Classical simulation of Gaussian quantum circuits with non-Gaussian input states},
  author={Chabaud, Ulysse and Ferrini, Giulia and Grosshans, Fr{\'e}d{\'e}ric and Markham, Damian},
  journal={Physical Review Research},
  volume={3},
  number={3},
  pages={033018},
  year={2021},
  publisher={APS}
}

@article{chabaud2022holomorphic,
  title={Holomorphic representation of quantum computations},
  author={Chabaud, Ulysse and Mehraban, Saeed},
  journal={Quantum},
  volume={6},
  pages={831},
  year={2022},
  publisher={Verein zur F{\"o}rderung des Open Access Publizierens in den Quantenwissenschaften}
}

@article{hahn2024assessing,
   title={Assessing non-Gaussian quantum state conversion with the stellar rank},
  author={Hahn, Oliver and Garnier, Maxime and Ferrini, Giulia and Ferraro, Alessandro and Chabaud, Ulysse},
  journal={Quantum},
  volume={10},
  pages={2095},
  year={2026},
  publisher={Verein zur F{\"o}rderung des Open Access Publizierens in den Quantenwissenschaften}
}

@misc{klimov2026stellar,
  title={Wigner negativity and stellar rank for SU (1, 1) states},
  author={Klimov, Andrei B and Mu{\~n}oz, Ariana and Leuchs, Gerd and Gazeau, J-P and S{\'a}nchez-Soto, Luis L},
  journal={arXiv preprint arXiv:2607.22810},
  year={2026}
}

@misc{kam2026contraction,
  title={Stellar rank under the contraction of SU (1, 1) to the Heisenberg-Weyl group},
  author={Kam, Chon-Fai},
  journal={arXiv preprint arXiv:2610.00133},
  year={2026}
}

@article{arik1976hilbert,
  title={Hilbert spaces of analytic functions and generalized coherent states},
  author={Arik, Metin and Coon, DarrylD},
  journal={Journal of Mathematical Physics},
  volume={17},
  number={4},
  pages={524--527},
  year={1976},
  publisher={American Institute of Physics}
}

@misc{irac1997bargmann,
   title={Bargmann representations for deformed harmonic oscillators},
  author={Irac-Astaud, Mich{\`e}le and Rideau, Guy},
  journal={Reviews in Mathematical Physics},
  volume={10},
  number={08},
  pages={1061--1078},
  year={1998},
  publisher={World Scientific}
}

@article{alpay2023commutators,
    title={Commutators on Fock spaces},
  author={Alpay, Daniel and Cerejeiras, Paula and K{\"a}hler, Uwe and Kling, Trevor},
  journal={Journal of Mathematical Physics},
  volume={64},
  number={4},
  year={2023},
  publisher={AIP Publishing}
}

@article{aleman2022backward,
  author={Aleman, Alexandru and Baranov, Anton and Belov, Yurii and Hedenmalm, Haakan},
    title={Backward shift and nearly invariant subspaces of Fock-type spaces},
  author={Aleman, Alexandru and Baranov, Anton and Belov, Yurii and Hedenmalm, Haakan},
  journal={International Mathematics Research Notices},
  volume={2022},
  number={10},
  pages={7390--7419},
  year={2022},
  publisher={Oxford University Press}
}

@misc{yang2002parabose,
  title={Parabose squeezed operator and its applications},
  author={Wei-Min, Yang and Si-Cong, Jing},
  journal={Communications in Theoretical Physics},
  volume={35},
  number={3},
  pages={283--287},
  year={2001},
  publisher={The Chinese Physical Society}
}

@book{stein2003complex,
  title={Princeton lectures in analysis},
  author={Stein, Elias M and Shakarchi, Rami},
  year={2003},
  publisher={Princeton University Press, Princeton}
}

@article{green1953generalized,
  title={A generalized method of field quantization},
  author={Green, Herbert S},
  journal={Physical Review},
  volume={90},
  number={2},
  pages={270},
  year={1953},
  publisher={APS}
}

@article{chaturvedi1991bose,
  title={Para-Bose oscillator as a deformed Bose oscillator},
  author={Chaturvedi, S and Srinivasan, V},
  journal={Physical Review A},
  volume={44},
  number={12},
  pages={8024},
  year={1991},
  publisher={APS}
}

@article{jagannathan1981boson,
  title={Boson, para-boson, and boson-fermion representations of some graded Lie algebras},
  author={Jagannathan, R and Vasudevan, R},
  journal={Journal of Mathematical Physics},
  volume={22},
  number={10},
  pages={2294--2299},
  year={1981},
  publisher={American Institute of Physics}
}

@article{biedenharn1989,
   title={The quantum group SUq (2) and a q-analogue of the boson operators},
  author={Biedenharn, LC},
  journal={Journal of Physics A: Mathematical and General},
  volume={22},
  number={18},
  pages={L873--L878},
  year={1989}
}

@article{macfarlane1989,
    title={On q-analogues of the quantum harmonic oscillator and the quantum group SU (2) q},
  author={Macfarlane, AJ},
  journal={Journal of Physics A: Mathematical and general},
  volume={22},
  number={21},
  pages={4581--4588},
  year={1989}
}

@article{burbanUnified,
 author={Burban, I. M.},
  title={Unified (q; $\alpha$, $\beta$, $\gamma$; $\nu$)-deformation of one-parametric q-deformed oscillator algebras},
  author={Burban, IM},
  journal={Journal of Physics A: Mathematical and Theoretical},
  volume={42},
  number={6},
  pages={065201},
  year={2009}
}

@article{weedbrook2012, author={Weedbrook, Christian and Pirandola, Stefano and Garc{\'i}a-Patr{\'o}n, Ra{\'u}l and Cerf, Nicolas J. and Ralph, Timothy C. and Shapiro, Jeffrey H. and Lloyd, Seth}, title={Gaussian Quantum Information}, journal={Reviews of Modern Physics}, volume={84},pages={621--669},year={2012},doi={10.1103/RevModPhys.84.621}}

@misc{kabluchko2026leroy,
  author={Kabluchko, Zakhar and Marynych, Alexander},
  title={Real-rootedness of $\sum_{k=0}^n{\binom{n}{k}}^\gamma z^k$ and $\sum_{k=0}^{\infty}\frac{z^k}{(k!)^\gamma}$},
  year={2026},
  howpublished={arXiv:2611.40129}
}

@misc{rosas2025zeros,
  author={Rosas, Alann},
  title={If $\sum_n n!\,c_nz^n$ is entire and $c_n$ does not terminate, then $\sum_n c_nz^n$ has infinitely many zeros},
  year={2025},
  howpublished={arXiv:2510.10054}
}

@misc{dlmf1309,
  author={{NIST}},
  title={{Digital Library of Mathematical Functions}, {\S}13.9: Zeros of {Kummer} functions},
  howpublished={\url{https://dlmf.nist.gov/13.9}}
}

@misc{picard,
 author={{NIST}},
 title={{Digital Library of Mathematical Functions}, {\S}1.10, {Picard}'s theorem},
 howpublished={\url{https://dlmf.nist.gov/1.10}}
}

@article{vourdas,
  title={Generalized Bargmann functions, their growth and von Neumann lattices},
  author={Vourdas, A and Penson, KA and Duchamp, GHE and Solomon, AI},
  journal={Journal of Physics A: Mathematical and Theoretical},
  volume={45},
  number={24},
  pages={244031},
  year={2012},
  publisher={IOP Publishing}
}

@article{anker,
  title={The Hardy space H 1 in the rational Dunkl setting},
  author={Anker, Jean-Philippe and Ben Salem, N{\'e}jib and Dziuba{\'n}ski, Jacek and Hamda, Nabila},
  journal={Constructive Approximation},
  volume={42},
  number={1},
  pages={93--128},
  year={2015},
  publisher={Springer}
}

@incollection{shields,
   title={Weighted shift operators and analytic function theory},
  author={Shields, Allen L and others},
  year={1974},
  publisher={AMERICAN MATHEMATICAL SOCIETY, PROVIDENCE}
}

@article{chabaud2021certification,
   title={Certification of non-Gaussian states with operational measurements},
  author={Chabaud, Ulysse and Roeland, Gana{\"e}l and Walschaers, Mattia and Grosshans, Fr{\'e}d{\'e}ric and Parigi, Valentina and Markham, Damian and Treps, Nicolas},
  journal={PRX Quantum},
  volume={2},
  number={2},
  pages={020333},
  year={2021},
  publisher={APS}
}

@inproceedings{aaronson2011computational,
  title={The computational complexity of linear optics},
  author={Aaronson, Scott and Arkhipov, Alex},
  booktitle={Proceedings of the forty-third annual ACM symposium on Theory of computing},
  pages={333--342},
  year={2011},
  doi={10.1145/1993636.1993682}
}

@article{huerta2017nonclassical,
   title={Nonclassical and semiclassical para-Bose states},
  author={Huerta Alderete, C and Villanueva Vergara, Liliana and Rodriguez-Lara, BM},
  journal={Physical Review A},
  volume={95},
  number={4},
  pages={043835},
  year={2017},
  publisher={APS}
}

@article{engquist2009anyons,
   title={Anyons, deformed oscillator algebras and projectors},
  author={Engquist, Johan},
  journal={Nuclear Physics B},
  volume={816},
  number={3},
  pages={356--375},
  year={2009},
  publisher={Elsevier}
}

@article{jimbo1985q,
   title={A q-difference analogue of U (g) and the Yang-Baxter equation},
  author={Jimbo, Michio},
  journal={Letters in Mathematical Physics},
  volume={10},
  number={1},
  pages={63--69},
  year={1985},
  publisher={Springer}
}

@article{kuo2022generalized,
 author={Kuo, En-Jui and Xu, Yijia and Hangleiter, Dominik and Grankin, Andrey and Hafezi, Mohammad},
 title={Boson sampling for generalized bosons},
 journal={Physical Review Research}, volume={4}, pages={043096}, year={2022},
 doi={10.1103/PhysRevResearch.4.043096}, note={\href{https://doi.org/10.1103/PhysRevResearch.4.043096}{doi:10.1103/PhysRevResearch.4.043096}}
}

@article{stellarresources,
 author={Chabaud, Ulysse and Walschaers, Mattia},
  title={Resources for bosonic quantum computational advantage},
  author={Chabaud, Ulysse and Walschaers, Mattia},
  journal={Physical Review Letters},
  volume={130},
  number={9},
  pages={090602},
  year={2023},
  publisher={APS}
}

@article{clicks,
  title={Certification of stellar ranks of quantum states of light with a pair of click detectors},
  author={Fiur{\'a}{\v{s}}ek, Jarom{\'\i}r},
  journal={Physical Review A},
  volume={112},
  number={6},
  pages={063712},
  year={2025},
  publisher={APS}
}

@article{witnesses,
 author={Fiur{\'a}{\v s}ek, Jarom{\'i}r},
  title={Efficient construction of witnesses of the stellar rank of nonclassical states of light},
  author={Fiur{\'a}{\v{s}}ek, Jarom{\'\i}r},
  journal={Optics Express},
  volume={30},
  number={17},
  pages={30630--30639},
  year={2022},
  publisher={Optica Publishing Group}
}

@article{fadrny,
   title={Experimental preparation of multiphoton-added coherent states of light},
  author={Fadrn{\`y}, Ji{\v{r}}{\'\i} and Neset, Michal and Bielak, Martin and Je{\v{z}}ek, Miroslav and B{\'\i}lek, Jan and Fiur{\'a}{\v{s}}ek, Jarom{\'\i}r},
  journal={npj Quantum Information},
  volume={10},
  number={1},
  pages={89},
  year={2024},
  publisher={Nature Publishing Group UK, London}
}

@article{ions,
   title={Experimental realization of para-particle oscillators},
  author={Alderete, C Huerta and Green, Alaina M and Nguyen, Nhung H and Zhu, Yingyue and Rodr{\'\i}guez-Lara, BM and Linke, Norbert M},
  journal={arXiv preprint arXiv:2108.05471},
  year={2021}
}

@misc{complexity,
  title={Bosonic quantum computational complexity},
  author={Chabaud, Ulysse and Joseph, Michael and Mehraban, Saeed and Motamedi, Arsalan},
  journal={Quantum},
  volume={10},
  pages={2110},
  year={2026},
  publisher={Verein zur F{\"o}rderung des Open Access Publizierens in den Quantenwissenschaften}
}

@misc{reflection,
  title={Deformed Heisenberg algebra with reflection},
  author={Plyushchay, Mikhail S},
  journal={Nuclear Physics B},
  volume={491},
  number={3},
  pages={619--634},
  year={1997},
  publisher={Elsevier}
}
\end{document}